%% file: crowsnest.tex
\documentclass[acmsmall,screen,nonacm]{acmart}
\AtBeginDocument{%
  }

\setcopyright{acmlicensed}
\copyrightyear{2018}
\acmYear{2018}
\acmDOI{XXXXXXX.XXXXXXX}
\acmConference[Conference acronym 'XX]{Make sure to enter the correct
  conference title from your rights confirmation email}{June 03--05,
  2018}{Woodstock, NY}
\acmISBN{978-1-4503-XXXX-X/2018/06}

\ifthenelse{0=0}{
\newcommand{\TODO}[1]{\textcolor{red}{TODO: #1}}
\newcommand\help[1]{\textcolor{green}{Help Needed: #1}}
\newcommand\willow[1]{\textcolor{olive}{Willow: #1}}
\newcommand\kyle[1]{\textcolor{red}{Kyle: #1}}
\newcommand\ruchika[1]{\textcolor{purple}{Ruchika: #1}}
\newcommand\yusheng[1]{\textcolor{blue}{Yu: #1}}
\newcommand\workshop[1]{\colorbox{green!30}{Writers workshop: #1}}

}{
\newcommand{\TODO}[1]{}
\newcommand\help[1]{}
\newcommand\willow[1]{}
\newcommand\kyle[1]{}
\newcommand\ruchika[1]{}
\newcommand\yusheng[1]{}
\newcommand\workshop[1]{}

}

\usepackage{stmaryrd}
\usepackage{mathpartir}
\usepackage{placeins}
\usepackage{needspace}
\usepackage{tikz}
\usetikzlibrary{calc,decorations.pathreplacing}
\usepackage{wrapfig}
\usepackage{fvextra}
\makeatletter
\def\PYG@reset{\let\PYG@it=\relax \let\PYG@bf=\relax%
    \let\PYG@ul=\relax \let\PYG@tc=\relax%
    \let\PYG@bc=\relax \let\PYG@ff=\relax}
\def\PYG@tok#1{\csname PYG@tok@#1\endcsname}
\def\PYG@toks#1+{\ifx\relax#1\empty\else%
    \PYG@tok{#1}\expandafter\PYG@toks\fi}
\def\PYG@do#1{\PYG@bc{\PYG@tc{\PYG@ul{%
    \PYG@it{\PYG@bf{\PYG@ff{#1}}}}}}}
\def\PYG#1#2{\PYG@reset\PYG@toks#1+\relax+\PYG@do{#2}}

\@namedef{PYG@tok@w}{\def\PYG@tc##1{\textcolor[rgb]{0.73,0.73,0.73}{##1}}}
\@namedef{PYG@tok@c}{\let\PYG@it=\textit\def\PYG@tc##1{\textcolor[rgb]{0.24,0.48,0.48}{##1}}}
\@namedef{PYG@tok@cp}{\def\PYG@tc##1{\textcolor[rgb]{0.61,0.40,0.00}{##1}}}
\@namedef{PYG@tok@k}{\let\PYG@bf=\textbf\def\PYG@tc##1{\textcolor[rgb]{0.00,0.50,0.00}{##1}}}
\@namedef{PYG@tok@kp}{\def\PYG@tc##1{\textcolor[rgb]{0.00,0.50,0.00}{##1}}}
\@namedef{PYG@tok@kt}{\def\PYG@tc##1{\textcolor[rgb]{0.69,0.00,0.25}{##1}}}
\@namedef{PYG@tok@o}{\def\PYG@tc##1{\textcolor[rgb]{0.40,0.40,0.40}{##1}}}
\@namedef{PYG@tok@ow}{\let\PYG@bf=\textbf\def\PYG@tc##1{\textcolor[rgb]{0.67,0.13,1.00}{##1}}}
\@namedef{PYG@tok@nb}{\def\PYG@tc##1{\textcolor[rgb]{0.00,0.50,0.00}{##1}}}
\@namedef{PYG@tok@nf}{\def\PYG@tc##1{\textcolor[rgb]{0.00,0.00,1.00}{##1}}}
\@namedef{PYG@tok@nc}{\let\PYG@bf=\textbf\def\PYG@tc##1{\textcolor[rgb]{0.00,0.00,1.00}{##1}}}
\@namedef{PYG@tok@nn}{\let\PYG@bf=\textbf\def\PYG@tc##1{\textcolor[rgb]{0.00,0.00,1.00}{##1}}}
\@namedef{PYG@tok@ne}{\let\PYG@bf=\textbf\def\PYG@tc##1{\textcolor[rgb]{0.80,0.25,0.22}{##1}}}
\@namedef{PYG@tok@nv}{\def\PYG@tc##1{\textcolor[rgb]{0.10,0.09,0.49}{##1}}}
\@namedef{PYG@tok@no}{\def\PYG@tc##1{\textcolor[rgb]{0.53,0.00,0.00}{##1}}}
\@namedef{PYG@tok@nl}{\def\PYG@tc##1{\textcolor[rgb]{0.46,0.46,0.00}{##1}}}
\@namedef{PYG@tok@ni}{\let\PYG@bf=\textbf\def\PYG@tc##1{\textcolor[rgb]{0.44,0.44,0.44}{##1}}}
\@namedef{PYG@tok@na}{\def\PYG@tc##1{\textcolor[rgb]{0.41,0.47,0.13}{##1}}}
\@namedef{PYG@tok@nt}{\let\PYG@bf=\textbf\def\PYG@tc##1{\textcolor[rgb]{0.00,0.50,0.00}{##1}}}
\@namedef{PYG@tok@nd}{\def\PYG@tc##1{\textcolor[rgb]{0.67,0.13,1.00}{##1}}}
\@namedef{PYG@tok@s}{\def\PYG@tc##1{\textcolor[rgb]{0.73,0.13,0.13}{##1}}}
\@namedef{PYG@tok@sd}{\let\PYG@it=\textit\def\PYG@tc##1{\textcolor[rgb]{0.73,0.13,0.13}{##1}}}
\@namedef{PYG@tok@si}{\let\PYG@bf=\textbf\def\PYG@tc##1{\textcolor[rgb]{0.64,0.35,0.47}{##1}}}
\@namedef{PYG@tok@se}{\let\PYG@bf=\textbf\def\PYG@tc##1{\textcolor[rgb]{0.67,0.36,0.12}{##1}}}
\@namedef{PYG@tok@sr}{\def\PYG@tc##1{\textcolor[rgb]{0.64,0.35,0.47}{##1}}}
\@namedef{PYG@tok@ss}{\def\PYG@tc##1{\textcolor[rgb]{0.10,0.09,0.49}{##1}}}
\@namedef{PYG@tok@sx}{\def\PYG@tc##1{\textcolor[rgb]{0.00,0.50,0.00}{##1}}}
\@namedef{PYG@tok@m}{\def\PYG@tc##1{\textcolor[rgb]{0.40,0.40,0.40}{##1}}}
\@namedef{PYG@tok@gh}{\let\PYG@bf=\textbf\def\PYG@tc##1{\textcolor[rgb]{0.00,0.00,0.50}{##1}}}
\@namedef{PYG@tok@gu}{\let\PYG@bf=\textbf\def\PYG@tc##1{\textcolor[rgb]{0.50,0.00,0.50}{##1}}}
\@namedef{PYG@tok@gd}{\def\PYG@tc##1{\textcolor[rgb]{0.63,0.00,0.00}{##1}}}
\@namedef{PYG@tok@gi}{\def\PYG@tc##1{\textcolor[rgb]{0.00,0.52,0.00}{##1}}}
\@namedef{PYG@tok@gr}{\def\PYG@tc##1{\textcolor[rgb]{0.89,0.00,0.00}{##1}}}
\@namedef{PYG@tok@ge}{\let\PYG@it=\textit}
\@namedef{PYG@tok@gs}{\let\PYG@bf=\textbf}
\@namedef{PYG@tok@ges}{\let\PYG@bf=\textbf\let\PYG@it=\textit}
\@namedef{PYG@tok@gp}{\let\PYG@bf=\textbf\def\PYG@tc##1{\textcolor[rgb]{0.00,0.00,0.50}{##1}}}
\@namedef{PYG@tok@go}{\def\PYG@tc##1{\textcolor[rgb]{0.44,0.44,0.44}{##1}}}
\@namedef{PYG@tok@gt}{\def\PYG@tc##1{\textcolor[rgb]{0.00,0.27,0.87}{##1}}}
\@namedef{PYG@tok@err}{\def\PYG@bc##1{{\setlength{\fboxsep}{\string -\fboxrule}\fcolorbox[rgb]{1.00,0.00,0.00}{1,1,1}{\strut ##1}}}}
\@namedef{PYG@tok@kc}{\let\PYG@bf=\textbf\def\PYG@tc##1{\textcolor[rgb]{0.00,0.50,0.00}{##1}}}
\@namedef{PYG@tok@kd}{\let\PYG@bf=\textbf\def\PYG@tc##1{\textcolor[rgb]{0.00,0.50,0.00}{##1}}}
\@namedef{PYG@tok@kn}{\let\PYG@bf=\textbf\def\PYG@tc##1{\textcolor[rgb]{0.00,0.50,0.00}{##1}}}
\@namedef{PYG@tok@kr}{\let\PYG@bf=\textbf\def\PYG@tc##1{\textcolor[rgb]{0.00,0.50,0.00}{##1}}}
\@namedef{PYG@tok@bp}{\def\PYG@tc##1{\textcolor[rgb]{0.00,0.50,0.00}{##1}}}
\@namedef{PYG@tok@fm}{\def\PYG@tc##1{\textcolor[rgb]{0.00,0.00,1.00}{##1}}}
\@namedef{PYG@tok@vc}{\def\PYG@tc##1{\textcolor[rgb]{0.10,0.09,0.49}{##1}}}
\@namedef{PYG@tok@vg}{\def\PYG@tc##1{\textcolor[rgb]{0.10,0.09,0.49}{##1}}}
\@namedef{PYG@tok@vi}{\def\PYG@tc##1{\textcolor[rgb]{0.10,0.09,0.49}{##1}}}
\@namedef{PYG@tok@vm}{\def\PYG@tc##1{\textcolor[rgb]{0.10,0.09,0.49}{##1}}}
\@namedef{PYG@tok@sa}{\def\PYG@tc##1{\textcolor[rgb]{0.73,0.13,0.13}{##1}}}
\@namedef{PYG@tok@sb}{\def\PYG@tc##1{\textcolor[rgb]{0.73,0.13,0.13}{##1}}}
\@namedef{PYG@tok@sc}{\def\PYG@tc##1{\textcolor[rgb]{0.73,0.13,0.13}{##1}}}
\@namedef{PYG@tok@dl}{\def\PYG@tc##1{\textcolor[rgb]{0.73,0.13,0.13}{##1}}}
\@namedef{PYG@tok@s2}{\def\PYG@tc##1{\textcolor[rgb]{0.73,0.13,0.13}{##1}}}
\@namedef{PYG@tok@sh}{\def\PYG@tc##1{\textcolor[rgb]{0.73,0.13,0.13}{##1}}}
\@namedef{PYG@tok@s1}{\def\PYG@tc##1{\textcolor[rgb]{0.73,0.13,0.13}{##1}}}
\@namedef{PYG@tok@mb}{\def\PYG@tc##1{\textcolor[rgb]{0.40,0.40,0.40}{##1}}}
\@namedef{PYG@tok@mf}{\def\PYG@tc##1{\textcolor[rgb]{0.40,0.40,0.40}{##1}}}
\@namedef{PYG@tok@mh}{\def\PYG@tc##1{\textcolor[rgb]{0.40,0.40,0.40}{##1}}}
\@namedef{PYG@tok@mi}{\def\PYG@tc##1{\textcolor[rgb]{0.40,0.40,0.40}{##1}}}
\@namedef{PYG@tok@il}{\def\PYG@tc##1{\textcolor[rgb]{0.40,0.40,0.40}{##1}}}
\@namedef{PYG@tok@mo}{\def\PYG@tc##1{\textcolor[rgb]{0.40,0.40,0.40}{##1}}}
\@namedef{PYG@tok@ch}{\let\PYG@it=\textit\def\PYG@tc##1{\textcolor[rgb]{0.24,0.48,0.48}{##1}}}
\@namedef{PYG@tok@cm}{\let\PYG@it=\textit\def\PYG@tc##1{\textcolor[rgb]{0.24,0.48,0.48}{##1}}}
\@namedef{PYG@tok@cpf}{\let\PYG@it=\textit\def\PYG@tc##1{\textcolor[rgb]{0.24,0.48,0.48}{##1}}}
\@namedef{PYG@tok@c1}{\let\PYG@it=\textit\def\PYG@tc##1{\textcolor[rgb]{0.24,0.48,0.48}{##1}}}
\@namedef{PYG@tok@cs}{\let\PYG@it=\textit\def\PYG@tc##1{\textcolor[rgb]{0.24,0.48,0.48}{##1}}}

\def\PYGZus{\char`\_}
\def\PYGZob{\char`\{}
\def\PYGZcb{\char`\}}

\def\PYGZlt{\char`\<}
\def\PYGZgt{\char`\>}
\def\PYGZsh{\char`\#}

\makeatother
\usetikzlibrary{positioning}
\usepackage{array}
\usepackage{algorithm}
\usepackage{algpseudocode}
\IfFileExists{colorblind.sty}{%
  \usepackage[OkabeIto]{colorblind}%
}{
  \definecolor{OI1}{HTML}{E69F00}
  \definecolor{OI2}{HTML}{56B4E9}
  \definecolor{OI3}{HTML}{009E73}
  \definecolor{OI4}{HTML}{F0E442}
  \definecolor{OI5}{HTML}{0072B2}
  \definecolor{OI6}{HTML}{D55E00}
  \definecolor{OI7}{HTML}{CC79A7}
  \definecolor{OI8}{HTML}{000000}
}
\usepackage{graphicx}
\input{numbers/subgraph_data}
\input{numbers/microbenchmark_data}
\input{numbers/search_data}
\begin{document}

\title{Crow's Nest: A Cost-Aware Runtime Autoscheduling Framework for Sparse Tensor Programming}


\author{Ruchika Shirsath}
\affiliation{%
  \institution{Georgia Institute of Technology}
  \city{Atlanta}
  \country{United States of America}}
\email{rshirsath3@gatech.edu}

\author{Yu Sheng Aow}
\affiliation{%
  \institution{Boston University}
  \city{Boston}
  \country{United States of America}}
\email{ays03@bu.edu}

\author{Hoang Nguyen}
\affiliation{%
  \institution{Boston University}
  \city{Boston}
  \country{United States of America}}
\email{hnguy@bu.edu}

\author{Kyle Deeds}
\affiliation{%
  \institution{Boston University}
  \city{Boston}
  \country{United States of America}}
\email{kdeeds@cs.washington.edu}

\author{Willow Ahrens}
\affiliation{%
  \institution{Georgia Institute of Technology}
  \city{Atlanta}
  \country{United States of America}}
\email{ahrens@gatech.edu}

\renewcommand{\shortauthors}{Shirsath et al.}

\begin{abstract}
    Sparse array programs are difficult to optimize. Different optimizations can have order-of-magnitude effects, which vary at runtime depending on the data. Compilers can generate efficient code but need users to hand-specify a schedule, or sequence of optimizations. Existing autoschedulers do not model the real-world cost of compiled sparse tensor code, nor are they capable of reasoning about intermediates. In this work, we introduce Crow's Nest, a sparse tensor autoscheduler that can optimize sparse programs written in modern APIs with learned cost models that are actually predictive of runtime. To do this, we introduce a new intermediate representation, Finch Logic, that can represent a variety of fusion optimizations and several new statistical estimation techniques, including a novel sampling-based estimator. Our techniques show not only that it is possible to optimize modern sparse APIs, but also that the quality of estimates matters. We achieve a geomean speedup of \textbf{\speedupYouTube--\speedupDBLP}$\times$ over Galley on a highly challenging einsum workload involving $10+$ matrices, and we automatically reproduce efficient algorithms for core primitives like SpGEMM and SDDMM.
\end{abstract}



%
%
%
%
%
%

\maketitle
\section{Introduction} 


\textbf{Sparse arrays are a core abstraction} underlying workflows across scientific, machine learning, and data analytics disciplines. Sparse tensors are mostly zero, or some other fill value, and the abstraction they provide is to store and process only the nonfill values while behaving exactly like their dense counterparts~\cite{henry_compilation_2021}. This sleight-of-hand delivers efficiency while keeping code readable.

Array programming languages are experiencing a modern renaissance. Languages
like NumPy, TensorFlow, and PyTorch provide collective operations to combine,
reduce, and broadcast entire arrays~\cite{iverson_programming_1962,
moler_history_2020, gilbert_sparse_1992, harris_array_2020,
abadi_tensorflow_2016, ansel_pytorch_2024}. These frameworks are able to reach
peak performance while providing a high-level interface that
expresses complex computations in only a few lines of code. However,
all of these libraries are designed only for dense arrays.

Supporting high-level sparse array interfaces is uniquely challenging because sparse performance engineering is uniquely complex. First, \textbf{the performance of sparse code is data-dependent}. Unlike in the dense case, simple sparse implementation decisions such as loop ordering and kernel fusion can have asymptotic effects, often of several orders of magnitude in practice \cite{ahrens_asymptotic_2021}. Because the performance depends only on features observed at runtime, \textbf{implementation decisions must be made at runtime,} introducing a trade-off between optimization-time and the benefits of said optimization. Second, sparse code has a much larger design space than dense code. Zeroes within a sparse array can be distributed in a wide variety of ways, so they require an equally \textbf{wide variety of storage formats and iteration strategies} to achieve optimal performance. Iteration strategies are not separable, and even a simple operator like matrix multiplication needs dedicated implementations for every pair of input formats, resulting in a significant implementation burden. This is magnified by the variety of possible operations. For example, the Python Array API standard implemented by the previously mentioned frameworks specifies 166 unique array operators \cite{noauthor_arrayapi_nodate}. Finally, because sparse arrays are mostly zero and $x \cdot 0 = 0$, sparse arrays act as filters in the computations. This means that \textbf{optimal performance often requires the fusion of multiple operations}, further increasing the design space and implementation burden.

Because of these challenges, users are forced to choose between productive but unoptimized NumPy-style frameworks, and high-performance but highly complex compilers and libraries. Support for various sparse formats and operations is inconsistent across libraries, and users are often forced to write their own kernels for even simple operations.  At the time of writing, PyData/Sparse~\cite{abbasi_sparse_2018}, an n-dimensional
sparse array library, sees $>750,000$ downloads/month from PyPI, but it underperforms the state of the art by factors of up to 70$\times$~\cite{henry_compilation_2021, noauthor_pypi_nodate, noauthor_network_nodate}. PyTorch sparse is still in beta \cite{noauthor_torchsparse_nodate}, and SciPy is still matrix-only. On the other hand, modern compiler frameworks such as TACO, Finch, SparseTIR, or MLIR Sparse are highly efficient and flexible~\cite{kjolstad_taco_2017, ahrens_finch_2025, chou_format_2018, ye_sparsetir_2023, bik_compiler_2022}. They support a wide range of data structures, hardware architectures, and advanced optimizations. However, each of these frameworks offers its own complex language for defining array operations and requires users to manually navigate a minefield of low-level optimization decisions, including tiling, loop nesting, and format selection. This complexity renders high-performance sparse computing inaccessible to the broader scientific community, and it requires hours of tedious performance tuning even for advanced users. Figure \ref{fig:tacoschedule} gives an example.

\begin{wrapfigure}{r}{0.4\linewidth}
    \vspace{-1em}
\textbf{SciPy (productive and inefficient)}
\begin{Verbatim}[fontsize=\tiny,commandchars=\\\{\}]
\PYG{k+kn}{import}\PYG{+w}{ }\PYG{n+nn}{SciPy}\PYG{n+nn}{.}\PYG{n+nn}{sparse}\PYG{+w}{ }\PYG{k}{as}\PYG{+w}{ }\PYG{n+nn}{sp}
\PYG{c+c1}{\PYGZsh{} 2D sparse interface}
\PYG{n}{b} \PYG{o}{=} \PYG{n}{sp}\PYG{o}{.}\PYG{n}{csr\PYGZus{}matrix}\PYG{p}{(}\PYG{o}{.}\PYG{o}{.}\PYG{o}{.}\PYG{p}{)}
\PYG{n}{c} \PYG{o}{=} \PYG{n}{np}\PYG{o}{.}\PYG{n}{ndarray}\PYG{p}{(}\PYG{o}{.}\PYG{o}{.}\PYG{o}{.}\PYG{p}{)}
\PYG{n}{a} \PYG{o}{=} \PYG{n}{B} \PYG{o}{@} \PYG{n}{c}
\end{Verbatim}
\textbf{TACO (complex but efficient)}
\begin{Verbatim}[fontsize=\tiny,commandchars=\\\{\}]
\PYG{n}{Tensor}\PYG{o}{\PYGZlt{}}\PYG{n}{double}\PYG{o}{\PYGZgt{}} \PYG{n}{a}\PYG{p}{(}\PYG{p}{\PYGZob{}}\PYG{n}{m}\PYG{p}{\PYGZcb{}}\PYG{p}{,} \PYG{p}{\PYGZob{}}\PYG{n}{Dense}\PYG{p}{\PYGZcb{}}\PYG{p}{)}\PYG{p}{;}
\PYG{n}{Tensor}\PYG{o}{\PYGZlt{}}\PYG{n}{double}\PYG{o}{\PYGZgt{}} \PYG{n}{B}\PYG{p}{(}\PYG{p}{\PYGZob{}}\PYG{n}{m}\PYG{p}{,}\PYG{n}{n}\PYG{p}{\PYGZcb{}}\PYG{p}{,}\PYG{p}{\PYGZob{}}\PYG{n}{Dense}\PYG{p}{,}\PYG{n}{Compressed}\PYG{p}{\PYGZcb{}}\PYG{p}{)}\PYG{p}{;}
\PYG{n}{Tensor}\PYG{o}{\PYGZlt{}}\PYG{n}{double}\PYG{o}{\PYGZgt{}} \PYG{n}{c}\PYG{p}{(}\PYG{p}{\PYGZob{}}\PYG{n}{n}\PYG{p}{\PYGZcb{}}\PYG{p}{,} \PYG{p}{\PYGZob{}}\PYG{n}{Dense}\PYG{p}{\PYGZcb{}}\PYG{p}{)}\PYG{p}{;}

\PYG{n}{a}\PYG{p}{(}\PYG{n}{i}\PYG{p}{)} \PYG{o}{=} \PYG{n}{B}\PYG{p}{(}\PYG{n}{i}\PYG{p}{,}\PYG{n}{j}\PYG{p}{)} \PYG{o}{*} \PYG{n}{c}\PYG{p}{(}\PYG{n}{j}\PYG{p}{)}\PYG{p}{;}

\PYG{n}{IndexVar} \PYG{n}{f}\PYG{p}{,} \PYG{n}{p}\PYG{p}{,} \PYG{n}{p1}\PYG{p}{,} \PYG{n}{p2}\PYG{p}{,} \PYG{n}{block}\PYG{p}{,} \PYG{n}{warp}\PYG{p}{,} \PYG{n}{thread}\PYG{p}{;}
\PYG{n}{IndexVar} \PYG{n}{thread\PYGZus{}nz}\PYG{p}{,} \PYG{n}{thread\PYGZus{}nz\PYGZus{}pre}\PYG{p}{;}
\PYG{n}{TensorVar} \PYG{n}{t}\PYG{p}{(}\PYG{n}{Type}\PYG{p}{(}\PYG{n}{Float64}\PYG{p}{,} \PYG{p}{\PYGZob{}}\PYG{n}{thread\PYGZus{}nz}\PYG{p}{\PYGZcb{}}\PYG{p}{)}\PYG{p}{,} \PYG{n}{Dense}\PYG{p}{)}\PYG{p}{;}

\PYG{n}{y}\PYG{o}{.}\PYG{n}{collapse}\PYG{p}{(}\PYG{n}{i}\PYG{p}{,} \PYG{n}{j}\PYG{p}{,} \PYG{n}{f}\PYG{p}{)}
\PYG{o}{.}\PYG{n}{pos}\PYG{p}{(}\PYG{n}{f}\PYG{p}{,} \PYG{n}{p}\PYG{p}{,} \PYG{n}{B}\PYG{p}{(}\PYG{n}{i}\PYG{p}{,}\PYG{n}{j}\PYG{p}{)}\PYG{p}{)}
\PYG{o}{.}\PYG{n}{split}\PYG{p}{(}\PYG{n}{p}\PYG{p}{,} \PYG{n}{block}\PYG{p}{,} \PYG{n}{p1}\PYG{p}{,} \PYG{n}{Down}\PYG{p}{,} \PYG{n}{NNZ\PYGZus{}PER\PYGZus{}THREAD} \PYG{o}{*} \PYG{n}{BLOCK\PYGZus{}SIZE}\PYG{p}{)}
\PYG{o}{.}\PYG{n}{split}\PYG{p}{(}\PYG{n}{p1}\PYG{p}{,} \PYG{n}{warp}\PYG{p}{,} \PYG{n}{p2}\PYG{p}{,} \PYG{n}{Down}\PYG{p}{,} \PYG{n}{NNZ\PYGZus{}PER\PYGZus{}THREAD} \PYG{o}{*} \PYG{n}{WARP\PYGZus{}SIZE}\PYG{p}{)}
\PYG{o}{.}\PYG{n}{split}\PYG{p}{(}\PYG{n}{p2}\PYG{p}{,} \PYG{n}{thread}\PYG{p}{,} \PYG{n}{thread\PYGZus{}nz}\PYG{p}{,} \PYG{n}{Down}\PYG{p}{,} \PYG{n}{NNZ\PYGZus{}PER\PYGZus{}THREAD}\PYG{p}{)}
\PYG{o}{.}\PYG{n}{reorder}\PYG{p}{(}\PYG{p}{\PYGZob{}}\PYG{n}{block}\PYG{p}{,} \PYG{n}{warp}\PYG{p}{,} \PYG{n}{thread}\PYG{p}{,} \PYG{n}{thread\PYGZus{}nz}\PYG{p}{\PYGZcb{}}\PYG{p}{)}
\PYG{o}{.}\PYG{n}{precompute}\PYG{p}{(}\PYG{n}{texpr}\PYG{p}{,} \PYG{n}{thread\PYGZus{}nz}\PYG{p}{,} \PYG{n}{thread\PYGZus{}nz\PYGZus{}pre}\PYG{p}{,} \PYG{n}{t}\PYG{p}{)}
\PYG{o}{.}\PYG{n}{unroll}\PYG{p}{(}\PYG{n}{thread\PYGZus{}nz\PYGZus{}pre}\PYG{p}{,} \PYG{n}{NNZ\PYGZus{}PER\PYGZus{}THREAD}\PYG{p}{)}
\PYG{o}{.}\PYG{n}{parallelize}\PYG{p}{(}\PYG{n}{block}\PYG{p}{,} \PYG{n}{GPUBlock}\PYG{p}{,} \PYG{n}{NoRaces}\PYG{p}{)}
\PYG{o}{.}\PYG{n}{parallelize}\PYG{p}{(}\PYG{n}{warp}\PYG{p}{,} \PYG{n}{GPUWarp}\PYG{p}{,} \PYG{n}{NoRaces}\PYG{p}{)}
\PYG{o}{.}\PYG{n}{parallelize}\PYG{p}{(}\PYG{n}{thread}\PYG{p}{,} \PYG{n}{GPUThread}\PYG{p}{,} \PYG{n}{Atomics}\PYG{p}{)}\PYG{p}{;}

\end{Verbatim}
    \vspace{-1.5em}
\caption{A comparison between the interfaces of TACO \cite{senanayake_sparse_2020} and SciPy \cite{virtanen_scipy_2020}}\label{fig:tacoschedule}
    \vspace{-1em}
\end{wrapfigure}

To this end, several autoschedulers have been proposed to automatically make implementation decisions for the compilers. Pigeon is an early effort which used database reasoning to prove when one schedule would outperform another at compile time \cite{ahrens_asymptotic_2021}. Scorch is an effective heuristic optimizer that schedules quickly at compile time \cite{yan_fast_2026}, but it decides loop orders, formats, and workspaces from expression structure alone, without data statistics, and optimizes one expression at a time. SparseAuto improves on Pigeon by optimizing both for time and memory complexity, and using SMT solvers \cite{dias_sparseauto_2024}. However, since the cost of sparse tensor programs is data-dependent, compile time solutions cannot find optimal strategies at runtime. Galley improved upon this approach by optimizing based on runtime statistics, using degree constraint bounds and building on database optimization approaches \cite{deeds_galley_2025}. However, these systems have left several avenues unexplored. 

\begin{figure}[t]
    \centering
    \includegraphics[width=\textwidth]{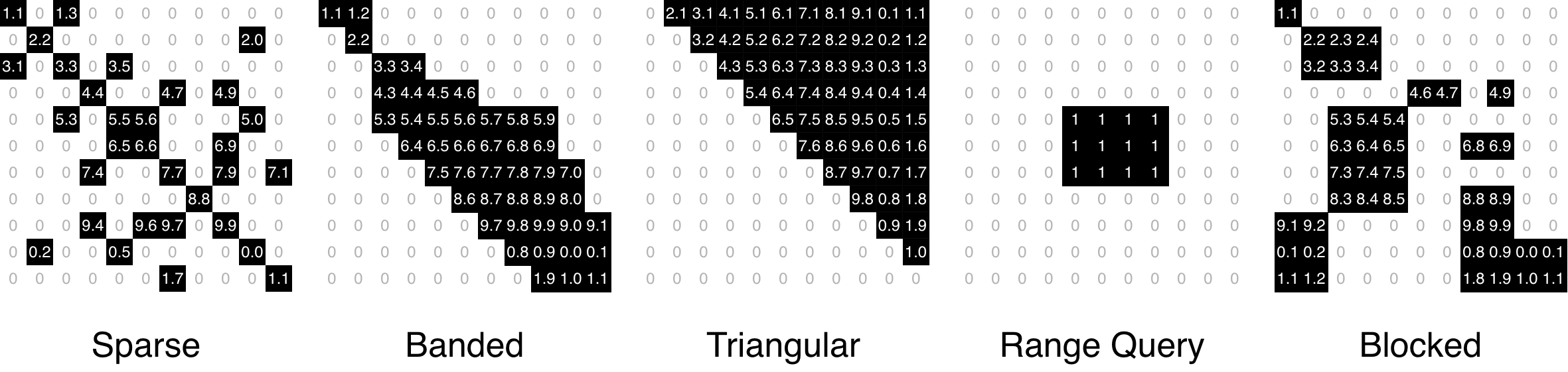}
    \Description{Representation of various forms of sparse matrices used like an image, randomly distributed data, data distributed in several patterned formats}
    \caption{Various forms of sparse matrices arising in practice (reproduced from \cite{ahrens_finch_2025}).}
    \label{fig:matrix_structure}
\end{figure}
First, none of these autoschedulers fully support the Python Array API, making them difficult to adopt by end users \cite{noauthor_arrayapi_nodate}. Without standard interfaces, users are forced to rewrite their code and make manual scheduling decisions. Additionally, while Galley explores database-style cardinality estimators (such as degree sequence bounds), it is unclear whether such techniques can capture the sparsity patterns encountered in scientific workloads, like blocks and banded patterns (Figure ~\ref{fig:matrix_structure}). Several sparse sketching \cite{sommer_mnc:_2019} and sampling \cite{haas_estimating_1998} techniques for sparsity estimation remain uninvestigated, and while Galley used runtime statistics to make decisions, no prior system uses runtime statistics with empirically derived cost models. In fact, many cardinality estimators do not readily apply to tensor programs because they do not support arbitrary combinations of aggregation, conjunctive joins, and disjunctive joins, patterns common to sparse computing. Existing systems often optimize only single programs, using handcrafted features that are unrelated to true runtime flops, such as the variance in the number of nonzeros per row, the total number of full diagonals, etc. \cite{10.1145/3330345.3330354,10.1145/3458744.3474049,8425531}. For example, the only existing work that includes features that characterize correlation between multiple sparse inputs is the Galley framework \cite{deeds_galley_2025}.
Finally, existing autoschedulers fail to take advantage of major known optimizations in sparse computing. No prior autoscheduler is capable of generating sparse programs which write to multiple outputs, and none uses runtime statistics and a cost model to decide where to insert temporary workspaces within fused loop nests \cite{kjolstad_tensor_2019}. Scorch inserts workspaces by a fixed structural rule \cite{yan_fast_2026}, and COAST selects among workspace strategies for fixed kernel templates \cite{sheaff2026scansortportableruntime}.


In this work, we introduce Crow's Nest, an automatic sparse program optimizer that leverages the state of the art in estimation, modeling, and compilation to deliver high-level \textit{and} high-performance sparse array programming. We make the following contributions.

\textbf{Contributions}:
\begin{enumerate}
\item Sparse fusion over python operations beyond + and *, such as max, log, prod, etc. Crow's Nest can fuse sparse tensor expressions over 108/166 (65\%) of Array API operators, far more than any prior framework.
\item Efficient statistics for sparsity estimation. Crow's nest introduces
entirely new sampling and value-preservation based techniques, and is the first
to apply existing techniques such as LPBound and block-uniform estimation in the
context of sparse tensor autoscheduling. All proposed statistics propagate through program dataflow to estimate subsequent results.
\item New, accurate whole-program cost models for format selection and loop ordering.
\item Finch Logic: A high-level IR that represents tensor expressions, supporting progressive specification of fusion and in-place operations, while retaining semantic tensor meaning on each subexpression for rewriting and statistical analysis.
\item An autoscheduler that supports loop fusion, automatically producing kernels with multiple outputs and workspaces inside loops, resulting in the first autoscheduler which can generate Gustavson's algorithm~\cite{gustavson_two_1978} and generalizations thereof on a costed-basis, for all tensor programs.
\end{enumerate}
\FloatBarrier
\section{Background}

In this work, we refer to arrays with $R$ dimensions as $R$-dimensional \textbf{tensors}~\cite{kolda_tensor_2009}. Tensors map integer \textbf{coordinates} to \textbf{values}. We can \textbf{access} the tensor $A$ at the point $ijk$ as $A_{ijk}$, where $i, j$ and $k$ are \textbf{index} variables. When referring to the $r^{th}$ index, $r$ is a \textbf{mode}, like a row or a column. The number of valid indices in a mode $r$ is its \textbf{dimension}, usually referred to as $n_r$.
A \textbf{slice} is the part of a tensor with coordinate of one dimension fixed. Most entries of a sparse tensor are its \textbf{fill value} which is usually zero, and the entries that differ are called \textbf{non-fill} or \textbf{non-zero}.

\subsection{Sparse Tensor Compilers}
A major challenge of sparse computing is writing code that only performs necessary work. Using $x * 0 = 0$ and other algebraic properties, we can easily prove that several iterations of most programs are \textbf{ineffectual} computation that doesn't affect the output. A sparse tensor compiler, such as TACO \cite{kjolstad_taco_2017} or Finch \cite{ahrens_finch_2025}, takes as input a \textbf{program}, some \textbf{formats} (or data structure descriptions for how sparse tensors are stored), and a \textbf{schedule} (or high level execution strategy). It then generates an efficient nest of loops that visits only effectual loop iterations. The program and the formats say \textit{what} to compute but not \textit{how}, therefore many kernels are valid for the same input. The \textit{schedule} is the major remaining decision to be made, the optimizations that say \textit{how} the program should be executed. For sparse data, varying these choices make an asymptotic difference in the runtime of the program \cite{ahrens_autoscheduling_2022}. Since sparse optimizations depend on where the zeros are, all these decisions are data-dependent. There is no single best schedule across different inputs. The task of deciding which schedule to use automatically is referred to as \textbf{autoscheduling}.

Below are the phases of decisions a scheduler has to make, and each kind of choice in a schedule shapes the kernel in its own way.
\begin{itemize}
    \item \textbf{Fusion}: Which operations share a loop nest, which decides whether an intermediate result needs to be computed or several operations can be fused avoiding its creation.
    \item \textbf{Output Format}: How the format for an output or intermediate is chosen, which decides whether it can be written and read from in sequential or non sequential order, and how much memory it takes.
    \item \textbf{Loop order}: Decides the order in which the indices are iterated, which decides which tensors are read \textbf{concordantly} and how many entries has to be stored.
    \item \textbf{Protocols}: How each loop steps through the stored entries of a tensor, which influences the cost of reading several sparse tensors together.
\end{itemize}

Each tensor is stored with its dimensions in a fixed order (Section ~\ref{sec:level_formats}, Figure~\ref{fig:levels}), and its entries are read more efficiently when its dimensions are visited in that same order. A loop nest reads a tensor \textbf{concordantly} when its loops visit the dimensions of that tensor in the same order in which it is stored, and discordantly otherwise. For example, CSR stores rows first, so reading it concordantly loops over the rows first and then over the columns. Reading a tensor against its order requires either looking up each coordinate separately or making a transposed copy of the tensor before reading it. This matters because the loop order decides which tensors are read concordantly, and an order that is concordant for one tensor can be discordant for another.

\subsubsection{Design Space: Fusion}

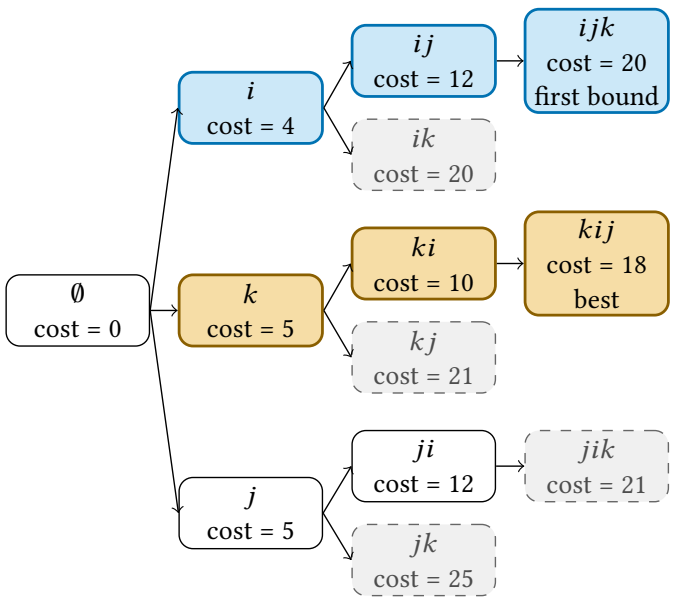
\begin{wrapfigure}{r}{0.4\linewidth}
\vspace{-1em}
\centering
\resizebox{0.8\linewidth}{!}{%
\begin{tikzpicture}[
    grow'=right,
    level distance=1.75cm,
    every node/.style={
        draw,
        rounded corners,
        rectangle,
        align=center,
        minimum width=1.45cm,
        minimum height=0.72cm,
        inner sep=2pt,
        font=\footnotesize
    },
    edge from parent/.style={draw, ->},
    edge from parent path={(\tikzparentnode.east) -- (\tikzchildnode.west)},
    level 1/.style={sibling distance=2.05cm},
    level 2/.style={sibling distance=0.95cm},
    level 3/.style={sibling distance=1.0cm},
    greedy/.style={fill=OI2!30, draw=OI5, thick},
    best/.style={fill=OI1!35, draw=OI1!60!black, thick},
    pruned/.style={fill=black!6, draw=black!60, dashed, text=black!70}
]

\node {$\emptyset$\\cost = 0}
    child { node[greedy] {$i$\\cost = 4}
        child { node[greedy] {$ij$\\cost = 12}
            child { node[greedy] {$ijk$\\cost = 20\\first bound} }
        }
        child { node[pruned] {$ik$\\cost = 20} }
    }
    child { node[best] {$k$\\cost = 5}
        child { node[best] {$ki$\\cost = 10}
            child { node[best] {$kij$\\cost = 18\\best} }
        }
        child { node[pruned] {$kj$\\cost = 21} }
    }
    child { node {$j$\\cost = 5}
        child { node {$ji$\\cost = 12}
            child { node[pruned] {$jik$\\cost = 21} }
        }
        child { node[pruned] {$jk$\\cost = 25} }
    };

\end{tikzpicture}
}
\caption{Index search graph. Blue nodes are the greedy order, orange nodes are the best order, and dashed gray nodes are pruned. Each ordering corresponds to a different fusion.}
\Description{Graph that visualizes index order search.}
\label{fig:search-graph}
\vspace{-1em}
\end{wrapfigure}

A tensor program that sums over several indices can be computed as a whole or in parts, where each part sums (or reduces) out an index and stores an intermediate to be used in a later reduction. These intermediates pose a design challenge: building a large intermediate is wasteful if a sparse tensor in the compute later uses just a small portion of it. Let us take for example $D_{il} = \sum_{j,k} A_{ij} B_{jk}C_{kl}$ where $A$ is sparse and other tensors are dense. Computing $\sum_k B_{jk}C_{kl}$ first builds a large intermediate that $A$ mostly skips over, while forming $\sum_j A_{ij} B_{jk}$ first keeps it small. If $C$ is sparse and rest are dense then the reverse holds.

Variable elimination casts the design space of reduction nesting as a choice between permutations on indices. For each index in order, it sums that index out of the tensors that mention it, storing the results in intermediates and eventually the output. The order of elimination determines which intermediates exist, and it can change the runtime dramatically \cite{deeds_galley_2025}.

\subsubsection{Design Space: Level Formats}

\label{sec:level_formats}

TACO~\cite{kjolstad_tensor_2017}, Finch~\cite{ahrens_finch_2025}, and TEAAL~\cite{nayak_teaal_2023} store a tensor as a tree of fibers \cite{ahrens_finch_2025}. The tree has one level per dimension, so a matrix is a vector of vectors, and each vector at a level is a fiber. A level stores all the fibers of the dimension, and a fiber is named by position within its level. Several popular formats can be expressed in this way~\cite{chou_format_2018}. For example CSR~\cite{eisenstat_yale_1982} would be represented as a dense level over a sparse one. Crow's Nest builds on Finch \cite{ahrens_finch_2025} and we represent formats as Finch does: nested one level inside another, written outermost level first, \texttt{Dense(SparseList(Element(0.0)))} for CSR. 

\input{figures/levels}
Figure~\ref{fig:levels} gives an example. We consider the following level formats as choices:

\begin{itemize}
    \item \textbf{Dense}: Stores every coordinate of its dimension
    \item \textbf{SparseList}: Stores a sorted list of the coordinates that have non-zero entries, together with a pointer array that marks where each fiber's list begins. This is the compressed level of CSR and CSC. As the list is sorted, it can is useful when being written to in a sorted order.
    \item \textbf{SparseHash}: Stores the non-zero coordinates of each fiber in a hash table, so it accepts writes in any order and enables efficient random access
    \item \textbf{SparseByteMap}: Stores a table with one true/false entry for every possible coordinate of each fiber, marking which coordinates are stored so far. A coordinate can be looked up directly and be written in any order, at a memory cost of one entry per possible coordinate, even when the fiber is nearly empty.
\end{itemize}
The innermost level, \textbf{Element}, is the leaf level that stores the values, and its argument is the value of unstored entry, for the CSR example above, \texttt{0.0}.
The choice matters because the memory a tensor takes and the work needed to iterate over it both follow from the number of entries stored at each level of the tree and the way it is stored. 

\subsubsection{Protocols}
\label{sec:protocols}
\input{figures/protocols}
A loop that reads several sparse tensors at once has to line up their stored entries. For example, the dot product $\sum_k a_kb_k$ of two sparse vectors only needs the coordinates $k$ where both vectors store an entry. The search for shared coordinates is co-iteration. The protocol of each access determines how the loop visits entries of that tensor \cite{ahrens_looplets_2023}. Each level can use its own protocol, and the choices made influence the cost of reading several sparse tensors together. The protocols covered by our implementation are (Figure~\ref{fig:protocols}):
\begin{itemize}
    \item \textbf{Walk}: Steps through stored entries one at a time.
    \item \textbf{Gallop}: Searches ahead for the next entry stored by all the tensors that gallop, skipping the entries in between.
    \item \textbf{Follow}: For each loop coordinate, looks up the value.
\end{itemize}

The kind of protocol chosen varies the cost \cite{ahrens_looplets_2023, ahrens_autoscheduling_2022}. If both vectors use \texttt{walk}, the loop is the usual two-finger merge, advancing both the sorted lists in lockstep, so its work grows with the sum of their lengths. If both use \texttt{gallop}, each list jumps ahead to the other, which pays off when one vector stores far fewer coordinates than the other. With \texttt{follow}, the loop asks the tensor for the value at each coordinate it visits, which is cheap when the lookup is cheap, as in a \texttt{Dense} level. Protocol support depends on the format and the loop order, and the cheapest protocol depends on how many entries are stored by the tensor, how they overlap, and architectural costs of the generated code such as branch mispredictions and prefetching strategies.
\input{figures/spgemm_gamma}
\subsubsection{Design Space: Loop Ordering and Workspaces}
Level formats define how a tensor is stored, but the loops over them define how they are read, and the loop order connects both of them. A tensor is usually cheaper to read concordantly. The loop order also decides the order in which the output entries are produced, which matters when the output is stored in a format that needs sorted writes, like \textbf{SparseList}. 

For example, take $C_{ij} = \sum_k A_{ik}B_{kj}$. Its three loops can be nested in six ways, but swapping $i$ and $j$ only changes whether $C$ is built by rows or columns, so what matters is whether the summed index $k$ is placed innermost, outermost or in the middle. These are the three dataflows compared by Gamma~\cite{zhang_gamma_2021}, reconstructed in Figure~\ref{fig:spgemm_gamma} with the loops in Finch notation. Here \verb|for i = _| visits every coordinate of i, and the compiler skips the iterations that read only the fill values.

With $k$ innermost, the inner-product dataflow, each $C_{ij}$ is finished before the next one begins, and the output comes in a sorted order. The downside is that every $(i,j)$ is visited, and for SpGEMM most of these intersections of row $i$ of $A$ with column $j$ of $B$ are empty. $B$ is also read concordantly only if it is stored by column. With $k$ outermost, the outer-product dataflow, column $k$ of $A$ is paired with row $k$ of $B$, and every product computed is needed. But no entry of $C$ is finished until the last $k$, so entries are updated repeatedly in no sorted order, and the partial matrices have to be sorted and merged. Gustavson's algorithm \cite{gustavson_two_1978} puts $k$ in the middle to get the best of both. For each row $i$ of $A$, it adds row $k$ of $B$, scaled by $A_{ik}$, into row $i$ of $C$ for every non-zero $A_{ik}$. Nothing is wasted on empty intersections, only one row of the partial output exists at a time, and both inputs are read by row, so both can be stored as a CSR and read concordantly. However different values of $k$ add to the same $C_{ij}$, so writes to $C$ arrive repeated and out of order. An output like \textbf{SparseList} is only cheap to build when each coordinate is written once and in sorted order, so such writes are expensive.

This is where a \textbf{workspace} helps \cite{kjolstad_tensor_2017}. A workspace is a small temporary tensor that takes out-of-order updates for one slice of the output, and the finished slice is copied into the output once, in order. In Gustavson's, the slice is row $i$ of $C$ (Figure ~\ref{fig:spgemm_gamma}). The workspace $w$ holds that row in a format that accepts writes in any order, such as \textbf{Dense} or \textbf{SparseByteMap}, and after the loops over $k$ and $j$ finish, a last loop copies $w$ into $C_{i,:}$ in sorted order. The same idea applies beyond this example. A workspace lets a program keep a good loop order even when the writes to the output are out of order. Without one, the program has to give up either a good loop order, or store the output in a format that accepts writes in any order, which can be suboptimal and can either take more memory or slow down later reads. A workspace also comes with a cost, since it takes memory, and every finished slice has to be copied into the output. Whether it pays off depends on the sparsity of the inputs, so Crow's Nest treats it as a decision for the autoscheduler to make.

\input{figures/overview_fig_half}
\section{Overview}
All the above choices constrain one another. For example: A loop order that produces output entries out of order, rules out sorted sparse output unless the result is accumulated in a workspace \cite{kjolstad_tensor_2019}, hence the decisions in different phases of scheduling can't be made randomly and influences the following decisions and hence the runtime. We split our autoscheduler into three parts. First, we establish our \textbf{search space}, or the domain in which we wish to optimize. In particular, we introduce a language, finch logic capable of representing each stage of decision making at a high level. Next, we establish our \textbf{cost model}, or the objective to optimize. Since our search space is very large, our cost model must be cheap to evaluate. We introduce several \textbf{sparsity estimators} for the task, and build cost models out of our estimators and fit them to real runtimes. Finally, with our objective set, we define \textbf{search techniques}, or the methods we use to traverse our space of programs. We use a tiered decision making design, with cost models at each level to approximate the result of optimization in the next stage. Figure \ref{fig:overview} gives a summary of the optimization flow.

\needspace{4\baselineskip}
\section{Finch Logic}
\label{sec:finchlogic}

Crow's Nest chooses a schedule before running the program, so it needs a representation of the program that it can reason about. An Array API program leaves every implementation choice to the library, while a Finch kernel has every choice already fixed. Finch logic sits between the two. Array API calls are translated into a Finch Logic plan, our autoscheduler turns it into a scheduled plan, and Finch compiles that plan into a kernel. Finch Logic therefore has to do two things: (i) Express everything the Array API computes, so that the user's programs can be translated into it, and (ii) It must represent every equivalent program the autoscheduler considers, so that Crow's Nest can choose among them.

\input{figures/grammar}
The first requirement of Finch Logic focuses on expressing everything Array API computes, this is set by the programs already written by the user. Crow's Nest is meant to run these programs as they are so every operation a program can call must have a counterpart in Finch Logic. The plan in Figure~\ref{fig:overview} only multiplies and sums, but Array API programs do more than that, which can be expressed with Finch Logic. Each of the following is a behavior of the Array API and how Finch Logic provides support for it:
(All the Finch Logic nodes mentioned below are covered in Section~\ref{sec:syn_sem}, and Figures~\ref{fig:grammar} and~\ref{fig:semantics})
\begin{itemize}
    \item \textbf{Other operators}: \textbf{MapJoin} and \textbf{Aggregate} support operations other than sum and product by taking an operator as an argument.
    \item \textbf{Broadcasting}: \textbf{Reorder} and \textbf{MapJoin} express broadcasting while telling a size-one dimension from a missing one.
    \item \textbf{Transpose}: \texttt{permute\_dims} is supported using \textbf{Reorder}, which modifies a tensor's dimensions.
\end{itemize}
\vspace{-.2cm}

\begin{itemize}
    \item \textbf{Reductions}: \textbf{Aggregate} performs reductions, and carries an explicit initial value.
    \item \textbf{Resulting tensors}: A program creates many intermediate tensors but returns only some of them, so a \textbf{Query} gives a tensor a name that later statements can read, and \textbf{Produces} states which tensors are returned.
\end{itemize}

Second, the autoscheduler chooses among equivalent programs, so the plan must be able to represent all of them. Variable elimination for example on $D=A_{ij}@B_{jk}@C_{kl}$, splits the sum over $j$ and $k$ into two queries (Section~\ref{sec:syn_sem}). The first computes $T_{ik} = \sum_j A_{ij}B_{jk}$, and the second reads $T$ to finish the computation. This only works if $T$ is a complete tensor on its own, not a fragment of the larger expression it came from, which would have no meaning out of the expression. Finch Logic guarantees this by making every expression evaluate to a $\mathit{TableValue}$, a tensor $T$ paired with named dimensions $\vec{i}$. This enables the autoscheduler to rewrite the plan by reorganizing the subexpressions, without changing the meaning of the plan as a whole. Like for example, changing the loop order or the output order deals with permuting the dimensions, which can expressed using \textbf{Reorder}, and fusing queries can be denoted by the usage of \textbf{Fuse} with other supporting Finch Logic nodes. 

Together, these two requirements makes the Finch Logic the Intermediate Representation on which the autoscheduler operates. The Finch Logic Plan that the user's program translates to doesn't have to have any scheduling decisions made, Crow's Nest comes into play here and fixes the appropriate schedule for it which is then compiled by Finch into a kernel (Figure~\ref{fig:overview}). Section~\ref{sec:syn_sem} defines the nodes used here, with their grammar and semantics in Figures~\ref{fig:grammar} and~\ref{fig:semantics}.

\subsection{Finch Logic Syntax and Semantics}
\label{sec:syn_sem}

Figures~\ref{fig:grammar} and~\ref{fig:semantics} give the grammar and semantics of Finch Logic. As discussed in the previous section, the user written program is expressed as a Finch Logic plan, which is an Abstract Syntax Tree whose nodes falls into three categories. \textbf{Atomic nodes} are the leaves of the AST. A \textbf{Field} represents named dimensions of the tensor, an \textbf{Alias} names a tensors in the environment, and a \textbf{Literal} holds a scalar or an operators. \textbf{Expression nodes} evaluate to a $\mathit{TableValue}$, and \textbf{Statement nodes} modifies the program environment $\varepsilon$, which maps aliases to tensors. The last statement of a program is \textbf{Produces}, which returns the resulting tensor of the computation from the final environment. To see how these nodes fit together in a Finch Logic Plan, lets consider a matrix multiplication of sparse matrices $A_{ik}$ and $B_{kj}$ given by \texttt{C = A@B}, its Finch Logic representation is as below:
\[
\begin{aligned}
&\textbf{Plan}(\textbf{Query}(\textbf{Table}(C,(i,j)),\textbf{Aggregate}(+,0,\\
&\quad \textbf{MapJoin}(\cdot,\textbf{Table}(A,(i,k)),\textbf{Table}(B,(k,j))),k)),\textbf{Produces}(C))
\end{aligned}
\]
\begin{figure*}[b]
  \centering
  \footnotesize
  \abovedisplayskip=0pt \belowdisplayskip=0pt
  \def\MathparLineskip{\lineskiplimit=0.3em\lineskip=0.3em}
  \mprset{andskip=1.2em plus 1fil}
  \begin{mathpar}
    \frac{}{\varepsilon,\ \textbf{Literal}(v) \Downarrow v.()}\,\textit{Literal}
    \and
    \frac{}{\varepsilon,\ \textbf{Table}(\textbf{Literal}(v),\ \vec{i}) \Downarrow v.\vec{i}}\,\textit{Table}
    \and
    \frac{\varepsilon(\mathrm{unfused}(x))=T}
    {\varepsilon,\ \textbf{Table}(\textbf{Alias}(x),\ \vec{i}) \Downarrow T.\vec{i}}\,\textit{Table}
    \and
    \frac{
      \varepsilon,\ e \Downarrow  T. \vec{i}
      \quad |\vec{i}| = |\vec{j}|
    }{\varepsilon,\ \textbf{Relabel}(e,\ \vec{j}\,) \Downarrow T.\vec{j}}\,\textit{Relabel}
    \and
    \frac{
      \begin{array}{c}
      \varepsilon, e_j \Downarrow T_j.\vec{i}_j \quad \forall j \in 1 \dots n
      \quad \vec{i} = \vec{i}_1 \cup \dots \cup \vec{i}_n \\[2pt]
      R_{\vec{c}} = \otimes({T_1}_{\vec{c}},\dots,{T_n}_{\vec{c}})
      \quad \mathrm{fill}(R) = \otimes(\mathrm{fill}(T_1), \dots, \mathrm{fill}(T_n))
      \end{array}
    }{\varepsilon, \ \textbf{MapJoin}(\textbf{Literal}(\otimes),e_1, \dots, e_n) \Downarrow R.\vec{i}}\,\textit{MapJoin}
    \and
    \frac{
      \begin{array}{c}
      \varepsilon,\ e_z \Downarrow Z.\vec{k} \quad \varepsilon,\ e \Downarrow T.\vec{i} \quad I' \cap \vec{k} = \emptyset
      \quad \vec{o} = (\vec{i} \setminus I') \cup \vec{k} \\[2pt]
      R_{\vec{c}} = Z_{\vec{c}} \oplus \bigoplus_{c_{i'} \in I'} T_{\vec{c}}
      \quad \mathrm{fill}(R) = \mathrm{fill}(Z)
      \end{array}
    }{\varepsilon,\ \textbf{Aggregate}(\textbf{Literal}(\oplus),\ e_z,\ e,\ I') \Downarrow R.\vec{o}}\,\textit{Aggregate}
    \and
    \frac{
      \begin{array}{c}
      \varepsilon,\ e \Downarrow T.\vec{i}
      \quad \forall m \in \vec{i} \setminus \vec{j}:\ n_m = 1 \\[2pt]
      R_{\vec{c}} = T_{\sigma(\vec{c})} \quad \forall\, \vec{c}
      \quad \mathrm{fill}(R) = \mathrm{fill}(T)
      \end{array}
    }{\varepsilon,\ \textbf{Reorder}(e,\ \vec{j}\,) \Downarrow R.\vec{j}}\,\textit{Reorder}
    \and
    \frac{
      \varepsilon,\ \textbf{Reorder}(e,\ \vec{j}\,) \Downarrow T.\vec{j}
      \quad \varepsilon' = \varepsilon[\mathrm{unfused}(x) \mapsto T]
    }{\varepsilon,\ \textbf{Query}(\textbf{Table}(\textbf{Alias}(x),\ \vec{j}\,),\ e) \Rightarrow \varepsilon'}\,\textit{Query}
    \and
    \frac{
      \begin{array}{c}
      \varepsilon, \ e \Downarrow T.\vec{i} \quad I' = \vec{i} \setminus \vec{j} \\[2pt]
      e' = \textbf{Aggregate}(\textbf{Literal}(\oplus),\ \textbf{Table}(\textbf{Alias}(x),\ \vec{j}\,),\ e,\ I') \\[2pt]
      \varepsilon,\ \textbf{Query}(\textbf{Table}(\textbf{Alias}(x),\ \vec{j}\,),\ e') \Rightarrow \varepsilon'
      \end{array}
    }{\varepsilon,\ \textbf{QueryInto}(\textbf{Table}(\textbf{Alias}(x),\ \vec{j}\,),\ \textbf{Literal}(\oplus),\ e) \Rightarrow \varepsilon'}\,\textit{QueryInto}
    \and
    \frac{\varepsilon,\ s \Rightarrow \varepsilon'}
    {\varepsilon,\ \textbf{Fuse}(f,\ s) \Rightarrow \varepsilon'}\,\textit{Fuse}
    \and
    \frac{
      \varepsilon_0,\ s_1 \Rightarrow \varepsilon_1
      \quad \cdots \quad \varepsilon_{n-1},\ s_n \Rightarrow \varepsilon_n
    }{\varepsilon_0,\ \textbf{Plan}(s_1,\ldots,s_n) \Rightarrow \varepsilon_n}\,\textit{Plan}
    \and
    \frac{
      \varepsilon,\ y_j \Downarrow T_j \quad \forall j \in 1..k
    }{
      \varepsilon,\ \textbf{Produces}(y_1,\ldots,y_k) \Downarrow (T_1,\ldots,T_k)
    }\,\textit{Produces}
  \end{mathpar}
  \caption{Big-step operational semantics of Finch Logic. The environment $\varepsilon$ maps aliases $x$ to tensors. For a \textbf{FusedAlias}, $\mathrm{unfused}(x)$ is the \textbf{HardAlias} it wraps, so both refer to the same thing in $\varepsilon$. A $\mathit{TableValue}$\ $T.\vec{i}$ pairs a tensor $T$ with an ordered tuple of field names $\vec{i}$, and carries a fill value that each rule propagates. Expressions evaluate as $\varepsilon, e \Downarrow T. \vec{i}$. Statements update the environment as $\varepsilon,s \Rightarrow \varepsilon'$, and \textbf{Produces} returns the values of its arguments in the final environment. $T_{\vec{c}}$ reads the coordinates of $\vec{c}$  present in $\vec{i}$, and broadcasts over the absent fields. Protocols are omitted from \textbf{Table} for brevity. In \textbf{Aggregate}, $e_z$ evaluates to the initial value $Z$. In \textbf{Reorder}, $n_m$ is the size of dimension $m$, fields of $\vec{i}$ dropped from $\vec{j}$ must have size $1$, $\sigma(\vec{c})$  permutes coordinates from the field ordering of $\vec{j}$ to that of $\vec{i}$, and fields in $\vec{j}\setminus \vec{i}$ are added as dimensions of size $1$. \textbf{QueryInto} updates an existing alias. \textbf{Fuse} leaves the result unchanged and only marks field $f$ on $s$ for fusion.}
  \label{fig:semantics}
\end{figure*}

\section{Expressing the Array API in Finch Logic}
In the past decade, the adoption of the Python Array API \cite{noauthor_arrayapi_nodate} has allowed for a proliferation of tensor programming systems, but existing implementations of this and similar APIs for structured data suffer from either incompleteness or inefficiency.
These APIs have hundreds of required functions, from mapreduce to slicing and windowing.
Implementing each operation on its own is insufficient, as we must fuse expressions in order to get sufficient performance.  To this end, we have implemented lazy evaluation through tracing, that collects API calls and then computes output when requested by the user. Each call is translated into a Finch Logic expression, as shown for a few functions in Figure~\ref{fig:api_extensible}.
A flexible compiler like Finch, which can produce efficient code for arbitrary operations between inputs in a wide variety of formats, is the missing piece needed to implement the full tensor API for structured data with competitive performance.

\begin{figure}[t]
\small
\begin{minipage}[t]{0.54\textwidth}
\vspace{0pt}
\textbf{Lowering to Finch Logic}\\[0.3em]
\footnotesize
$\begin{array}[t]{@{}l@{}}
  \texttt{sum(A, axis=1)} = \textbf{Aggregate}(+,\, 0,\, \textbf{Table}(A,\, i_1, \ldots, i_d),\, i_2) \\[0.5em]
  \texttt{matmul(A, B)} = \textbf{Aggregate}(+,\, 0,\, \textbf{MapJoin}(\cdot,\, \textbf{Table}(A,\, i, j),\, \\
  \quad \textbf{Table}(B,\, j, k)),\, j) \\[0.5em]
  \texttt{argmin(A)} = \textbf{MapJoin}(\mathit{last},\, \textbf{Aggregate}(\mathit{minby},\, (\infty, n),\, \\
  \quad \textbf{MapJoin}(\mathit{tuple},\, \textbf{Table}(A,\, i),\, \textbf{Table}(\mathit{arange}(n),\, i)),\, i)) \\[0.5em]
  \texttt{vector\_norm(A)} = \textbf{MapJoin}(\mathit{root},\, \\
  \quad \textbf{Aggregate}(\mathit{sqadd},\, (0, 0),\, \textbf{MapJoin}(\mathit{square},\, \textbf{Table}(A,\, i)),\, i)) \\[0.5em]
  \texttt{where(C, A, B)} = \textbf{MapJoin}(\mathit{ifelse},\, \textbf{Table}(C,\, i),\, \\
  \quad \textbf{Table}(A,\, i),\, \textbf{Table}(B,\, i))
\end{array}$
\end{minipage}\hfill
\begin{minipage}[t]{0.44\textwidth}
\vspace{0pt}
\textbf{Helper operators}\\[0.3em]
\footnotesize
$\begin{array}[t]{@{}l@{}}
  \mathit{minby}((a, i), (b, j)) = \\
  \quad \begin{cases}
    (a, i) & a < b \lor (a = b \land i \le j) \\
    (b, j) & \text{otherwise}
  \end{cases} \\[0.6em]
  \mathit{square}(x) = \begin{cases}
    (0, 0) & x = 0 \\
    (1, |x|) & \text{otherwise}
  \end{cases} \\[0.6em]
  \mathit{sqadd}((a, s), (b, t)) = \begin{cases}
    (a + b (t/s)^2,\, s) & s > t \\
    (a (s/t)^2 + b,\, t) & s < t \\
    (a + b,\, s) & \text{otherwise}
  \end{cases} \\[0.8em]
  \mathit{root}((a, s)) = s \sqrt{a} \\[0.5em]
  \mathit{ifelse}(c, a, b) = \begin{cases}
    a \text{ if } c \\
    b \text{ otherwise}
  \end{cases}
\end{array}$
\end{minipage}

\vspace{0.5em}
\hrule
\vspace{0.4em}
\begin{minipage}{\textwidth}
\footnotesize\raggedright
\textbf{Supported Array API functions (108/166):}
\texttt{abs}, \texttt{acos}, \texttt{acosh}, \texttt{add}, \texttt{all}, \texttt{any}, \texttt{argmax}, \texttt{argmin}, \texttt{asin}, \texttt{asinh}, \texttt{astype}, \texttt{atan}, \texttt{atan2}, \texttt{atanh}, \texttt{bitwise\_and}, \texttt{bitwise\_invert}, \texttt{bitwise\_left\_shift}, \texttt{bitwise\_or}, \texttt{bitwise\_right\_shift}, \texttt{bitwise\_xor}, \texttt{broadcast\_arrays}, \texttt{broadcast\_to}, \texttt{ceil}, \texttt{clip}, \texttt{conj}, \texttt{copysign}, \texttt{cos}, \texttt{cosh}, \texttt{count\_nonzero}, \texttt{divide}, \texttt{empty}, \texttt{empty\_like}, \texttt{equal}, \texttt{exp}, \texttt{expand\_dims}, \texttt{expm1}, \texttt{floor}, \texttt{floor\_divide}, \texttt{full}, \texttt{full\_like}, \texttt{greater}, \texttt{greater\_equal}, \texttt{hypot}, \texttt{imag}, \texttt{isfinite}, \texttt{isinf}, \texttt{isnan}, \texttt{less}, \texttt{less\_equal}, \texttt{linalg.cross}, \texttt{linalg.matmul}, \texttt{linalg.matrix\_norm}, \texttt{linalg.matrix\_transpose}, \texttt{linalg.outer}, \texttt{linalg.tensordot}, \texttt{linalg.vecdot}, \texttt{linalg.vector\_norm}, \texttt{log}, \texttt{log10}, \texttt{log1p}, \texttt{log2}, \texttt{logaddexp}, \texttt{logical\_and}, \texttt{logical\_not}, \texttt{logical\_or}, \texttt{logical\_xor}, \texttt{matmul}, \texttt{matrix\_transpose}, \texttt{max}, \texttt{maximum}, \texttt{mean}, \texttt{meshgrid}, \texttt{min}, \texttt{minimum}, \texttt{moveaxis}, \texttt{multiply}, \texttt{negative}, \texttt{nextafter}, \texttt{not\_equal}, \texttt{ones}, \texttt{ones\_like}, \texttt{permute\_dims}, \texttt{positive}, \texttt{pow}, \texttt{prod}, \texttt{real}, \texttt{reciprocal}, \texttt{remainder}, \texttt{round}, \texttt{sign}, \texttt{signbit}, \texttt{sin}, \texttt{sinh}, \texttt{sqrt}, \texttt{square}, \texttt{squeeze}, \texttt{std}, \texttt{subtract}, \texttt{sum}, \texttt{tan}, \texttt{tanh}, \texttt{tensordot}, \texttt{trunc}, \texttt{var}, \texttt{vecdot}, \texttt{where}, \texttt{zeros}, \texttt{zeros\_like}
\end{minipage}
\caption{Lowerings of selected Array API functions to Finch Logic (left) and the helper operators they use (right). $A$ is a vector of length $n$ in \texttt{argmin}, \texttt{vector\_norm}, and \texttt{where}, and $\mathit{last}$ returns the last element of a tuple. $\mathit{square}$ represents $x^2$ as a pair $(a, s)$ with $x^2 = a s^2$, so that the norm can be accumulated without overflow. Finch Logic understands declared properties and rewrite rules for all of these functions, enabling fusion over 108 operators. In contrast, Scorch \cite{yan_fast_2026} can fuse only \texttt{add}, \texttt{matmul}, \texttt{multiply}, \texttt{tanh}.} \label{fig:api_extensible}
\end{figure}

\section{Statistical Sparsity Estimation}
\label{sec:stats}
Sparse data arise in many forms, from randomly distributed non-zero entries to patterned sparsity such as diagonal and banded matrices and several other forms as shown in Figure~\ref{fig:matrix_structure}. The sparsity pattern matters because inputs with the same number of non-zeros can produce outputs of different sizes, and the size of intermediate results drives the cost of the schedule. Since these sizes unknown until the program runs, Crow's Nest estimates them. A sparsity estimate is an approximation of the non-zeros in a tensor, computed from the pattern of its inputs without executing the program. Crow's Nest computes one for every intermediate tensor in the Finch Logic Plan, and it is used to score candidate logical plans without executing them, choosing the cheapest one to proceed.

\subsection{Sparsity Estimator Interface}

Sparsity estimates are derived bottom-up through the Finch-Logic plan. This works because Finch Logic was specifically designed so that each expression evaluates to a well-defined tensor, even when a workspace is fused across loops. So the number of non-zeros in a tensor that an expression evaluates to can be estimated without materializing any intermediate tensor.

Throughout this section, $n_r$ is the size of the dimension $r$ of a tensor $A$, and $\mathrm{fill}(A)$ is its fill value which is usually $0$. The sparsity pattern of $A$ is a tensor over the same dimensions that is $1$ where $A$ is non-zero and $0$ elsewhere. In all the sections below $A,B$ and $C$ represent the pattern of the tensors, not values. Finch Logic described $\mathit{TableValue}$
with tensor $A$ and dimensions $\vec{i}$, here we refer to these dimensions as set, which is a collection of indices that name the particular dimensions in the tensor. So $A_i$ refers to pattern tensor $A$ with its dimension set $i$. We read $1$ as true and $0$ as false, so the same pattern can be used in boolean formulas. The number of non-zero entries in A is denoted by $\mathrm{nnz_A} =\sum_{i...}A_{i...}$, summed over the whole tensor.

The rules by which Finch Logic affects sparsity are given in Table~\ref{tab:boolean_ops}, this table maps each operator to a boolean formula. In addition to estimating the sparsity of intermediate formats, we can also use Finch Logic expressions to characterize the iteration spaces of loops, or other costs in the program.

\begin{table}[t]
\centering
\small
\begin{tabular*}{\linewidth}{@{}l@{\extracolsep{\fill}}lcl@{}}
\toprule
Condition & Finch Logic & & Boolean form \\
\midrule
$\otimes$ annihilates fill & $C.\vec{i} = \textbf{MapJoin}(\otimes, A.\vec{j}, B.\vec{k})$ & $\rightarrow$ & $C_{i...} = A_{j...} \wedge B_{k...}$ \\
$\otimes$ does not annihilate fill & $C.\vec{i} = \textbf{MapJoin}(\otimes, A.\vec{j}, B.\vec{k})$ & $\rightarrow$ & $C_{i...} = A_{j...}\vee B_{k...}$ \\
fill is an identity of $\oplus$ & $B.\vec{i} = \textbf{Aggregate}(\oplus, A.\vec{j}, \vec{k})$ & $\rightarrow$ & $B_{i...} = \exists_ {k...}\, A_{{i...},{k...}}$ \\
$\oplus$ annihilates fill & $B.\vec{i} =  \textbf{Aggregate}(\oplus, A.\vec{j}, \vec{k})$ & $\rightarrow$ & $B_{i...} = \forall_ {k...}\, A_{{i...},{k...}}$ \\
 & \textbf{Relabel}, \textbf{Reorder} & $\rightarrow$ & pattern renamed or permuted \\
\bottomrule
\end{tabular*}
\caption{Finch Logic operations over sparsity patterns.}
\label{tab:boolean_ops}
\end{table}
\subsection{Sparsity Estimators}
\label{sec:sparsity_estimators}

Estimating the size of intermediate results has been a classic problem in both sparse linear algebra and databases for decades, but existing estimators only cover a part of what sparse tensor programs require. Cohen's estimator~\cite{cohen_structure_1998} and MNC~\cite{sommer_mnc:_2019} predict non-zero counts for sparse matrix expressions, but both are limited to two-dimensional matrices, not tensors. Galley~\cite{deeds_galley_2025} brings estimation to tensor programs with a uniform estimator and a degree-constraint estimator, but it does not examine how they behave on structured patterns like blocked, banded and so on, that commonly appear in scientific computing data. Database cardinality estimators typically rely on simplifying assumptions such as uniformity and independence, which are frequently wrong on real data~\cite{leis_query_2018}. No single assumption fits every pattern, so we support multiple estimators that captures different structural correlation, giving finer grained estimates for the patterns that arise in practice (Figure~\ref{fig:matrix_structure}). Some of our estimators are novel. To our knowledge, Blocked Uniform estimator is the first to bring block-wise density estimation  to tensors and arbitrary operators. Value Preservation (VP) Estimator is the first use of the value-preservation assumption for sparse tensors. Our Sampling Estimator is novel for tensor expressions with operators beyond sum and product, whereas existing sparsity sampling estimators handle only matrix products and sums~\cite{sommer_mnc:_2019, sheaff2026scansortportableruntime}. All our estimators operate in an offline model. Each builds a sketch, which is a compact approximation of a tensor's sparsity pattern, once at the beginning of optimization, and reuses it multiple times in subsequent sparsity queries. This allows us to reuse sketches of common intermediate subexpressions. The following subsections describe each estimator, and Table~\ref{tab:stats_table} gives the rule each estimator applies for every operation in Table~\ref{tab:boolean_ops}.

\begin{figure}[tb]
    \centering
    \includegraphics[width=0.95\textwidth]{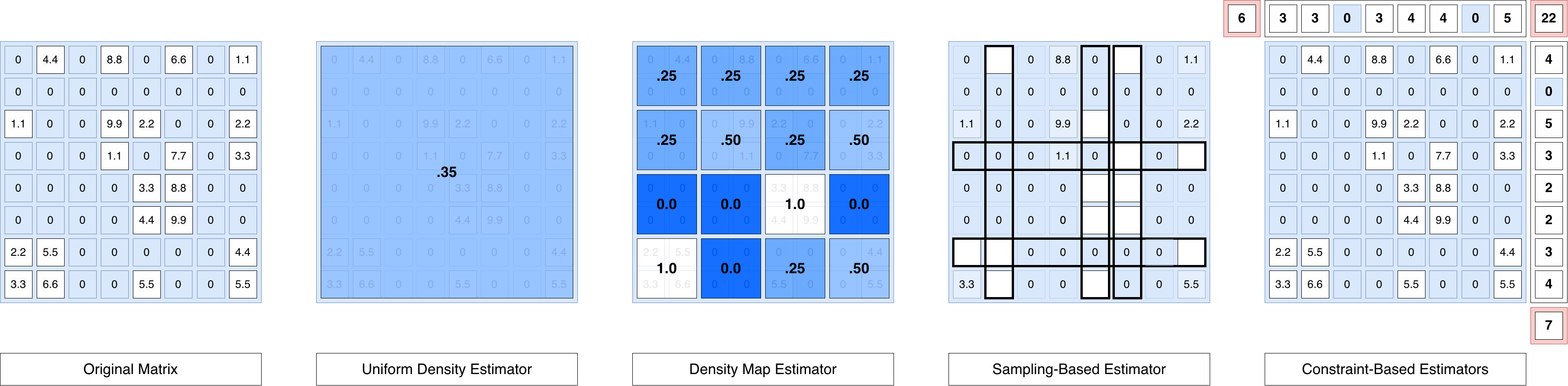}
    \Description{Various statistical estimators}
    \caption{Various statistical estimators}
    \label{fig:statistics}
\end{figure}

\subsection{Boolean Representation of Finch Logic For Statistical Estimation}

\subsubsection{Dense Estimator}
\label{sec:dense_stats}
The dense estimator for an $R$-dimensional tensor $A$ assumes all entries are non-zero, storing only the field sizes $n_{A,1},\dots,n_{A,R}$. Its transfer rules and estimates are given in Table~\ref{tab:stats_table}

\subsubsection{Uniform Estimator}
\label{sec:uniform_stats}
The uniform estimator for an $R$-dimensional tensor $A$ assumes nonzeros occur with equal probability $p^{(A)} = \mathrm{nnz_A} / \prod_{r=1}^R n_r$.

For an aggregate over fields $k$, let $n_k = \prod_{r \in k} n_r$ be the number of elements we reduce over. The transfer rules and estimate are given in Table~\ref{tab:stats_table}

\subsubsection{Blocked Uniform Estimator}
\label{sec:blocked_uniform}
Many matrices arising in scientific applications have spatial clustering of nonzeros. For example, banded matrices have nonzeros along the diagonal (Figure ~\ref{fig:matrix_structure}), or blocked matrices in finite element applications have nonzeros in tightly concentrated blocks. The Blocked Uniform estimator partitions the tensor into a grid of blocks and applies a uniform model per block, summing the estimates across blocks. This helps to capture spatial sparsity patterns that our other spatially unaware models miss.

Each dimension $r$ is cut into at most $K$ blocks of width at least $w$, so a block has size $m_r = n_r/\max(1,\min(K,\lfloor n_r/w\rfloor))$ along $r$. A block $b = (b_1,\dots,b_R)$ is named by its block numbers, where $b_r \in \{1,\dots,n_r/m_r\}$ is the position of the block along dimension $r$, and the block holds the entries $i$ with $(b_r-1)m_r < i_r \le b_rm_r$ for every field $r$. The size of the block is chosen to model the structure as precisely as possible without imposing too much of a computational burden. Too few a blocks miss local structure, too many blocks take too long to process. 
\begin{equation}
    p^{(A)}_{b} = \frac{\sum_{(b_r-1)m_r < i_r \le b_rm_r} A_{i...}}{\prod_r m_r}
\end{equation}

Each operation applies Uniform rule to every block (Table~\ref{tab:stats_table})

\subsubsection{Degree Constraint Estimator}
\label{sec:dc_stats}
Computes degree constraints which tracks the maximum number of non-zero entries that can appear when that dimension is fixed, yielding upper-bounds on sparsity. The DC estimator for an $R$-dimensional tensor $A$ characterizes sparsity using a set of degree constraints $\mathcal{D}_A$, producing an upper bound on the number of non-zeros. Let $I$ be the set of all dimensions of $A$, and let $X$ and $Y$ be subsets of $I$. A degree constraint $D^{(A)}_{X|Y} = d$ states that for any fixed value of indices $X$, at most $d$ values of the fields $Y$ have a non-fill entry. Formally, $D^{(A)}_{X|Y} = \max_{X} \sum_{Y}A_{X..Y..}$.
For each tensor, $2R+1$ constraints are computed, two per field and one global, $\mathcal{D}_A = \{D^{(A)}_{\emptyset|x},\ D^{(A)}_{x|I}\}_{x \in I} \cup \{D^{(A)}_{\emptyset|I}\}$, where $D^{(A)}_{\emptyset|x}$ is the number of values of field $x$ with at least one non-fill entry, $D^{(A)}_{x|I}$ is the maximum non-fill count per slice when $x$ is fixed, and $D^{(A)}_{\emptyset|I}=\mathrm{nnz_A}$. Finally, we estimate an upper bound on the number of non-fill values using the minimum weight path from $\emptyset$ to $I$ in the DC graph, where each constraint $D^{(A)}_{X|Y}$ is an edge from $X$ to $Y$ with weight $d$, and the weight of a path is the product of its edge weights, capped by the product of the size of the dimensions:
\begin{equation}
    \min\Bigl(\prod_{r=1}^{R} n_r,\ \min_{\text{path}:\emptyset \rightarrow I}\ \prod_{(X|Y) \in \text{path}} D^{(A)}_{X|Y}\Bigr)
\end{equation}

\subsubsection{$\ell_p$-Bound Estimator}
\label{sec:lp_bound}
Recent work in database systems has improved on the degree constraint estimator by incorporating more detailed information about the frequency distribution of values within a table, i.e. $\ell_p$ norms~\cite{DBLP:journals/pacmmod/KhamisNOS24}. This bound is computed by constructing and solving a linear program where each input statistic becomes a linear constraint. In our setting, we gather $\ell_p$ norms on the frequency distribution of non-fill values within sub-tensors, and we use this machinery to prove upper bounds on the number of non-fill values in the output of a finch logic query. When propagating these norms across a Finch Logic program, we follow an identical strategy as in the case of degree constraints, which are in fact the $\ell_\infty$ norm. In Fig.~\ref{fig:statistics}, we simply view each DC, $D^{(A)}_{X|Y}$, as a vector of $\ell_p$ norms and take all operations to be elementwise on these vectors.

\subsubsection{Value Preservation Estimator}
\label{sec:vp_stats}
Value preservation assumes that when two tensors are joined over a shared dimension, every value of that dimension in the tensor with fewer values also appears in the other, so the join discards none of them. Based on this assumption we model the Value Preservation(VP) estimator. The VP estimator for an $R$-dimensional tensor $A$ tracks two parameters: the number of non-zeros $\kappa_A$ and, for each dimension $r$, the number $D^{(A)}_{r}$ of non-empty slices along $r$, where a slice is non-empty if it contains at least one non-zero
\begin{equation}
    \kappa_A = \sum_{i...} A_{i...} = \mathrm{nnz_A}, \qquad D^{(A)}_{r} = \max_{i_r} \sum_{i_1...i_{r-1},i_{r+1},...i_n} A_{i...}
\end{equation}
These are the DC constraints $D^{(A)}_{\emptyset|I}$ and $D^{(A)}_{\emptyset|r}$. The transfer rules and estimates are shown in Table~\ref{tab:stats_table}

\begin{table}[p]
\centering
\scriptsize
\setlength{\tabcolsep}{5pt}
\setlength{\arraycolsep}{1.5pt}
\renewcommand{\arraystretch}{1.28}
\newcolumntype{Q}[1]{>{\raggedright\arraybackslash}p{#1\linewidth}}
\begin{tabular}{@{}Q{0.125}Q{0.18}Q{0.24}Q{0.365}@{}}
\toprule
\textbf{Boolean form} & \textbf{Dense} & \textbf{Uniform} & \textbf{Blocked Uniform} \\
\midrule
\textbf{Initial tensor}\newline \emph{defined on $A$} &
$n^{(A)}_{r}$ = size of field $r$ &
$p^{(A)} = \dfrac{\sum_{i...} A_{i...}}{\prod_r n_r}$ &
$p^{(A)}_{b} = \dfrac{\displaystyle\sum\limits_{\scriptstyle (b_r-1)m_r < i_r \le b_rm_r}\hspace{-3.6em}\,A_{i...}\hspace{3.6em}\rule[-2.2ex]{0pt}{0pt}}{\displaystyle\prod_r m_r}$\newline $m_r = n_r\ /\max(1, \min(K, \lfloor n_r/w \rfloor))$ \\
\midrule
$C_{i...} = A_{j...} \wedge B_{k...}$ &
$n^{(C)}_{r} = \begin{cases} n^{(A)}_r & r \in j \\ n^{(B)}_r  & r \in k\setminus j \end{cases}$ &
$p^{(C)} =p^{(A)} * p^{(B)}$ &
$p^{(C)}_{b} = p^{(A)}_{b_j} * p^{(B)}_{b_k}$ \\[10pt]
$C_{i...} = A_{j...} \vee B_{k...}$ &
same as above &
$p_C = 1 - (1-p^{(A)})(1-p^{(B)})$ &
$p_{C,b} = 1 - (1-p^{(A)}_{b_j})(1-p^{(B)}_{b_k})$ \\
\midrule
$B_{i...} = \exists_{k...}\, A_{{i...},{k...}}$ &
$n^{(B)}_r = n^{(A)}_r$\newline $\forall r \in j\setminus k$ &
$p^{(B)} = 1-(1-p^{(A)})^{n_k}$\newline $n_k = \prod_{r \in k} n_r$ &
$p^{(B)}_{b} = 1 - \prod\limits_{a_r = b_r\,\forall r \in i} (1-p^{(A)}_{a})^{m_k}$\newline $m_k = \prod_{r \in k} m_r$ \\[8pt]
$B_{i...} = \forall_{k...}\,  A_{{i...},{k...}}$ &
same as above &
$p^{(B)} = {p^{(A)}}^{\,n_k}$ &
$p^{(B)}_{b} = \prod\limits_{a_r = b_r\,\forall r \in i} {p^{(A)}_{a}}^{\,m_k}$ \\
\midrule
\textbf{Estimate}\newline of $\mathrm{nnz_A}$ &
$\prod_{r=1}^{R} n^{(A)}_{r}$ &
$p^{(A)} \prod_{r=1}^{R} n_r$ &
$\sum_b p^{(A)}_{b} \prod_r m_r$ \\
\bottomrule
\end{tabular}

\vspace{8pt}
\begin{tabular}{@{}Q{0.125}Q{0.235}Q{0.33}Q{0.23}@{}}
\toprule
\textbf{Boolean form} & \textbf{DC/$\mathbf{\ell_p}$} & \textbf{VP} & \textbf{Sampling} \\
\midrule
\textbf{Initial tensor}\newline \emph{defined on $A$} &
$D^{(A)}_{X|Y} = \max_X\sum_YA_{X..Y..}$\newline $\ell_p$:\quad$ (\sum_X(\sum_{Y} A_{X..Y..})^p)^{\frac{1}{p}}$ &
$\kappa_A = \mathrm{nnz_A} = \sum_{i...} A_{i...}$\newline $D^{(A)}_{r} = \max_{i_r} \sum_{i_1...i_{r-1},i_{r+1},...i_n} A_{i...}$ &
$N_{A,i} = A_{i...} \prod_r S_{r,i_r}$\newline $S_{r,i_r} = \mathbf{1}[u_{r,i_r} < 2^{-f_{A,r}}]$\newline $u_{r,i_r} \in \mathcal{U}(0,1)$ \\
\midrule
$C_{i...} = A_{j...} \wedge B_{k...}$ &
$D^{(C)}_{X|Y} =$\newline $\min(D^{(A)}_{X|Y},\ D^{(B)}_{X|Y})$\newline $\forall X,Y \subseteq i$ &
$\kappa_C \approx \dfrac{\kappa_A\,\kappa_B}{\max_{s \in j \cap k}(D^{(A)}_{s},\,D^{(B)}_{s})}$\par\vspace{5pt}
$D^{(C)}_{x} =$\newline $\begin{cases} \min(n_x,\,D^{(A)}_{x},\,D^{(B)}_{x}) & x \in j \cap k \\ \min(n_x,\,D^{(A)}_{x},\,\kappa_C) & x \in j \setminus k \\ \min(n_x,\,D^{(B)}_{x},\,\kappa_C) & x \in k \setminus j \end{cases}$ &
$N_{C,i} = N_{A,j} * N_{B,k}$ \\[10pt]
$C_{i...} = A_{j...} \vee B_{k...}$ &
$D^{(C)}_{X|Y} = \min\bigl($\newline
$\ D^{(A)}_{X|Y\cap j}\prod_{z\in Y\setminus j} n_z$\newline
$\ +\,D^{(B)}_{X|Y\cap k}\prod_{z\in Y\setminus k} n_z,$\newline
$\ \prod_{z\in Y} n_z\bigr)$\newline $\forall X,Y \subseteq i$ &
$\kappa_C \approx \kappa_A + \kappa_B$ if $j=k$; otherwise\newline
$\ \kappa_A \prod_{x \in k\setminus j} n_x\ +$\newline
$\ \kappa_B \prod_{x \in j\setminus k} n_x$\par\vspace{5pt}
$D^{(C)}_{x} =$\newline $\begin{cases} \min(n_x,\,D^{(A)}_{x} + D^{(B)}_{x}) & x \in j \cap k \\ n_x & x \notin j \cap k \end{cases}$ &
$N_{C,i} = N_{A,j} \prod_{l \in k\setminus j} S_{l,i_l}$\newline
$\ +\,N_{B,k} \prod_{l \in j\setminus k} S_{l,i_l}$\newline
$\ -\,N_{A,j} * N_{B,k}$ \\
\midrule
$B_{i...} = \exists_{k...}\, A_{{i...},{k...}}$ &
$D^{(B)}_{X|Y} = D^{(A)}_{X|Y}$\newline $\forall X,Y \subseteq i$ &
$\kappa_B \approx \min\bigl(\kappa_A,\ \prod_{x \in j\setminus k} D^{(A)}_{x}\bigr)$\par\vspace{5pt}
$D^{(B)}_{x} = D^{(A)}_{x}\ \ \forall x \in j\setminus k$ &
$N_{B,i} = \sum_{k...} N_{A,j}$ \\[8pt]
$B_{i...} = \forall_{k...}\, A_{{i...},{k...}}$ &
$D^{(B)}_{X|Y} = D^{(A)}_{X|Y}$\newline $\forall X,Y \subseteq i$ &
same as above &
$N_{B,i} = (\prod_{l \in k} n_l)\ \cdot$\newline $\ \min_{x \in k} \mathbf{1}[N_{A,j}>0]$ \\
\midrule
\textbf{Estimate}\newline of $\mathrm{nnz_A}$ &
$\min\bigl(\prod_{r=1}^{R} n_r,$\newline $\ \min_{\text{path}:\emptyset \rightarrow I}$\newline $\ \ \prod_{(X|Y) \in \text{path}} D^{(A)}_{X|Y}\bigr)$ &
$\kappa_A$ &
distinct-count estimator \cite{haas_estimating_1998} with $q$, divided by $p$ (Section ~\ref{sec:sampling})\\
\bottomrule
\end{tabular}
\caption{Finch Logic operations implemented by different sparsity estimators. Each row is the boolean formula of an operation in Table~\ref{tab:boolean_ops}, and each column gives how an estimator updates its statistics for that formula. In the initial row, $I$ is the set of all fields of $A$ and $A_{i...}$ is 1 where $A$ is non-fill and 0 elsewhere. For Blocked Uniform, $m_r$ is the block size along field $r$ (each field is cut into at most $K$ blocks of width at least $w$), $b_r$ is the block number along it, $b_j$ and $b_k$ are the blocks along the fields $j$ and $k$. In the aggregate rows, $a$ is a block of $A$ with block numbers $a_r$. If $\oplus$ neither annihilates nor is an identity on the fill, Uniform uses $p_B = 1$ and Sampling uses $N_{B,i} = (\prod_{l \in k} n_l)\,\exists N_{A,j}$, while the other estimators use the same rule as above.}
\label{tab:stats_table}
\end{table}
\subsubsection{Sampling Estimator}
\label{sec:sampling}
Sampling is among the most basic methods of statistical estimation, but to our knowledge no sketch has been proposed for sparse tensor equations. Our sampling estimator is based on sampling approaches to count-distinct estimation \cite{cormode_synopses_2011}, where the count-distinct operator occurs after all of the joins.

Existing sampling-based theory for distinct elements estimates the number of distinct elements of a multiset from a sample~\cite{haas_estimating_1998}, using frequencies $F_c$, the number of distinct elements that appear exactly $c$ times in the sample. We apply this to aggregates by treating nonzeros coordinates in a tensor expression as a multiset, where the output coordinates are set elements and the number of times they appear in an aggregation their multiplicity. Unfortunately, while we can estimate the number of distinct outputs in an aggregate, the estimate does not produce another sample we can propagate through the computation. Sampling approaches for distinct-counts only apply to the situation where the aggregate happens at the root of the expression tree. We therefore delay aggregation until estimation time and track which dimensions will eventually be aggregated, which is like redistributing quantifiers over boolean expression as we go.

Our sketch has two kinds of dimensions: (i) ``Bound'' dimensions, which are represented explicitly with a tensor, and (ii) ``Free'' dimensions, the ones we aggregate over, which are stored only as count of multiplicities. Every value $i_r$ of every field $r$ gets a fixed random number $u_{r,i_r} \in \mathcal{U}(0,1)$, shared by all tensors that have the field $r$, so that the coordinates sampled by joins are the same. The mask $S_{r,i_r} = \mathbf{1}[u_{r,i_r} < 2^{-f_{A,r}}]$ keeps that value, so each value is kept with probability $2^{-f_{A,r}}$. A sample sketch is a $\mathit{TableValue}$ $N_{A,i}$ over the bound dimensions $i$. Its value at a coordinate is a count: the number of sampled non-fill entries of $A$ that land on that coordinate once the free dimensions $k$ are summed out, as in $N_{B,i} = \sum_k N_{A,j}$ (Table~\ref{tab:stats_table}). For a matrix whose columns are a free dimension, the count of a row is the number of its sampled non-fill entries.

It also stores the product of the sampling probabilities of the summed dimensions, $q = \prod_{l \in j} 2^{-f_{A,l}}$.

When we initially sketch a tensor $A$ there are no free dimensions, so $N_{A,i} = A_{i...} \prod_r S_{r,i_r}$: a non-fill entry survives only if all its coordinate values are kept. We keep sketches small: whenever a sketch has more than 10{,}000 non-fill entries, we increase $f_{A,r}$ by one, halving the keep probability, for the field $r$ with the most non-fill values, and repeat until the sketch fits. When two sketches are combined, each shared field is first lowered to the smaller of its two probabilities so that both keep the same coordinates. The rules for the operations are given in Table~\ref{tab:stats_table}

We estimate the number of non-zeros in two steps. First, we calculate the frequencies $F_c$ as a histogram over $N$ and use a distinct-count estimator \cite{haas_estimating_1998} with probability $q$ to correct for output coordinates whose entries were all lost because the summed dimensions were sampled. Second, we divide by the probability that a bound coordinate survives, $p = \prod_{r \in i} 2^{-f_{A,r}}$, to scale back up.

\section{Cost Models}\label{sec:costmodels}
Crow's Nest is unique in its direct use of cost models. Each stage of optimization optimizes a clear cost model based on the statistical estimators described above. We propose three levels of cost modeling, one for each level of optimization. At the highest level of scheduling, factorization, we optimize the total number of FLOPs performed. During loop ordering, we optimize a linear cost model with features not just for the number of flops performed, but also the number of iteration and galloping steps required to find intersecting loops. The features in the loop ordering stage assumes that all formats will be fully sparse and use galloping intersections, which keeps the loop ordering optimization safe but efficient. Finally, at the last level of optimization, we train a linear model on the precise number of iterations used by each kind of protocol, and the storage and iteration effects of each kind of format. Because changing formats from dense to sparse has a tendency to affect iteration and protocol costs across the whole program, protocols and formats are optimized jointly.

\subsection{FLOPS cost}
Our first stage of optimization is similar to that of Galley \cite{deeds_galley_2025}. Because so many optimization choices are yet to be made, we make the choice to minimize the optimistic asymptotic cost of an expression, costing each plan by the minimum number of operations required to compute it. We caution the reader that this may not necessarily be realistic! For example, if we wish to take the dot product between two sparse vectors, if the vectors share no nonzero locations between them, the output could be computed as zero without performing any operations. However, information-theoretic lower bounds state that we must at least read information proportional to the size of one of the inputs \cite{dasgupta_sparse_2012}. Similar multidimensional upper bounds quantify the worst-case costs of co-iteration in higher-dimensional settings \cite{ngo_worst-case_2018}, but upper bounds may be too pessimistic. Instead, when computing a reduction \[
    Q = \textbf{Query}(\textbf{Table}(C,i...),\ \textbf{Aggregate}(\oplus,\,z,\,E,\,k...))
\]
we define the cost to be
\[
    C_{\mathit{FLOPS}} = \begin{cases}
    \mathit{nnz}(E) + 10\, \mathit{nnz}(C) & \text{if } \mathit{nnz}(C) \text{ fits in RAM} \\
    \infty & \text{otherwise}
    \end{cases}
\]
wherever we can prove that the compiler can elide aggregation over the fill value of $E$. The extra $\mathit{nnz}(C)$ term is a penalty for added storage costs. 
\begin{figure}[tb]
\small
\begin{minipage}[t]{0.42\linewidth}
\centering
$\begin{aligned}[t]
    & C_{\mathit{Pigeon}}(Q, (l..., j)) \\
    & \quad = w_{\mathit{iters}}\, \mathit{nnz}(E_{l...,j|m...}) \\
    & \quad + w_{\mathit{ops}}\, N^{(j)}\, \mathit{nnz}(E_{l...|j,m...}) \\
    & \quad + w_{\mathit{outputs}}\, \mathbf{1}[\,j \in \{i...\}\,]\, \mathit{nnz}(C_{l...,j|m...}) \\
    & \quad + w_{\mathit{lookups}}\, N^{(j)}\, \mathit{nnz}(E_{l...,j|m...}) \\
    & \quad + w_{\mathit{dense}}\, n_j\, \mathit{nnz}(E_{l...|j,m...}) \\
    & \quad + w^{c}_{\mathit{seq}}\, \mathbf{1}[\,j \in \mathit{seq}\,]\, \mathit{nnz}(E_{l...,j|m...}) \\
    & \quad + w^{c}_{\mathit{scatter}}\, \mathbf{1}[\,j \notin \mathit{seq}\,]\, |\mathcal{W}|\, \mathit{nnz}(E_{l...,j|m...}) \\
    & \quad + w^{c}_{\mathit{region}}\, \mathbf{1}[\,j \notin \mathit{seq},\ \mathcal{W} \neq \emptyset\,] \textstyle\prod_{r \in \mathit{scatter}} n_r \\
    & \quad + w^{c}_{\mathit{distinct}} \textstyle\sum_{d \in \mathcal{W}} \mathit{nnz}(\exists_{i_{d+1},\ldots,i_R}\, C_{i_1,\ldots,i_R}) \\
    & \quad + w_{\mathit{const}}
\end{aligned}$
\end{minipage}\hfill
\begin{minipage}[t]{0.57\linewidth}
\centering
$\begin{aligned}[t]
    & C_{\mathit{Protocol}}(Q, t, d, (l..., j)) \\
    & \quad = w_{\mathit{exec}}\, \mathit{nnz}(E_{l...|j,m...}) \\
    & \quad + w_{\mathit{iters}}\, \mathit{nnz}(E_{l...,j|m...}) \\
    & \quad + w_{\mathit{visits}}\, \mathbf{1}[\,\pi = \mathit{walk}\,]\, \mathit{nnz}(E_{l...|j,m...} \wedge A^{(t)}_{l...,j|m...}) \\
    & \quad + w_{\mathit{visits}}\, \mathbf{1}[\,\pi = \mathit{gallop}\,] \textstyle\min_{s}\, \mathit{nnz}(E_{l...|j,m...} \wedge A^{(s)}_{l...,j|m...}) \\
    & \quad + w_{\mathit{visits}}\, \mathbf{1}[\,\pi \notin \{\mathit{walk}, \mathit{gallop}\}\,]\, \mathit{nnz}(E_{l...,j|m...}) \\
    & \quad + w_{\mathit{parents}}\, \mathit{nnz}(\exists_{\{l...\} \setminus \{x_1, \ldots, x_{d-1}\}}\, E_{l...|j,m...}) \\
    & \quad + w_{\mathit{distinct}}\, \mathit{nnz}(\exists_{\{l...\} \setminus \{x_1, \ldots, x_{d-1}\}}\, (E_{l...|j,m...} \wedge A^{(t)}_{l...,j|m...})) \\
    & \quad + w_{\mathit{const}}
\end{aligned}$
\end{minipage}\par
\begin{minipage}[t]{0.42\linewidth}
\caption{The Pigeon cost of the loop prefix $l..., j$ of $Q$.}
\label{fig:pigeon}
\end{minipage}\hfill
\begin{minipage}[t]{0.57\linewidth}
\caption{The protocol cost of accessing level $d$ of $A^{(t)}$ with protocol $\pi$ at the loop prefix $l..., j$ of $Q$, where $s$ ranges over the galloped tensors.}
\label{fig:protocol_cost}
\end{minipage}
\end{figure}
\subsection{Pigeon Cost}
Our cost model for loops is named after the autoscheduler we take the features from, Pigeon \cite{ahrens_asymptotic_2021}. The cost model is defined on each loop prefix in the program, so that a dynamic programming search might be able to optimize the sum. When fitting such a model, we cannot empirically time the theoretical charges we assign to an individual loop prefix. This presents a challenge for fitting non-differentiable models, such as random forests, etc. For simplicity, we fit a linear model to our loop ordering prefixes. We consider each loop prefix of the query $Q$ formed by outer loops over fields $l...$ and an innermost loop over $j$, where the right-hand side $E$ reads $N$ tensors $A^{(1)}, \ldots, A^{(N)}$, $N^{(j)}$ of which have the field $j$, and $m...$ are the remaining fields. For convenience, let $E_{l...,j|m...}$ be the pattern of $E$ when each of its arguments is quantified existentially over $m...$ separately, and likewise $A_{l...,j|m...}$ for a single tensor $A$. Let $C$ store the output fields as $i_1, \ldots, i_R$, let $\mathit{seq}$ be the longest run $i_1, \ldots, i_f$ that $l..., j$ begins with and $\mathit{scatter}$ the rest. The Finch compiler will only traverse scatter writes once all of the indices needed to traverse a prefix of the fiber tree are defined, so let $\mathcal{W} = \{d : j \in \{i_1, \ldots, i_d\} \subseteq \{l..., j\}\}$ be the levels of $C$ written at $j$. Write terms have weights $w^{c}$, where $c = \mathit{large}$ if $j \notin \mathit{seq}$ and $\prod_{r \in \mathit{scatter}} n_r > \rho$ for a tuned $\rho$, and $w^{\mathit{large}}_{\mathit{region}} = 0$. We introduce the stratification on $\rho$ in order to allow the loop orderer to see the effect of a potential workspace optimization later in the code. We can then define the Pigeon cost model as in Figure~\ref{fig:pigeon}, where we have treated galloping optimistically as before. In the formatting cost model, we will get precise about the cost of each type of iteration.
\subsection{Protocol Cost Model}
To select the proper formats and protocols for the resulting tensor at runtime, the autoscheduler needs to estimate two interconnected things. Firstly, how much memory a format will use to store a tensor, and how much work it will take to iterate over that tensor during computation. Changing formats changes both the available iteration protocols and the number of explicitly stored entries at each level of the fiber tree. We say a level format is ``filtering'' if the level stores only nonzero children. Note that even though a bytemap level stores a dense bytemap at its level, it is still filtering because it uses the bytemap to restrict iteration to all-zero children, while dense levels cannot filter. Our new protocol cost model is also a stratified linear regression on features. The protocol cost model is broken into terms based on the cost of an individual access at a particular loop prefix, allowing optimizers to optimize storage of a particular tensor across its entire lifetime in a program. The protocol cost model is stratified to have different constants across different protocols and level formats, we leave this complexity out of its presentation. We do, however, add a term $p$, representing the number of stored parents at the corresponding level of the tensor, and a term $e$, representing the number of executions of the parent prefix of the loop, both of which depend on the filtering qualities of prior levels in the tree.

We price the access of level $d$ of $A^{(t)}$, which stores the fields $x_1, \ldots, x_R$, at the loop over $j$, the last of $x_1, \ldots, x_d$ in the loop order, with protocol $\pi$, as in Figure~\ref{fig:protocol_cost}.
Writes are handled using the $w_{\mathit{seq}}$, $w_{\mathit{scatter}}$, $w_{\mathit{region}}$, and $w_{\mathit{distinct}}$ terms from the Pigeon cost model. 

Additionally, we can use our statistics to produce an estimate of the storage of a tensor. When $Q$ writes $C$, which stores the fields $i_1, \ldots, i_R$ in levels of formats $\kappa_1, \ldots, \kappa_R$ above an element level,
\[
\begin{aligned}
    C_{\mathit{storage}}(Q) &= \sum_{d=1}^{R} S_d + w_{\mathit{vals}} P_{R+1} + w_{\mathit{vbytes}} P_{R+1}\, b_{\mathit{val}}, \\
    S_d &= \begin{cases}
        w_{\mathit{pos}} P_d + w_{\mathit{slots}} P_d\, n_{i_d} & \kappa_d = \mathit{Dense} \\
        w_{\mathit{pos}} P_d + w_{\mathit{slots}} P_d\, n_{i_d} + w_{\mathit{entries}} L_d + w_{\mathit{pbytes}} (P_d + 1 + L_d)\, b_{\mathit{pos}} & \kappa_d = \mathit{SparseByteMap} \\
        w_{\mathit{pos}} P_d + w_{\mathit{entries}} L_d + w_{\mathit{pbytes}} (P_d + 1)\, b_{\mathit{pos}} + w_{\mathit{ibytes}} L_d\, b_{\mathit{idx}} & \text{otherwise}
    \end{cases}
\end{aligned}
\]
where $L_d = \mathit{nnz}(\exists_{i_{d+1}, \ldots, i_R}\, C_{i_1, \ldots, i_R})$ is the prefix non-fill count of $C$ at level $d$, the positions entering level $d$ are $P_1 = 1$ and $P_{d+1} = P_d\, n_{i_d}$ if $\kappa_d$ is $\mathit{Dense}$ or $\mathit{SparseByteMap}$ and $L_d$ otherwise, and $b_{\mathit{pos}}$, $b_{\mathit{idx}}$, and $b_{\mathit{val}}$ are the byte sizes of positions, indices, and values.

\subsection{Fitting}

We fit the weights of both models using linear regression on all possible sparse-matrix, sparse-matrix contractions. Indices are included on each combination of inputs with a fixed probability, and tensors are generated with logarithmically scaled dimensions. We train our models using a generalization of RMAT \cite{chakrabarti_r-mat_2004} to tensors \cite{li2019pasta}, and choose each seed as an outer product of independently generated skew vectors $\{0.5-\delta, 0.5+\delta\}$. This allows us to get a good mix of correlations between inputs, because when the skews align on the shared dimension the randomly generated tensors will be nonzero in the same places more often. After generating, we reject samples to obtain a uniformly logarithmic skew on the output tensors. When tuning the protocol model, we fix a random loop order and train all combinations of formats and protocols. When tuning the loop model, we try all loop orders and use our format optimizer to select formats and protocols.

\begin{figure}[t]
\centering
\hspace*{\fill}\begin{minipage}[t]{0.42\linewidth}
  \centering
  \includegraphics[width=\linewidth]{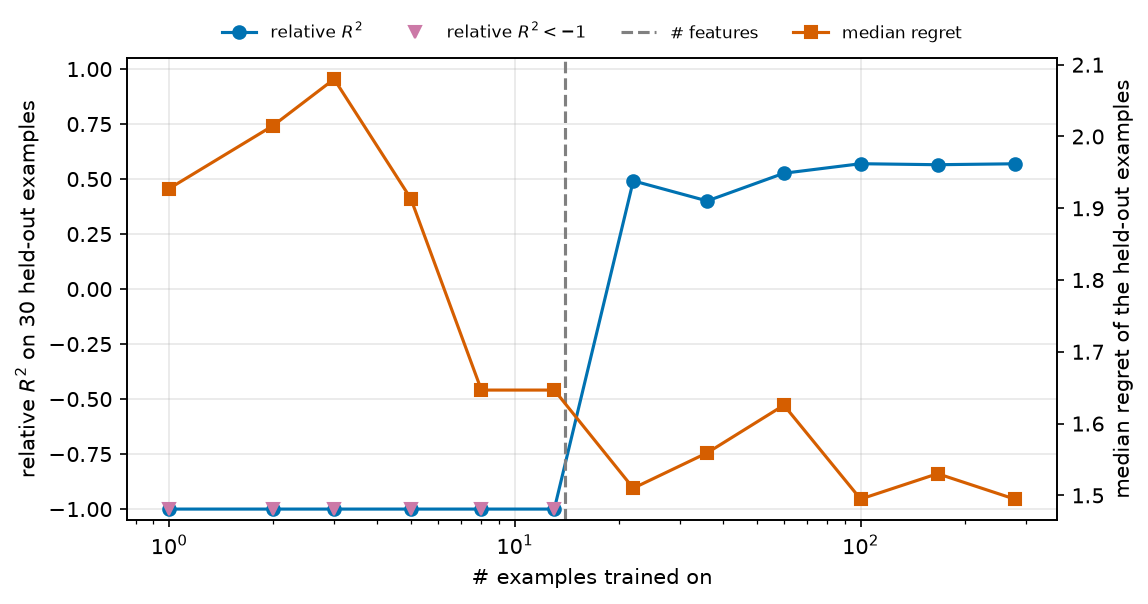}\\
  {\footnotesize (a) Pigeon cost model}
\end{minipage}\hspace*{\fill}
\begin{minipage}[t]{0.42\linewidth}
  \centering
  \includegraphics[width=\linewidth]{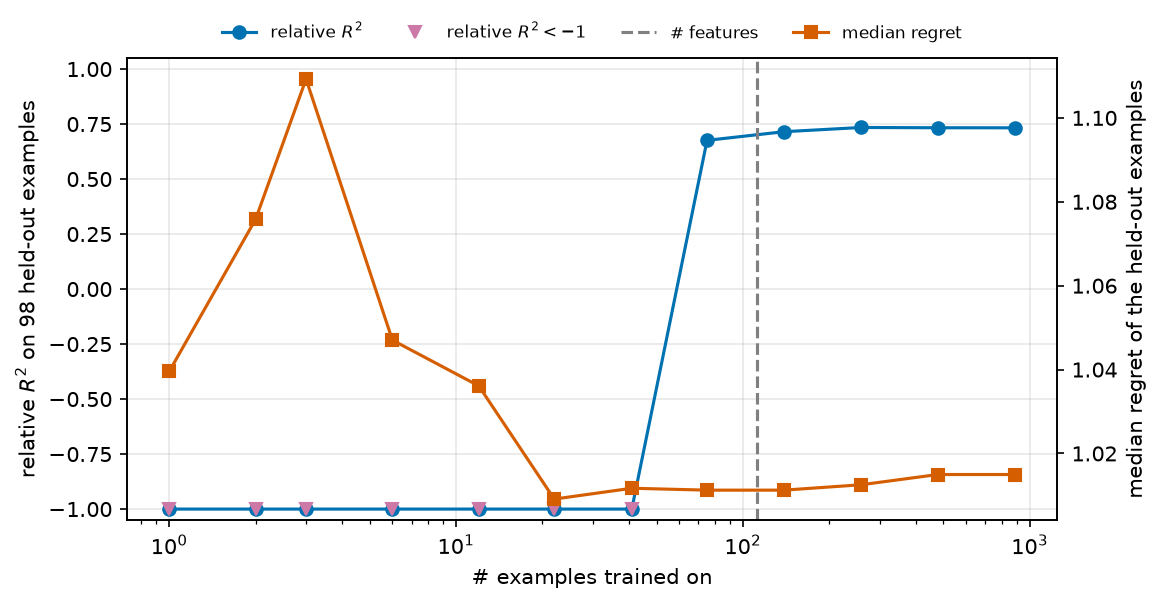}\\
  {\footnotesize (b) Protocol cost model}
\end{minipage}\hspace*{\fill}
\caption{Learning curves of the Pigeon (a) and protocol (b) cost models. Each example times every option of one scheduling decision, and each model is fit to growing subsets of the examples and scored on a held-out tenth of them. The left axis shows the $R^2$ under relative error, with values below $-1$ clipped to $-1$. The right axis shows the median regret, the runtime of the option the model predicts to be fastest over that of the fastest option. The dashed line marks the number of features of each model.}
\Description{Two side-by-side learning curve plots, each with relative R squared on top and median regret on the bottom, against the number of training examples on a log scale.}
\label{fig:learning_curves}
\end{figure}

We fit the weights of both models to measured runtimes under relative error, so that the longest runtimes do not outweigh the rest. Figure~\ref{fig:learning_curves} shows how each fit improves with the number of examples it is trained on.

\section{Index Order Search}
\label{sec:search}
Places in Crow's Nest are where optimization decisions are reduced to searches over index order:

\textbf{Variable Elimination.} During the factorization pass, Crow's Nest determines which operations to fuse and how to push aggregates down into an expression. Different factorization decisions can dramatically affect the time and memory required, and the decision space is large. To avoid treating this as a general rewriting problem, Crow's Nest follows the variable elimination framework introduced in~\cite{deeds_galley_2025}. Under this approach, the problem of aggregate push down is reduced to finding the optimal elimination order on the variables. Once an elimination order has been identified, the plan is extracted by iteratively finding the minimal sub-expression required to eliminate a variable, computing it, and substituting it with the result.

\textbf{Loop Ordering.} Given a factorization, each query is then transformed into a single compute kernel, and this kernel needs to have its loop order defined. Due to the filtering of sparse inputs, different loop orders can produce widely varying runtimes, so identifying the optimal one is crucial. This portion of the Crow's Nest optimizer similarly optimizes over the ordering of the loop variables.

\textbf{Fusion and Workspaces} : Once the loop orders are fixed, Crow's Nest decides where to fuse and where to add workspaces. It merges loops that traverse the same tensor into one loop as this doesn't change the result, and a single pass serves both. When a query writes its sparse output out of order, it accumulates each slice in a small workspace and copies it in order, and the cost model decides whether the workspace is kept.
\subsection{Search Techniques}

\begin{wrapfigure}{R}{0.45\linewidth}
    \centering
    \includegraphics[width=\linewidth]{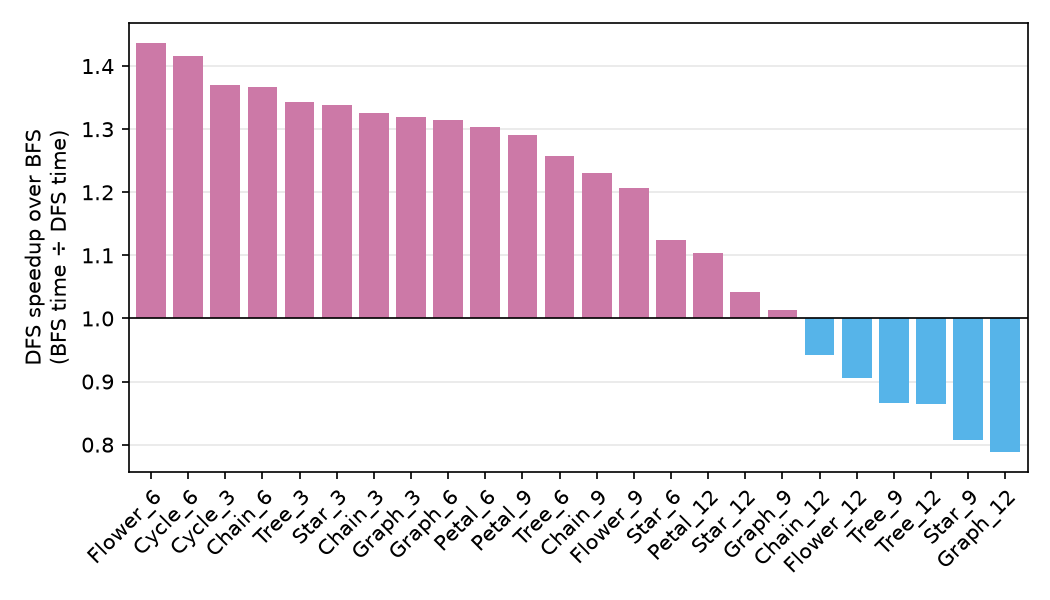}
    \caption{Optimization Time Comparison BFS vs DFS}
    \label{fig:bfs_vs_dfs}
\end{wrapfigure}
We rely on a shared optimization framework for these problems because they share a few critical properties. First, they are monotonic, i.e. a partial order has a strictly lower cost than any completion of it. In the factorizer, this is due to the partial order representing a subset of the queries that any completion would have to compute. In the loop orderer, the iterations of the loops in a prefix will never be constrained by the inner loops, so the sum of all the loop's iterations can only grow as inner loops are added. This allows us to prune partial orders which exceed the cost of any plan found so far. Second, they both satisfy \emph{prefix set optimality}. Suppose that you have an optimal order $i_1,...,i_j,i_{j+1},...,i_k$, then $i_1,\ldots, i_j$ must be the optimal partial order for that set of variables. Otherwise, the superior partial order could be inserted into the expression and produce a strictly cheaper overall plan, leading to a contradiction. In essence, the cost of later indices only depends on the set of prior indices not on their order. This enables us to perform dynamic programming over sets of variables rather than orders, reducing the search complexity from $O(k!)$ to $O(2^k)$. We detail the search algorithms leveraging these properties below:
    
\textbf{BFS.} The BFS search algorithm has two phases. It first runs a greedy to get an upper bound on the optimal cost, then it performs dynamic programming over increasingly large sets of indices. In each iteration, it takes sets of indices of size $k$ which have an existing optimal prefix and extends their optimal prefix by a single index, trying all remaining indices. This can be viewed as a breadth-first traversal of the search graph depicted in Fig.~\ref{fig:search-graph}.

\textbf{DFS.} Branch-and-bound DFS searches for the optimal elimination order using depth first traversal over variables. Branch-and-bound DFS uses dynamic programming over an unordered set of eliminated variables. Each memo stores the best cost seen for a set of variables in any order. Memo entries are extended by using Greedy, eliminating the next cheapest variable that has not been chosen before. Once a complete order is found, it becomes the upper bound. Any complete order discovered after that point with a lower cost becomes the new upper bound. Entries are pruned when they exceed the cost of any permutation of that order seen so far. In Fig.~\ref{fig:bfs_vs_dfs}, we compare the two on a set of subgraph counting problems~\cite{DBLP:conf/sigmod/ParkKBKHH20}. DFS is faster than BFS on \searchDFSWins{} of the \searchProblems{} problems, by up to \searchDFSMaxSpeedup$\times$, but slower on \searchDFSLosses{} of the larger ones (\searchDFSLossMinVertices{} to \searchDFSLossMaxVertices{} vertices), where its speedup falls as low as \searchDFSMinSpeedup$\times$.

\section{Evaluation}
\begin{figure}
    \centering
    \includegraphics[width=.85\linewidth]{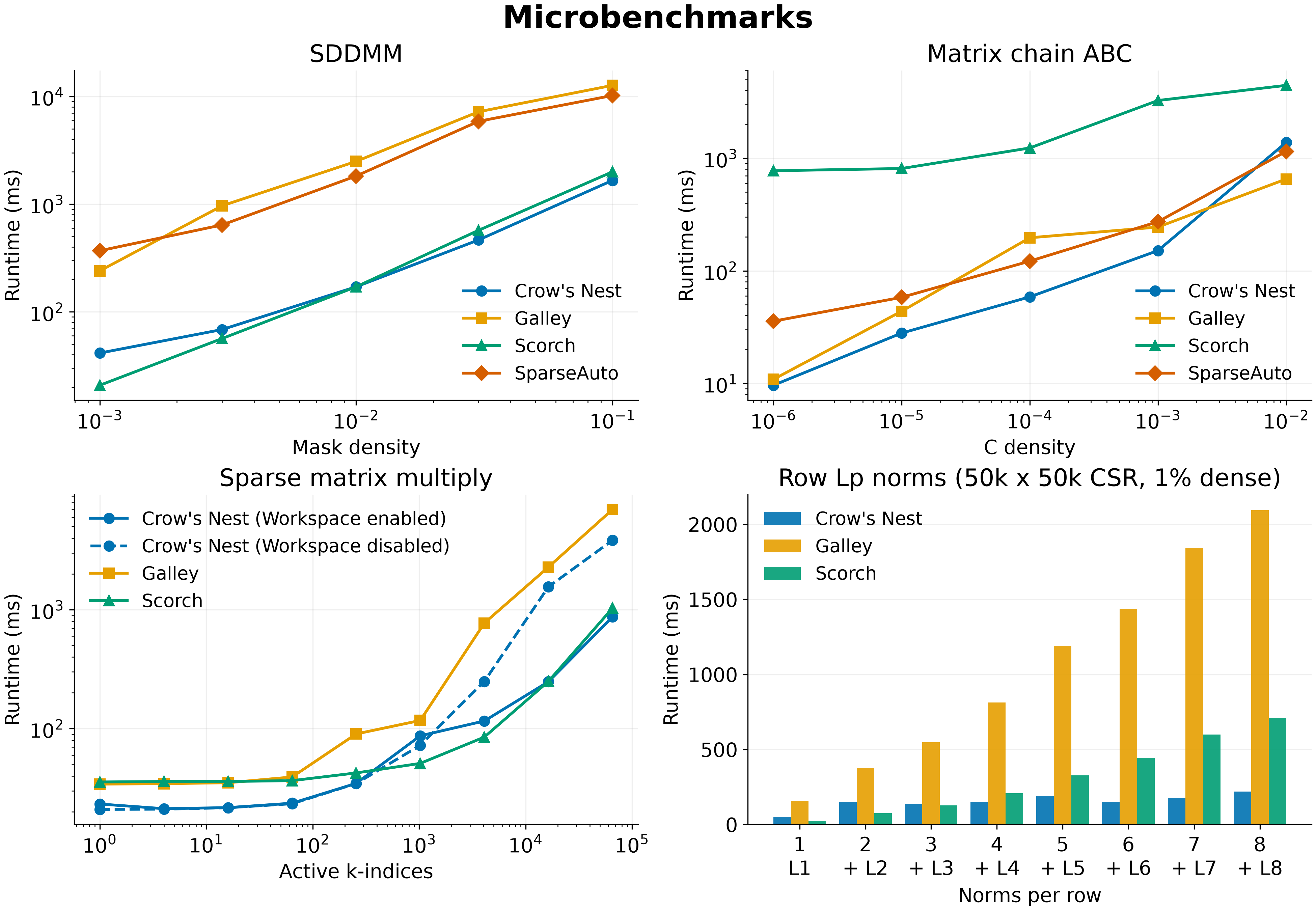}
    \caption{Single-threaded runtime (ms) of Crow's Nest, Galley, Scorch, and SparseAuto on SDDMM, a matrix chain multiplication, SPGEMM, and computing $L_p$ norms.}
    \label{fig:microbenchmark_all}
\end{figure}
We ran these experiments on nodes of the PACE Phoenix cluster, each with two Intel Xeon Gold 6226 processors (24 cores in total), and each job was assigned to an individual node. Wherever it is not otherwise stated, we used $\ell_p$ stats with a 5\% additive uniform stats tiebreaker for Crow's Nest. All the plots are available and can be generated with the source code available on GitHub Repository \cite{finchlitebenchmarks}.

\subsection{Microbenchmarks}
To demonstrate the impact of Crow's Nest's optimizations on small problems, we ran a series of microbenchmarks which we present below. In these experiments, we compare against other general purpose sparse autoschedulers including Scorch, SparseAuto, and Galley.

\textbf{SDDMM.} We run sampled dense-dense matrix multiplication with an inner dimension of 128 and outer dimensions $20{,}000 \times 20{,}000$. Crow's Nest successfully fuses the kernel and produces efficient writes to a CSR sparse output by transposing one of the dense inputs, beating SparseAuto and Galley by \sddmmLow--\sddmmHigh$\times$. Further, Crow's Nest matches the highly optimized implementation in Scorch at densities of $1\%$ and above, though Scorch is up to \sddmmScorchSlower$\times$ faster at lower densities.

\textbf{Matrix Chain.} In this experiment, we set matrices A and B to uniformly random 1\% sparsity, and we vary the sparsity of C along the X axis. Because Scorch does not reorder the matrix multiplication, its runtime is dominated by the multiplication of A and B which are far larger. In contrast, Crow's Nest performs the BC multiplication first, resulting in a significant improvement over Scorch at every density of C, and over SparseAuto at lower densities. At the densest setting, however, Crow's Nest is \chainGalleyLoss$\times$ slower than Galley and \chainSparseAutoLoss$\times$ slower than SparseAuto.

\textbf{SpGEMM.} We run Sparse-Sparse matrix multiplication on two matrices with outer dimensions of roughly 4 million, shared dimension roughly 131k, and 16 non-zero entries per row/column. Along the X axis, we vary the number of non-zero rows/columns in A and B to alter their sparsity. Further, we show Crow's Nest with and without the workspace optimization that enables Gustavson's algorithm~\cite{gustavson_two_1978,zhang_gamma_2021}. With up to around $10^2$ active k-indices, the workspace optimization does not pay off, and Crow's Nest correctly chooses not to use a workspace. At \spgemmNoGainUpTo{} indices the workspace still does not help, and enabling it makes Crow's Nest slightly slower. From \spgemmSwitch{} indices on, the workspace pays off, and Crow's Nest shifts plans to utilize a workspace, running up to \spgemmGain$\times$ faster than without it. In doing so, it is able to beat Galley at almost all points and match Scorch on the more dense settings.

\textbf{Computing $\ell_p$ Norms.} To demonstrate the benefit of Crow's Nest's loop fusion, we consider the example of calculating the $\ell_p$ norms of each row of a sparse matrix. Without fusion, computing each norm requires a separate scan of the input matrix. With the fusion optimization, all norms can share a single read of the input. Over the X axis, we vary how many norms are computed from 1 to 8. We observe that Crow's Nest runtime grows only  \normsCrowsNestGrowth$\times$ , while Galley's grows \normsGalleyGrowth$\times$ and Scorch's \normsScorchGrowth$\times$ as the norms increase. Scorch is faster than Crow's Nest when computing only a few norms, but Crow's Nest is faster from \normsCrowsNestBeatsScorchFrom{} norms on.

\begin{figure}
    \centering
    \includegraphics[width=.85\linewidth]{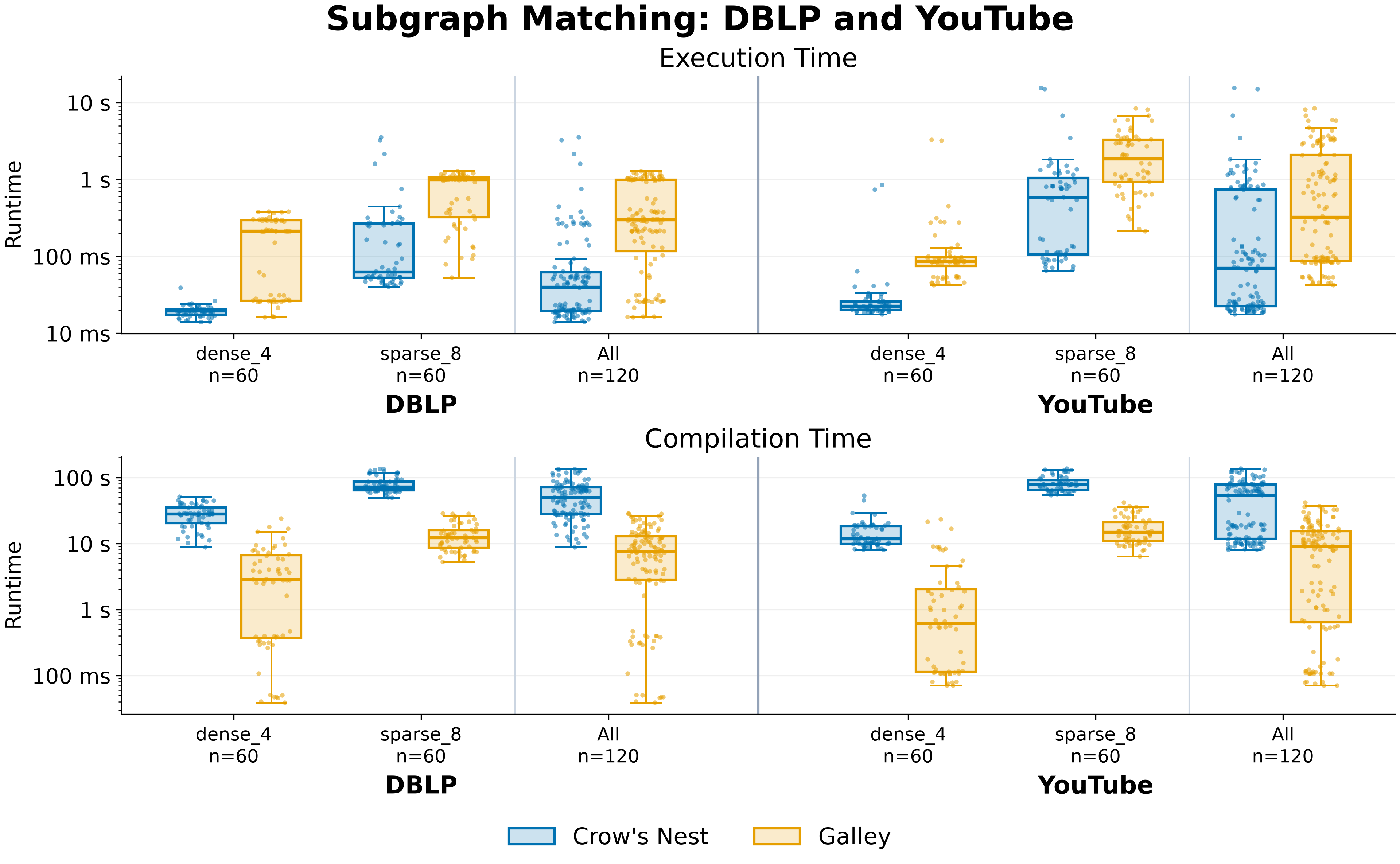}
    \caption{Subgraph Matching}
    \label{fig:subgraph}
\end{figure} 

\begin{figure}
    \centering
    \includegraphics[width=.85\linewidth]{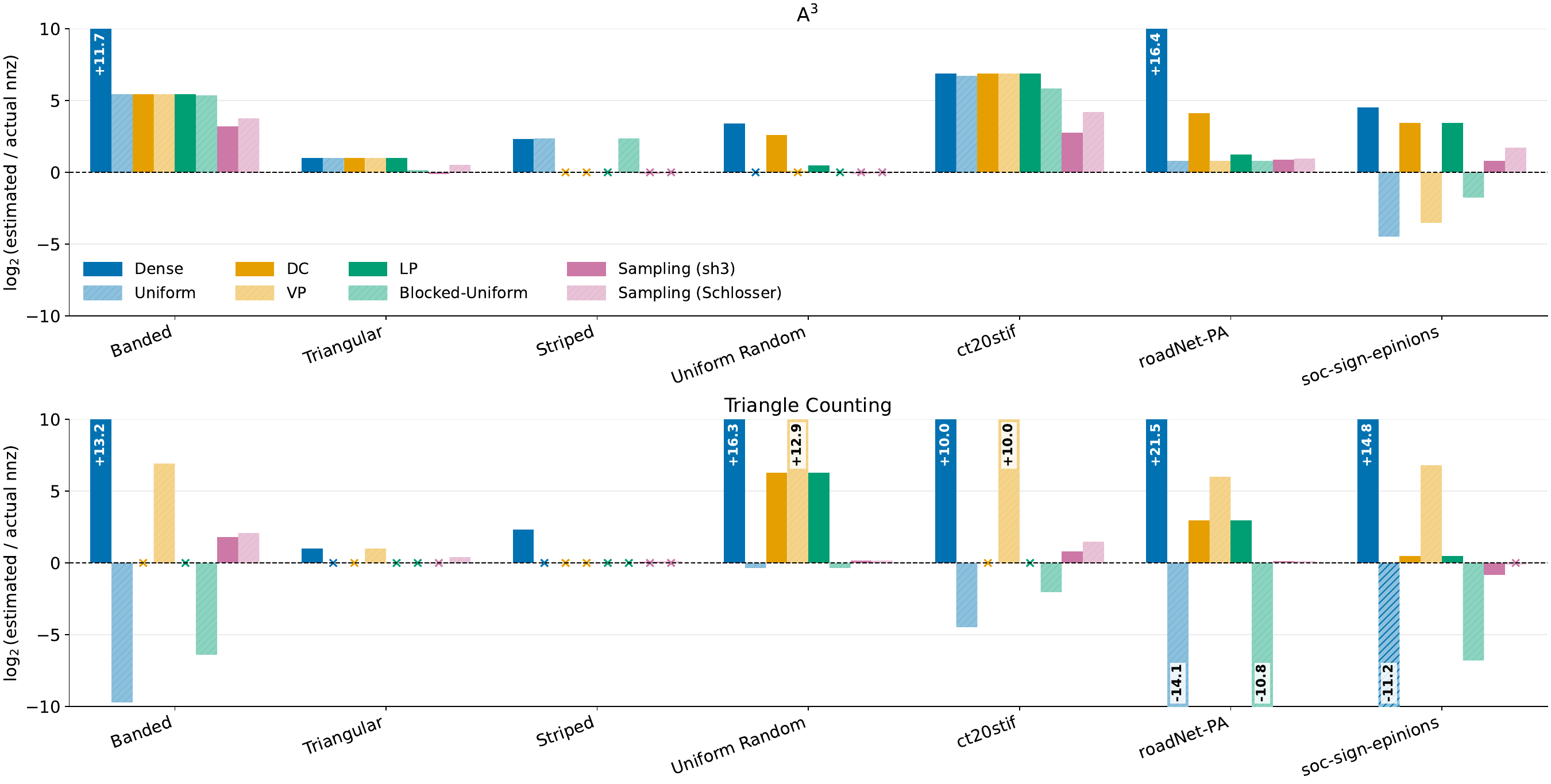}
    \caption{Statistics Microbenchmark}
    \label{fig:stats_result}
\end{figure}

\subsection{Subgraph Counting}
To stress the ability of Crow's Nest to optimize large, complex programs, we run it on the subgraph counting benchmark~\cite{DBLP:conf/sigmod/Sun020}. The results are shown in Fig.~\ref{fig:subgraph}. Finding subgraphs in this benchmark is equivalent to a large einsum where subgraph vertices become index variables and edges become matrix factors. As in \cite{deeds_galley_2025}, we limit the DBLP and YouTube benchmarks to subgraphs with at most \subgraphMaxVertices{} vertices. Further, we report both the warm-run execution time and the compilation time for both methods. Crow's Nest had a \textbf{\speedupDBLP}$\times$ lower geomean execution time than Galley on DBLP (\queriesDBLP{} queries) and a \textbf{\speedupYouTube}$\times$ lower geomean execution time on YouTube (\queriesYouTube{} queries), where each speedup is the geometric mean of Galley's time over Crow's Nest's time on each query, and a query that a system did not finish counts as the \subgraphTimeout-second timeout. Across both datasets, Crow's Nest finished \queriesFinished{} of the \queriesTotal{} queries and Galley finished \galleyQueriesFinished{}. This improvement is due primarily to the improved cost modeling in Crow's Nest which enables fewer guardrails on plan selection. For instance, Galley outlaws loops whose iterations would form a cross product because they have a high potential for computational blowup. Crow's Nest lifts this restriction and instead judiciously uses cross products to avoid transposing large inputs. Similarly, unlike Galley's relatively simple format selection rules which choose level formats based on hand-chosen sparsity bands, Crow's Nest is able to consider how an output will be used later in the plan when selecting its format. These faster plans come at a cost in compilation time, which is several times higher for Crow's Nest than for Galley on both datasets and exceeds a minute on the largest queries. Much of the overhead comes from the use of an LP solver. Future work may eventually address these factors through improvements to statistics and search strategies.

\subsection{Statistics Microbenchmark}
In Figure \ref{fig:stats_result}, we evaluate our statistics on two sparse tensor kernels. \textbf{$A^3$} raises a matrix to the third power, i.e. $AAA$. \textbf{Triangle Counting} counts how many triangles each edge in an adjacency matrix $A$ participates in, defined as $(\sum_k A_{ik}\cdot A_{kj})\cdot A_{ij}$. We evaluate on two classes of inputs. The first consists of four synthetic matrices: a banded matrix with bandwidth $5$ ($100{,}000 \times 100{,}000$), a striped matrix with regularly spaced $nnz$ ($1000 \times 1000$), an upper triangular matrix ($1000 \times 1000$), and a uniform random matrix ($10{,}000 \times 10{,}000$, density $10^{-3}$). The second consists of three real-world sparse graphs from the SuiteSparse Matrix Collection~\cite{Kolodziej2019}: \texttt{ct20stif} (a structural engineering matrix), \texttt{roadNet-PA} (a road network), and \texttt{soc-sign-epinions} (a social network graph). 

We compare eight sparsity estimators discussed above: Dense, Uniform, DC, LP, VP, Blocked Uniform and two Sampling methods (schlosser, sh3). For each kernel and dataset we report the ratio $\hat{n}/n$ where $\hat{n}$ is the estimated output $nnz$ and $n$ is the true output $nnz$ computed exactly. A ratio of $1$ indicates a perfect estimate, above 1 is an overestimate, and below 1 is an underestimate. 

Across these methods, we can see that no statistical method dominates uniformly. However, $\ell_p$ and sampling with the sh3 estimator stand out as strong overall candidates. The former perfectly estimates the banded, striped and triangular matrices for triangle counting, and it is never worse than DC stats, as we would expect, and strictly better on $A^3$ for the uniform random matrix and roadNet-PA. Meanwhile, sampling with sh3 has a maximum error of $9.3\times$ across all datasets. Uniform and its slightly adjusted counterpart VP both perform fairly poorly with errors that can extend to $2^{14}\times$ and $2^{13}\times$ respectively. This is due to their strong assumptions and lack of statistical knowledge about the datasets. As expected, Blocked-Uniform is never worse than Uniform on structured matrices as it does better by capturing local density variations within blocks.



\section{Related Work}
The most closely related work is other sparse autotuners. The most similar work is Galley, which introduced several methods on which this work builds~\cite{deeds_galley_2025}. We add fitted cost models, workspaces, fused outputs, and several new statistical estimators. Several offline autotuners are designed to operate either agnostic to sparsity or by evaluating several candidate solutions on specific matrices at compile time. Pigeon uses symbolic reasoning to improve asymptotic runtime~\cite{ahrens_asymptotic_2021}.  SparseAuto improves on Pigeon by optimizing memory complexity \cite{dias_sparseauto_2024}.  Scorch uses quick heuristics to schedule fast \cite{yan_fast_2026}. FuseFlow globally fuses einsum expressions, targeting FPGAs \cite{lacouture_fuseflow_2026}.  Our work is inspired also by prominent autoschedulers from the dense array world such Atlas \cite{clint_whaley_automated_2001}, Halide \cite{anderson_efficient_2021, adams_learning_2019}, or TCE \cite{auer_automatic_2006}. Other autotuning techniques are designed for a single program, such as OSKI \cite{vuduc_automatic_2004, vuduc_oski:_2005}, and other similar approaches that focus on optimizing specific kernels or programs rather than general sparse tensor operations \cite{balaprakash_autotuning_2018, cheshmi_parsy_2018, cheshmi_sympiler_2017, benatia_sparse_2016,guo_model-driven_2011, choi_model-driven_2010, nisa_effective_2018, dhandhania_explaining_2021, zhao_bridging_2018, castro_stuning-dl_2024, li_ocean_2026}. Sparso uses compiler analysis to find program context for the optimizations \cite{rong_sparso_2016}.

Sparse compilers form the foundation of our work, and they provide the necessary infrastructure for efficiently executing sparse tensor operations. TACO \cite{kjolstad_tensor_2017} is a prominent example, and several other systems offer related functionality \cite{popoola_code_2023, ahrens_looplets_2023, ahrens_finch_2025, strout_approach_2016,tian_high-performance_2021, solomonik_cyclops_2013,bik_compilation_1993, henry_compilation_2021, senanayake_sparse_2020}. Compilers sometimes mix aspects of static optimization into their pipelines, via e-graphs or polyhedral optimizers \cite{venkat_automating_2016, venkat_loop_2015, shaikhha_functional_2022}.

Other works mix aspects of array programming into database optimization, such as LaraDB~\cite{hutchison_laradb_2017}, SPORES~\cite{wang_spores_2020}, Tang et. al \cite{tang_automated_2026}, TRA \cite{yuan_tensor_2021}, Yu et. al. \cite{yu_scalable_2021}, Luo et. al \cite{luo_automatic_2021}, PyTond \cite{shahrokhi_pytond_2024}.

Finally, cardinality estimation for databases is a well-studied problem, with various techniques ranging from static techniques like query containment or polyhedral sets \cite{strout_set_2012, chandra_optimal_1977} to histogram-based methods to more advanced sampling and sketching approaches \cite{cormode_synopses_2011, li_wander_2016, cai_pessimistic_2019, wu_factorjoin_2023, zhang_lpbound_2025, heddes_convolution_2024, kipf_estimating_nodate, nguyen_random_2020,izenov_compass_2021}. However, only a few of these approaches are tailored towards aggregates and mixed conjunctions and disjunctions, such as MNC sketch \cite{sommer_mnc:_2019}, Cohen et. al \cite{cohen_structure_1998,cohen_optimizing_1996}, or Amossen et. al. \cite{amossen_better_2011}. It is unclear whether any of these techniques can be extended to tensor programs. Ananias et. al. propose a technique to propagate zeros through pipelines \cite{ananias_multidirectional_nodate}.

Concurrent work, COAST, uses sampling techniques and cost models to choose workspace formats for fixed classes of kernels: matrix products, sums, and elementwise multiplications \cite{sheaff2026scansortportableruntime}. COAST samples output rows and executes each one exactly through the kernel, so no statistic is propagated past an aggregation; intermediates between operations fall back to closed-form uniform estimates. Only one expression is tuned at a time.
At the time of writing, COAST does not publish an artifact to compare with.

\section{AI Usage}
AI was used to help with common editing tasks, such as reformatting latex, adjusting plots, or checking spelling and grammar. All text was written by hand. AI was also used as a coding assistant, but all generated code and bugfixes were inspected by hand.

\section{Acknowledgments}

This work was supported by NSF POSE Award 2612044.

\section{Data-Availability Statement}
The research artifacts consist of the code to reproduce the experimental results presented in this paper, and are available on GitHub: \url{https://github.com/finch-tensor/crows-nest-benchmarks/releases/tag/arxiv-v1}. All real-world matrices are publicly available from the SuiteSparse Matrix Collection from the University of Florida: \url{https://sparse.tamu.edu}. 
The DBLP, YouTube and AIDS dataset used in the subgraph-matching experiments are available from the G-CARE benchmark: \url{https://github.com/yspark-dblab/gcare}. The  synthetic matrices (Triangular, banded, uniform random, and striped) are generated by scripts included in the artifact. We intend to submit this artifact for review.

\bibliographystyle{ACM-Reference-Format}
\bibliography{crowsnest}
\end{document}

%% file: numbers/subgraph_data.tex
\newcommand{\speedupDBLP}{5.3}
\newcommand{\queriesDBLP}{120}
\newcommand{\speedupYouTube}{3.9}
\newcommand{\queriesYouTube}{120}
\newcommand{\queriesTotal}{240}
\newcommand{\queriesFinished}{240}

\newcommand{\galleyQueriesFinished}{239}

\newcommand{\subgraphTimeout}{600}
\newcommand{\subgraphMaxVertices}{8}

%% file: numbers/microbenchmark_data.tex
\newcommand{\sddmmLow}{6}
\newcommand{\sddmmHigh}{15}
\newcommand{\sddmmScorchSlower}{2.0}
\newcommand{\chainGalleyLoss}{2.1}
\newcommand{\chainSparseAutoLoss}{1.2}
\newcommand{\spgemmNoGainUpTo}{1024}
\newcommand{\spgemmSwitch}{4096}
\newcommand{\spgemmGain}{6.3}
\newcommand{\normsCrowsNestBeatsScorchFrom}{4}
\newcommand{\normsCrowsNestGrowth}{4.4}
\newcommand{\normsGalleyGrowth}{13.3}
\newcommand{\normsScorchGrowth}{31.5}

%% file: numbers/search_data.tex
\newcommand{\searchProblems}{24}
\newcommand{\searchDFSWins}{18}
\newcommand{\searchDFSLosses}{6}
\newcommand{\searchDFSMaxSpeedup}{1.4}
\newcommand{\searchDFSMinSpeedup}{0.8}
\newcommand{\searchDFSLossMinVertices}{9}
\newcommand{\searchDFSLossMaxVertices}{12}

%% file: figures/levels.tex
\colorlet{tolBlue}{OI2}
\begin{wrapfigure}[8]{r}{0.4\linewidth}
\vspace{-1em}
\centering
\resizebox{0.8\linewidth}{!}{
\begin{tikzpicture}[>=latex, font=\footnotesize,
  hdr/.style={font=\footnotesize\itshape, text=black!65},
  sl/.style={draw, minimum width=0.55cm, minimum height=0.45cm, inner sep=0pt},
  val/.style={draw, minimum width=0.55cm, minimum height=0.42cm, inner sep=0pt, fill=tolBlue!45, font=\scriptsize},
  tr/.style={black!60}]
\foreach \sx/\xo in {0/-1.9, 1/-0.2, 2/1.5, 3/3.2}{
  \node[hdr] at (\xo+0.72,1.55) {$i{=}\sx$};
  \foreach \rx in {0,1,2}{\foreach \cx in {0,1,2,3}{
    \node[draw=black!60, fill=white, minimum width=0.36cm, minimum height=0.36cm, inner sep=0pt] (g\sx-\rx-\cx) at (\xo+0.18+0.36*\cx, 1.2-0.36*\rx) {};
  }}
}
\foreach \sx/\rx/\cx/\vv in {0/0/1/1.1, 0/0/3/2.2, 0/2/0/3.3, 3/0/2/4.4, 3/1/0/5.5, 3/1/1/6.6, 3/1/3/7.7}{
  \node[draw=black!60, fill=tolBlue!45, minimum width=0.36cm, minimum height=0.36cm, inner sep=0pt, font=\fontsize{4.6}{5}\selectfont] at (g\sx-\rx-\cx) {\vv};
}
\node[hdr, anchor=west] at (-1.9,0.02) {rows $j$, columns $k$};
\draw[->, very thick] (2.0,0.25) -- (2.0,-0.13);
\node[hdr, anchor=east] at (-0.45,-0.85) {$i$ (sparse)};
\node[hdr, anchor=east] at (-0.45,-1.47) {$j$ (dense)};
\node[hdr, anchor=east] at (-0.45,-2.09) {$k$ (sparse)};
\node[hdr, anchor=east] at (-0.45,-2.65) {val};
\node[circle, draw, fill=black!15, minimum size=0.35cm, inner sep=0pt] (root) at (2.0,-0.32) {};
\node[sl, fill=tolBlue!45] (i0) at (1.725,-0.85) {0};
\node[sl, fill=tolBlue!45] (i3) at (2.275,-0.85) {3};
\draw[tr] (root) -- (2.0,-0.625);
\node[sl, fill=tolBlue!45] (a0) at (0.3,-1.47)  {0};
\node[sl, fill=white]      (a1) at (0.85,-1.47) {1};
\node[sl, fill=tolBlue!45] (a2) at (1.4,-1.47)  {2};
\node[sl, fill=tolBlue!45] (b0) at (2.6,-1.47)  {0};
\node[sl, fill=tolBlue!45] (b1) at (3.15,-1.47) {1};
\node[sl, fill=white]      (b2) at (3.7,-1.47)  {2};
\draw[tr] (i0.south) -- (0.85,-1.245);
\draw[tr] (i3.south) -- (3.15,-1.245);
\foreach \x/\lab/\vv in {0.025/1/1.1, 0.575/3/2.2, 1.4/0/3.3, 2.6/2/4.4, 3.3/0/5.5, 3.85/1/6.6, 4.4/3/7.7}{
  \node[sl, fill=tolBlue!45] at (\x,-2.09) {\lab};
  \node[val] (leaf) at (\x,-2.65) {\vv};
  \draw[tr] (\x,-2.315) -- (leaf.north);
}
\draw[tr] (a0.south) -- (0.3,-1.865);
\draw[tr] (a2.south) -- (1.4,-1.865);
\draw[tr] (b0.south) -- (2.6,-1.865);
\draw[tr] (b1.south) -- (3.85,-1.865);
\end{tikzpicture}}
\caption{A sparse 3-tensor (top) stored as a tree of levels (bottom).}
\label{fig:levels}
\vspace{-1em}
\end{wrapfigure}

%% file: figures/protocols.tex
\colorlet{tolBlue}{OI2}   
\colorlet{tolGreen}{OI3}  
\colorlet{tolRed}{OI6}    
\begin{wrapfigure}{R}{0.35\linewidth}
\vspace{-1.5em}
\centering
\begin{tikzpicture}[>=latex, font=\footnotesize,
  bx/.style={draw=black!55, minimum width=0.34cm, minimum height=0.34cm, inner sep=0pt},
  key/.style={draw=black!55, minimum width=0.26cm, minimum height=0.26cm, inner sep=0pt},
  zr/.style={fill=white},
  vis/.style={fill=tolBlue!45},
  mt/.style={fill=tolRed!55, draw=tolRed!80!black},
  gal/.style={->, line width=1.3pt, tolGreen, dashed},
  lab/.style={anchor=west, font=\scriptsize}]
\node[key, zr]  at (0,0)     {}; \node[lab] at (0.13,0)     {zero};
\node[key, vis] at (0,-0.34) {}; \node[lab] at (0.13,-0.34) {nonzero};
\node[key, mt]  at (0,-0.68) {}; \node[lab] at (0.13,-0.68) {nonzero in both};
\draw[->, thick]                 (2.1,0)     -- (2.5,0);     \node[lab] at (2.55,0)     {step};
\draw[gal]                       (2.1,-0.34) -- (2.5,-0.34); \node[lab] at (2.55,-0.34) {gallop};
\draw[->, thick, densely dotted] (2.1,-0.68) -- (2.5,-0.68); \node[lab] at (2.55,-0.68) {look up};
\foreach \p/\oy/\ttl in {0/-1.15/{Both walk}, 1/-3.15/{Both gallop}, 2/-5.15/{$a$ walks, $b$ follows}}{
  \node[font=\footnotesize\bfseries, anchor=west] at (-0.4,\oy) {\ttl};
  \node at (-0.22,\oy-0.68) {$a$}; \node at (-0.22,\oy-1.28) {$b$};
  \foreach \c in {0,...,9}{
    \node[bx, zr] (A\p-\c) at (0.17+0.34*\c,\oy-0.68) {};
    \node[bx, zr] (B\p-\c) at (0.17+0.34*\c,\oy-1.28) {};
  }
}
\foreach \p in {0,1,2}{
  \node[bx, vis] at (A\p-8.center) {};
  \foreach \c in {2,9}{\node[bx, mt] at (A\p-\c.center) {}; \node[bx, mt] at (B\p-\c.center) {};}
  \foreach \c in {3,4,5,6,7}{\node[bx, vis] at (B\p-\c.center) {};}
}
\draw[->] (A0-2.north) to[bend left=35] (A0-8.north);
\draw[->] (A0-8.north) to[bend left=70] (A0-9.north);
\foreach \i/\j in {2/3,3/4,4/5,5/6,6/7}{\draw[->] (B0-\i.south) to[bend right=75] (B0-\j.south);}
\draw[->] (B0-7.south) to[bend right=60] (B0-9.south);
\draw[gal] (A1-2.north) to[bend left=35] (A1-8.north);
\draw[gal] (A1-8.north) to[bend left=70] (A1-9.north);
\draw[gal] (B1-2.south) to[bend right=35] (B1-8.south);
\draw[gal] (B1-8.south) to[bend right=80] (B1-9.south);
\draw[->] (A2-2.north) to[bend left=35] (A2-8.north);
\draw[->] (A2-8.north) to[bend left=70] (A2-9.north);
\draw[->, thick, densely dotted] (A2-2.south) -- (B2-2.north);
\draw[->, thick, densely dotted] (A2-9.south) -- (B2-9.north);
\draw[thick, densely dotted] (A2-8.south) -- (B2-8.north);
\node[tolRed, font=\footnotesize] at (B2-8.center) {$\times$};
\end{tikzpicture}
\caption{How a loop visits two sparse vectors $a$ and $b$ under each protocol.}
\label{fig:protocols}
\vspace{-1.5em}
\end{wrapfigure}

%% file: figures/spgemm_gamma.tex
\colorlet{gmora}{OI1}
\colorlet{gmlb}{OI2}
\colorlet{gmdb}{OI5}
\colorlet{gmpur}{OI7}
\colorlet{gmnvd}{OI3}
\colorlet{gmnav}{OI6}
\tikzset{gmarr/.style={-stealth,black,line width=0.9pt},
         gmdarr/.style={-stealth,black,dashed,line width=0.7pt}}
\newcommand{\gmgrid}[4]{\begin{scope}[shift={(#1,{#2-#4*0.34})}]\draw[gray!75,line width=0.3pt] (0,0) grid[step=0.34] ({#3*0.34},{#4*0.34});\end{scope}}
\newcommand{\gmfc}[5]{\fill[#5] ({#1+(#4-1)*0.34},{#2-#3*0.34}) rectangle ++(0.34,0.34);}
\newcommand{\gmleft}[4]{\draw[line width=0.4pt] ({#1+0.08},#2) -- (#1,#2) -- (#1,{#2-#3}) -- ({#1+0.08},{#2-#3}); \node[font=\scriptsize] at ({#1-0.17},{#2-#3/2}) {$#4$};}
\newcommand{\gmbelow}[4]{\draw[line width=0.4pt] (#1,{#2+0.08}) -- (#1,#2) -- ({#1+#3},#2) -- ({#1+#3},{#2+0.08}); \node[font=\scriptsize] at ({#1+#3/2},{#2-0.17}) {$#4$};}
\newcommand{\gmops}[1]{\node[font=\bfseries\large] at (6.75,#1) {$\times$}; \node[font=\bfseries\large] at (8.88,#1) {$=$};}

\begin{figure}[t]
\centering
\resizebox{0.7\linewidth}{!}{%
\begin{tikzpicture}[x=1cm,y=1cm]
\node at (5.68,1.0) {\small $A_{M\times K}$};
\node at (8.11,1.0) {\small $B_{K\times N}$};
\node at (10.16,1.0) {\small $C_{M\times N}$};
\node[anchor=north west,inner sep=0pt,font=\small\bfseries] at (-0.3,0.55) {Inner-product dataflow};
\node[anchor=north west,align=left,inner sep=0pt,font=\ttfamily\scriptsize] at (-0.3,0.10)
 {C .= 0\\for i = \_\\\hspace*{0.7em}for j = \_\\\hspace*{1.4em}for k = \_\\\hspace*{2.1em}C[i,j] += A[i,k] * B[k,j]};
\gmgrid{5.0}{0.6}{4}{4} \gmgrid{7.6}{0.6}{3}{4} \gmgrid{9.65}{0.6}{3}{4}
\gmfc{5.0}{0.6}{2}{1}{gmora} \gmfc{5.0}{0.6}{2}{4}{gmora} \gmfc{7.6}{0.6}{1}{1}{gmlb} \gmfc{7.6}{0.6}{4}{1}{gmlb} \gmfc{7.6}{0.6}{2}{3}{gmdb} \gmfc{7.6}{0.6}{4}{3}{gmdb} \gmfc{9.65}{0.6}{2}{1}{gmpur}
\draw[gmarr] (5.170,0.090) -- (6.190,0.090);
\draw[gmarr] (7.770,0.430) -- (7.770,-0.590);
\fill[black] (9.820,0.090) circle (1.4pt);
\gmleft{4.90}{0.6}{1.36}{M} \gmleft{7.50}{0.6}{1.36}{K} \gmleft{9.55}{0.6}{1.36}{M}
\gmbelow{5.0}{-0.86}{1.36}{K} \gmbelow{7.6}{-0.86}{1.02}{N} \gmbelow{9.65}{-0.86}{1.02}{N}
\gmops{0.09}
\node[anchor=north west,inner sep=0pt,font=\small\bfseries] at (-0.3,-1.80) {Outer-product dataflow};
\node[anchor=north west,align=left,inner sep=0pt,font=\ttfamily\scriptsize] at (-0.3,-2.25)
 {C .= 0\\for k = \_\\\hspace*{0.7em}for i = \_\\\hspace*{1.4em}for j = \_\\\hspace*{2.1em}C[i,j] += A[i,k] * B[k,j]};
\gmgrid{5.0}{-1.75}{4}{4} \gmgrid{7.6}{-1.75}{3}{4} \gmgrid{9.65}{-1.75}{3}{4}
\gmfc{5.0}{-1.75}{1}{2}{gmora} \gmfc{5.0}{-1.75}{3}{2}{gmora} \gmfc{7.6}{-1.75}{2}{1}{gmlb} \gmfc{7.6}{-1.75}{2}{2}{gmlb} \gmfc{9.65}{-1.75}{1}{1}{gmnav} \gmfc{9.65}{-1.75}{1}{2}{gmnav} \gmfc{9.65}{-1.75}{3}{1}{gmnav} \gmfc{9.65}{-1.75}{3}{2}{gmnav}
\draw[gmarr] (5.510,-1.920) -- (5.510,-2.600);
\draw[gmarr] (7.770,-2.260) -- (8.110,-2.260);
\gmops{-2.26}
\node[anchor=north west,inner sep=0pt,font=\small\bfseries] at (-0.3,-3.80) {Gustavson dataflow};
\node[anchor=north west,align=left,inner sep=0pt,font=\ttfamily\scriptsize] at (-0.3,-4.25)
 {C .= 0\\ for i = \_\\\hspace*{0.7em}for k = \_\\\hspace*{1.4em}for j = \_\\\hspace*{2.1em}C[i,j] += A[i,k] * B[k,j]};
\gmgrid{5.0}{-3.75}{4}{4} \gmgrid{7.6}{-3.75}{3}{4} \gmgrid{9.65}{-3.75}{3}{4}
\gmfc{5.0}{-3.75}{2}{1}{gmora} \gmfc{5.0}{-3.75}{2}{3}{gmora} \gmfc{7.6}{-3.75}{1}{1}{gmlb} \gmfc{7.6}{-3.75}{1}{3}{gmlb} \gmfc{7.6}{-3.75}{3}{2}{gmdb} \gmfc{7.6}{-3.75}{3}{3}{gmdb} \gmfc{9.65}{-3.75}{2}{1}{gmpur} \gmfc{9.65}{-3.75}{2}{2}{gmnvd} \gmfc{9.65}{-3.75}{2}{3}{gmnav}
\draw[gmarr] (5.170,-4.260) -- (5.850,-4.260);
\draw[gmarr] (9.820,-4.260) -- (10.500,-4.260);
\draw[gmdarr] (5.170,-4.090) to[out=60,in=170] (7.600,-3.920);
\draw[gmdarr] (5.850,-4.430) to[out=-60,in=190] (7.940,-4.600);
\draw[gmdarr] (8.620,-3.920) to[out=15,in=105,looseness=0.6] (9.820,-4.090);
\draw[gmdarr] (8.620,-4.600) to[out=-15,in=-105,looseness=0.6] (9.820,-4.430);
\gmops{-4.26}
\node[anchor=north west,inner sep=0pt,font=\small\bfseries] at (-0.3,-6.00) {Gustavson with workspace};
\node[anchor=north west,align=left,inner sep=0pt,font=\ttfamily\scriptsize] at (-0.3,-6.45)
 {C .= 0\\ for i = \_\\\hspace*{0.7em}w .= 0\\\hspace*{0.7em}for k = \_\\\hspace*{1.4em}for j = \_\\\hspace*{2.1em}w[j] += A[i,k] * B[k,j]\\\hspace*{0.7em}for j = \_\\\hspace*{1.4em}C[i,j] = w[j]};
\gmgrid{5.0}{-5.95}{4}{4} \gmgrid{7.6}{-5.95}{3}{4} \gmgrid{9.65}{-6.29}{3}{1}
\gmfc{5.0}{-5.95}{2}{1}{gmora} \gmfc{5.0}{-5.95}{2}{3}{gmora} \gmfc{7.6}{-5.95}{1}{1}{gmlb} \gmfc{7.6}{-5.95}{1}{3}{gmlb} \gmfc{7.6}{-5.95}{3}{2}{gmdb} \gmfc{7.6}{-5.95}{3}{3}{gmdb} \gmfc{9.65}{-6.29}{1}{1}{gmpur} \gmfc{9.65}{-6.29}{1}{2}{gmnvd} \gmfc{9.65}{-6.29}{1}{3}{gmnav}
\node[font=\scriptsize] at (10.16,-6.09) {$w$};
\draw[gmarr] (5.170,-6.460) -- (5.850,-6.460);
\draw[gmarr] (9.820,-6.460) -- (10.500,-6.460);
\draw[gmdarr] (5.170,-6.290) to[out=60,in=170] (7.600,-6.120);
\draw[gmdarr] (5.850,-6.630) to[out=-60,in=190] (7.940,-6.800);
\draw[gmdarr] (8.620,-6.120) to[out=15,in=105,looseness=0.6] (9.820,-6.290);
\draw[gmdarr] (8.620,-6.800) to[out=-15,in=-105,looseness=0.6] (9.820,-6.630);
\draw[-stealth,line width=0.9pt] (10.74,-6.46) -- (11.28,-6.46);
\node[font=\scriptsize] at (11.01,-6.25) {copy};
\gmgrid{11.35}{-5.95}{3}{4}
\gmfc{11.35}{-5.95}{2}{1}{gmpur} \gmfc{11.35}{-5.95}{2}{2}{gmnvd} \gmfc{11.35}{-5.95}{2}{3}{gmnav}
\node[font=\scriptsize] at (11.86,-5.78) {$C$};
\gmops{-6.46}
\end{tikzpicture}}
\caption{Comparison of SpGEMM dataflows, reconstructed from Gamma~\cite{zhang_gamma_2021} with the loops written in Finch notation. Orange and blue cells are the stored entries of $A$ and $B$ that each dataflow combines; the arrows show the order of traversal. The last row adds a workspace $w$ to Gustavson's.}
\label{fig:spgemm_gamma}
\end{figure}

%% file: figures/overview_fig_half.tex
\begin{wrapfigure}{R}{0.4\linewidth}
\vspace{-1.5em}
\centering
\resizebox{\linewidth}{!}{%
\begin{tikzpicture}[
    font=\footnotesize\sffamily,
    box/.style={rounded corners=4pt, draw, thick, align=center,
                inner sep=5pt, text width=#1},
    box/.default=3cm,
    chip/.style={rounded corners=3pt, draw=OI7!60!black!70, fill=white,
                 align=center, inner sep=3pt, text width=2.6cm, font=\footnotesize\sffamily},
    badge/.style={circle, fill=gray!70!black, text=white, inner sep=1.6pt,
                  font=\tiny\bfseries\sffamily, minimum size=0.42cm},
    tag/.style={font=\scriptsize\sffamily, text=gray!60!black, anchor=north east},
    arr/.style={->, >=latex, thick, gray!65!black},
    lab/.style={font=\scriptsize\sffamily\itshape, text=gray!65!black, align=center,
                fill=white, inner sep=1.5pt},
    prog/.style={box=#1, fill=gray!10, draw=gray!70},
    plan/.style={box=#1, fill=OI5!7, draw=OI5!50!black!60},
    stat/.style={box=#1, fill=OI1!10, draw=OI1!70!black!60},
    cost/.style={box=#1, fill=OI3!8, draw=OI3!50!black!60},
    prog/.default=3cm, plan/.default=3cm, stat/.default=3cm, cost/.default=3cm,
]

\node[draw=gray!70, dashed, thick, rounded corners=8pt, fill=gray!5, fill opacity=0.6,
      minimum width=9.3764cm, minimum height=6.4cm, anchor=center] (region) at (4.5382,-4.9) {};
\node[font=\small\bfseries\sffamily, text=gray!60!black, anchor=south east]
  at ([shift={(-10pt,3pt)}]region.north east) {Crow's Nest};

\node[prog=4.1cm, anchor=south] (n1) at (2.3,-1.45) {%
  {\bfseries Array API program}\\[3pt]
  \begin{minipage}{3.9cm}\ttfamily\scriptsize
  A, B = defer(A), defer(B)\\
  C = compute(A @ B)
  \end{minipage}};

\node[plan=4.1cm, anchor=north] (n2) at (2.3,-2.0) {%
  {\bfseries Finch Logic plan}\\[3pt]
  \begin{minipage}{3.9cm}\scriptsize\raggedright
  $\textbf{Query}(\textbf{Table}(C,(i,k)),$\\
  \hspace*{0.8em}$\textbf{Aggregate}(+,\,0,$\\
  \hspace*{1.6em}$\textbf{MapJoin}(\cdot,\,\textbf{Table}(A,(i,j)),$\\
  \hspace*{4.4em}$\textbf{Table}(B,(j,k))),$\\
  \hspace*{1.6em}$(j)))$
  \end{minipage}};

\node[rounded corners=4pt, draw=OI7!60!black!60, thick, fill=OI7!7,
      minimum width=4.45cm, minimum height=3.05cm] (n5) at (2.3,-6.275) {};
\node[font=\footnotesize\bfseries\sffamily, anchor=south] at ([yshift=4pt]n5.south) {Scheduling Stages};
\node[chip] (c1) at (2.3,-5.25) {Factorizer};
\node[chip] (c2) at (2.3,-5.83) {Loop Orderer};
\node[chip] (c3) at (2.3,-6.41) {Formatter};
\node[chip] (c4) at (2.3,-6.99) {Protocolizer};
\draw[->, >=latex, OI7!60!black!60] (c1) -- (c2);
\draw[->, >=latex, OI7!60!black!60] (c2) -- (c3);
\draw[->, >=latex, OI7!60!black!60] (c3) -- (c4);

\node[stat=2.5cm, anchor=north] (n3) at (7.2,-2.0) {%
  {\bfseries Sparsity statistics}\\[3pt]
  estimated nonzeros of the sparse matrices $A$ and $B$ and of the output $C$};
\node[cost=2.5cm, anchor=north] (n4) at ([yshift=-0.8cm]n3.south) {%
  {\bfseries Cost models}\\[3pt]
  predicted cost of a candidate schedule};

\node[plan=4.1cm, anchor=north] (n6) at (2.3,-8.2) {%
  {\bfseries Scheduled plan (Finch)}\\[3pt]
  \begin{minipage}{3.9cm}\ttfamily\fontsize{6.6}{8.2}\selectfont
  for i=\_\\
  \hspace*{1.2em}for j=\_\\
  \hspace*{2.4em}for k=\_\\
  \hspace*{3.6em}w[k] += A[i, j] * B[j, k]\\
  \hspace*{1.2em}for k=\_\\
  \hspace*{2.4em}C[i, k] = w[k]
  \end{minipage}};
\node[prog=2.5cm] (n7) at (7.8,0 |- n6) {%
  {\bfseries Optimized Code}\\[3pt]
  compiles the plan to a kernel};

\foreach \n/\k in {n1/1, n2/2, n3/3, n4/4, n5/5, n6/6, n7/7}
  \node[badge] at (\n.north west) {\k};

\node[tag] at ([shift={(-2pt,-2pt)}]n2.south east) {\S\ref{sec:finchlogic}};
\node[tag] at ([shift={(-2pt,-2pt)}]n3.south east) {\S\ref{sec:stats}};
\node[tag] at ([shift={(-2pt,-2pt)}]n4.south east) {\S\ref{sec:costmodels}};
\node[tag, anchor=south east] at ([shift={(-3pt,4pt)}]n5.south east) {\S\ref{sec:search}};

\draw[arr] (n2.north |- n1.south) -- node[lab, right=2pt] {lazy capture} (n2.north);
\draw[arr] (n2.east |- 0,-2.55) -- node[lab] {annotate\\each node} (n3.west |- 0,-2.55);
\draw[arr] (n3) -- node[lab] {features} (n4);
\draw[arr] (n2.south) -- node[lab] {plan} (c1.north);
\coordinate (bus) at (5.15,0);
\draw[OI1!70!black!70, thick] (n3.west |- 0,-3.95) -- (bus |- 0,-3.95);
\draw[OI3!50!black!70, thick] (n4.west) -- (bus |- n4.west);
\draw[gray!65!black, thick] (bus |- 0,-3.95) -- (bus |- c4);
\foreach \c in {c1,c2,c3,c4}{
  \draw[->, >=latex, thick, gray!65!black] (bus |- \c) -- (\c.east);
}
\draw[arr] (n5.south) -- node[lab] {cheapest candidate} (n6.north);
\draw[arr] (n6) -- node[lab, above=1pt] {Finch\\compilation} (n7);
\end{tikzpicture}}
\caption{Overview of Crow's Nest on $C = A@B$.}
\label{fig:overview}
\vspace{-1.5em}
\end{wrapfigure}

%% file: figures/grammar.tex
\begin{figure}[b]
\footnotesize
\setlength{\arraycolsep}{1pt}%
\hspace*{\fill}%
$\begin{array}[t]{@{\quad}r@{\ }l@{}}
  \multicolumn{2}{@{}l}{p \in \text{Program} ::= s} \\[2pt]
  \multicolumn{2}{@{}l}{s \in \text{Statement} ::=} \\
        & \textbf{Query}(\textbf{Table}(x,\,\vec{f}),\,e) \\
  \mid  & \textbf{QueryInto}(\textbf{Table}(x,\,\vec{f}),\,l,\,e) \\
  \mid  & \textbf{Fuse}(f,\,s) \\
  \mid  & \textbf{Plan}(s_1,\,\ldots,\,s_n) \\
  \mid  & \textbf{Produces}(y_1,\,\ldots,\,y_n)
\end{array}$\hfill
$\begin{array}[t]{@{\quad}r@{\ }l@{}}
  \multicolumn{2}{@{}l}{e \in \text{Expression} ::=} \\
        & \textbf{Table}(t,\,\vec{f}) \\
  \mid  & \textbf{MapJoin}(l,\,e_1,\,\ldots,\,e_n) \\
  \mid  & \textbf{Aggregate}(l,\,e,\,e,\,\vec{f}) \\
  \mid  & \textbf{Reorder}(e,\,\vec{f}) \\
  \mid  & \textbf{Relabel}(e,\,\vec{f}) \\
  \mid  & l
\end{array}$\hfill
$\begin{array}[t]{@{\quad}r@{\ }l@{}}
  \multicolumn{2}{@{}l}{t \in \text{Tensor} ::= l \mid x} \\
  \multicolumn{2}{@{}l}{y \in \text{Output} ::= x \mid e} \\
  \multicolumn{2}{@{}l}{l \in \text{Literal} ::= \textbf{Literal}(v),\ v \in \text{Val}} \\
  \multicolumn{2}{@{}l}{f \in \text{Field} ::= \textbf{Field}(w),\ w \in \text{String}} \\
  \multicolumn{2}{@{}l}{x \in \text{Alias} ::= \textbf{HardAlias}(w),\ w \in \text{String}} \\
  \mid  & \textbf{FusedAlias}(x_h,\,n), \\
        & \quad x_h \in \text{HardAlias},\ n \in \mathbb{N}_0
\end{array}$%
\hspace*{\fill}
\caption{Grammar of Finch Logic, where $\vec{f}$ is a list of fields $f_1, \ldots, f_n$.}
\label{fig:grammar}
\end{figure}

%% file: crowsnest.bib
@article{li2019pasta,
  title={PASTA: a parallel sparse tensor algorithm benchmark suite},
  author={Li, Jiajia and Ma, Yuchen and Wu, Xiaolong and Li, Ang and Barker, Kevin},
  journal={CCF Transactions on High Performance Computing},
  volume={1},
  number={2},
  pages={111--130},
  year={2019},
  publisher={Springer}
}

@inproceedings{dasgupta_sparse_2012,
	address = {Berlin, Heidelberg},
	series = {Lecture {Notes} in {Computer} {Science}},
	title = {Sparse and {Lopsided} {Set} {Disjointness} via {Information} {Theory}},
	isbn = {978-3-642-32512-0},
	doi = {10.1007/978-3-642-32512-0_44},
	language = {en},
	booktitle = {Approximation, {Randomization}, and {Combinatorial} {Optimization}. {Algorithms} and {Techniques}},
	publisher = {Springer},
	author = {Dasgupta, Anirban and Kumar, Ravi and Sivakumar, D.},
	editor = {Gupta, Anupam and Jansen, Klaus and Rolim, José and Servedio, Rocco},
	year = {2012},
	pages = {517--528},
}

@inproceedings{10.1145/3330345.3330354,
author = {Xie, Zhen and Tan, Guangming and Liu, Weifeng and Sun, Ninghui},
title = {IA-SpGEMM: an input-aware auto-tuning framework for parallel sparse matrix-matrix multiplication},
year = {2019},
isbn = {9781450360791},
publisher = {Association for Computing Machinery},
address = {New York, NY, USA},
url = {https://doi.org/10.1145/3330345.3330354},
doi = {10.1145/3330345.3330354},
booktitle = {Proceedings of the ACM International Conference on Supercomputing},
pages = {94–105},
numpages = {12},
location = {Phoenix, Arizona},
series = {ICS '19}
}

@INPROCEEDINGS{8425531,
  author={Nisa, Israt and Siegel, Charles and Rajam, Aravind Sukumaran and Vishnu, Abhinav and Sadayappan, P.},
  booktitle={2018 IEEE International Parallel and Distributed Processing Symposium Workshops (IPDPSW)}, 
  title={Effective Machine Learning Based Format Selection and Performance Modeling for SpMV on GPUs}, 
  year={2018},
  volume={},
  number={},
  pages={1056-1065},
  doi={10.1109/IPDPSW.2018.00164}}

@inproceedings{10.1145/3458744.3474049,
author = {Dhandhania, Sunidhi and Deodhar, Akshay and Pogorelov, Konstantin and Biswas, Swarnendu and Langguth, Johannes},
title = {Explaining the Performance of Supervised and Semi-Supervised Methods for Automated Sparse Matrix Format Selection},
year = {2021},
isbn = {9781450384414},
publisher = {Association for Computing Machinery},
address = {New York, NY, USA},
url = {https://doi.org/10.1145/3458744.3474049},
doi = {10.1145/3458744.3474049},
booktitle = {50th International Conference on Parallel Processing Workshop},
articleno = {6},
numpages = {10},
location = {Lemont, IL, USA},
series = {ICPP Workshops '21}
}

@article{leis_query_2018,
	title = {Query optimization through the looking glass, and what we found running the {Join} {Order} {Benchmark}},
	volume = {27},
	issn = {1066-8888, 0949-877X},
	url = {http://link.springer.com/10.1007/s00778-017-0480-7},
	doi = {10.1007/s00778-017-0480-7},
	language = {en},
	number = {5},
	urldate = {2023-04-04},
	journal = {The VLDB Journal},
	author = {Leis, Viktor and Radke, Bernhard and Gubichev, Andrey and Mirchev, Atanas and Boncz, Peter and Kemper, Alfons and Neumann, Thomas},
	month = oct,
	year = {2018},
	pages = {643--668},
}

@article{auer_automatic_2006,
	title = {Automatic code generation for many-body electronic structure methods: the tensor contraction engine},
	volume = {104},
	issn = {0026-8976},
	shorttitle = {Automatic code generation for many-body electronic structure methods},
	url = {https://doi.org/10.1080/00268970500275780},
	doi = {10.1080/00268970500275780},
	number = {2},
	urldate = {2021-09-10},
	journal = {Molecular Physics},
	publisher = {Taylor \& Francis},
	author = {Auer, Alexander A. and Baumgartner, Gerald and Bernholdt, David E. and Bibireata, Alina and Choppella, Venkatesh and Cociorva, Daniel and Gao, Xiaoyang and Harrison, Robert and Krishnamoorthy, Sriram and Krishnan, Sandhya and Lam, Chi-Chung and Lu, Qingda and Nooijen, Marcel and Pitzer, Russell and Ramanujam, J. and Sadayappan, P. and Sibiryakov, Alexander},
	month = jan,
	year = {2006},
	note = {\_eprint: https://doi.org/10.1080/00268970500275780},
	pages = {211--228},
}

@inproceedings{iverson_programming_1962,
	address = {New York, NY, USA},
	series = {{AIEE}-{IRE} '62 ({Spring})},
	title = {A programming language},
	isbn = {978-1-4503-7875-8},
	url = {https://doi.org/10.1145/1460833.1460872},
	doi = {10.1145/1460833.1460872},
	urldate = {2024-07-10},
	booktitle = {Proceedings of the {May} 1-3, 1962, spring joint computer conference},
	publisher = {Association for Computing Machinery},
	author = {Iverson, Kenneth E.},
	month = may,
	year = {1962},
	pages = {345--351},
}

@misc{sheaff2026scansortportableruntime,
      title={Scan or Sort? Portable Run-Time Workspace Selection for Sparse Tensor Algebra}, 
      author={Linus Sheaff and Shideh Hashemian and Michael F. P. O'Boyle and Jackson Woodruff},
      year={2026},
      eprint={2612.28980},
      archivePrefix={arXiv},
      primaryClass={cs.PF},
      url={https://arxiv.org/abs/2612.28980}, 
}

@article{moler_history_2020,
	title = {A history of {MATLAB}},
	volume = {4},
	url = {https://dl.acm.org/doi/10.1145/3386331},
	doi = {10.1145/3386331},
	number = {HOPL},
	urldate = {2024-03-18},
	journal = {Proceedings of the ACM on Programming Languages},
	author = {Moler, Cleve and Little, Jack},
	month = jun,
	year = {2020},
	pages = {81:1--81:67},
}

@article{ahrens_asymptotic_2021,
	title = {An {Asymptotic} {Cost} {Model} for {Autoscheduling} {Sparse} {Tensor} {Programs}},
	copyright = {All rights reserved},
	url = {https://arxiv.org/abs/2111.14947},
	urldate = {2021-12-01},
	journal = {arXiv:2111.14947 [cs]},
	author = {Ahrens, Willow and Kjolstad, Fredrik and Amarasinghe, Saman},
	month = nov,
	year = {2021},
	note = {arXiv: 2111.14947},
}

@article{gilbert_sparse_1992,
	title = {Sparse {Matrices} in {MATLAB}: {Design} and {Implementation}},
	volume = {13},
	issn = {0895-4798},
	shorttitle = {Sparse {Matrices} in {MATLAB}},
	url = {https://epubs-siam-org.libproxy.mit.edu/doi/10.1137/0613024},
	doi = {10.1137/0613024},
	number = {1},
	urldate = {2021-09-10},
	journal = {SIAM Journal on Matrix Analysis and Applications},
	publisher = {Society for Industrial and Applied Mathematics},
	author = {Gilbert, John R. and Moler, Cleve and Schreiber, Robert},
	month = jan,
	year = {1992},
	pages = {333--356},
}

@article{senanayake_sparse_2020,
	title = {A sparse iteration space transformation framework for sparse tensor algebra},
	volume = {4},
	url = {https://doi.org/10.1145/3428226},
	doi = {10.1145/3428226},
	number = {OOPSLA},
	urldate = {2021-11-18},
	journal = {Proceedings of the ACM on Programming Languages},
	author = {Senanayake, Ryan and Hong, Changwan and Wang, Ziheng and Wilson, Amalee and Chou, Stephen and Kamil, Shoaib and Amarasinghe, Saman and Kjolstad, Fredrik},
	month = nov,
	year = {2020},
	pages = {158:1--158:30},
}

@article{bik_compiler_2022,
	title = {Compiler {Support} for {Sparse} {Tensor} {Computations} in {MLIR}},
	volume = {19},
	issn = {1544-3566},
	url = {https://dl.acm.org/doi/10.1145/3544559},
	doi = {10.1145/3544559},
	number = {4},
	urldate = {2024-04-24},
	journal = {ACM Transactions on Architecture and Code Optimization},
	author = {Bik, Aart and Koanantakool, Penporn and Shpeisman, Tatiana and Vasilache, Nicolas and Zheng, Bixia and Kjolstad, Fredrik},
	month = sep,
	year = {2022},
	pages = {50:1--50:25},
}

@article{Kolodziej2019,
    doi = {10.21105/joss.01244},
    url = {https://doi.org/10.21105/joss.01244},
    year = {2019},
    publisher = {The Open Journal},
    volume = {4},
    number = {35},
    pages = {1244},
    author = {Kolodziej, Scott P. and Aznaveh, Mohsen and Bullock, Matthew and David, Jarrett and Davis, Timothy A. and Henderson, Matthew and Hu, Yifan and Sandstrom, Read},
    title = {The SuiteSparse Matrix Collection Website Interface},
    journal = {Journal of Open Source Software} 
}

@inproceedings{abadi_tensorflow_2016,
	title = {{TensorFlow}: {A} system for large-scale machine learning},
	shorttitle = {{TensorFlow}},
	url = {https://www.usenix.org/system/files/conference/osdi16/osdi16-abadi.pdf},
	urldate = {2021-11-19},
	booktitle = {12th {USENIX} {Symposium} on {Operating} {Systems} {Design} and {Implementation} ({OSDI} 16)},
	author = {Abadi, Martín and Barham, Paul and Chen, Jianmin and Chen, Zhifeng and Davis, Andy and Dean, Jeffrey and Devin, Matthieu and Ghemawat, Sanjay and Irving, Geoffrey and Isard, Michael and Kudlur, Manjunath and Levenberg, Josh and Monga, Rajat and Moore, Sherry and Murray, Derek G. and Steiner, Benoit and Tucker, Paul and Vasudevan, Vijay and Warden, Pete and Wicke, Martin and Yu, Yuan and Zheng, Xiaoqiang},
	year = {2016},
	pages = {265--283},
}

@article{abbasi_sparse_2018,
	title = {Sparse: {A} more modern sparse array library},
	shorttitle = {Sparse},
	url = {https://proceedings.scipy.org/articles/Majora-4af1f417-00a},
	doi = {10.25080/Majora-4af1f417-00a},
	language = {en},
	urldate = {2026-01-08},
	journal = {SciPy 2018},
	author = {Abbasi, Hameer},
	month = jun,
	year = {2018},
}

@misc{noauthor_network_nodate,
	author = {{GitHub}},
	title = {Network {Dependents} · pydata/sparse · sparse repositories},
	url = {https://github.com/pydata/sparse},
	language = {en},
	urldate = {2026-01-08},
    month = jan,
	year = {2026},
	journal = {GitHub},
}

@misc{noauthor_pypi_nodate,
	title = {{PyPI} {Download} {Stats}},
	author = {{Python Package Index}},
	url = {https://pypistats.org/packages/sparse},
	urldate = {2026-01-08},
    month = jan,
	year = {2026},
}

@article{virtanen_scipy_2020,
	title = {{SciPy} 1.0: fundamental algorithms for scientific computing in {Python}},
	volume = {17},
	copyright = {2020 The Author(s)},
	issn = {1548-7105},
	shorttitle = {{SciPy} 1.0},
	url = {https://www.nature.com/articles/s41592-019-0686-2},
	doi = {10.1038/s41592-019-0686-2},
	language = {en},
	number = {3},
	urldate = {2021-11-19},
	journal = {Nature Methods},
	author = {Virtanen, Pauli and Gommers, Ralf and Oliphant, Travis E. and Haberland, Matt and Reddy, Tyler and Cournapeau, David and Burovski, Evgeni and Peterson, Pearu and Weckesser, Warren and Bright, Jonathan and van der Walt, Stéfan J. and Brett, Matthew and Wilson, Joshua and Millman, K. Jarrod and Mayorov, Nikolay and Nelson, Andrew R. J. and Jones, Eric and Kern, Robert and Larson, Eric and Carey, C. J. and Polat, İlhan and Feng, Yu and Moore, Eric W. and VanderPlas, Jake and Laxalde, Denis and Perktold, Josef and Cimrman, Robert and Henriksen, Ian and Quintero, E. A. and Harris, Charles R. and Archibald, Anne M. and Ribeiro, Antônio H. and Pedregosa, Fabian and van Mulbregt, Paul},
	month = mar,
	year = {2020},
	note = {Bandiera\_abtest: a
Cc\_license\_type: cc\_by
Cg\_type: Nature Research Journals
Number: 3
Primary\_atype: Reviews
Publisher: Nature Publishing Group
Subject\_term: Biophysical chemistry;Computational biology and bioinformatics;Technology
Subject\_term\_id: biophysical-chemistry;computational-biology-and-bioinformatics;technology},
	pages = {261--272},
}

@misc{noauthor_torchsparse_nodate,
	title = {torch.sparse — {PyTorch} 2.9 documentation},
	url = {https://docs.pytorch.org/docs/stable/sparse.html},
	language = {en},
	urldate = {2026-01-12},
	year = {2026},
}

@inproceedings{ansel_pytorch_2024,
	address = {New York, NY, USA},
	series = {{ASPLOS} '24},
	title = {{PyTorch} 2: {Faster} {Machine} {Learning} {Through} {Dynamic} {Python} {Bytecode} {Transformation} and {Graph} {Compilation}},
	volume = {2},
	isbn = {979-8-4007-0385-0},
	shorttitle = {{PyTorch} 2},
	url = {https://dl.acm.org/doi/10.1145/3620665.3640366},
	doi = {10.1145/3620665.3640366},
	urldate = {2026-01-12},
	booktitle = {Proceedings of the 29th {ACM} {International} {Conference} on {Architectural} {Support} for {Programming} {Languages} and {Operating} {Systems}, {Volume} 2},
	publisher = {Association for Computing Machinery},
	author = {Ansel, Jason and Yang, Edward and He, Horace and Gimelshein, Natalia and Jain, Animesh and Voznesensky, Michael and Bao, Bin and Bell, Peter and Berard, David and Burovski, Evgeni and Chauhan, Geeta and Chourdia, Anjali and Constable, Will and Desmaison, Alban and DeVito, Zachary and Ellison, Elias and Feng, Will and Gong, Jiong and Gschwind, Michael and Hirsh, Brian and Huang, Sherlock and Kalambarkar, Kshiteej and Kirsch, Laurent and Lazos, Michael and Lezcano, Mario and Liang, Yanbo and Liang, Jason and Lu, Yinghai and Luk, C. K. and Maher, Bert and Pan, Yunjie and Puhrsch, Christian and Reso, Matthias and Saroufim, Mark and Siraichi, Marcos Yukio and Suk, Helen and Zhang, Shunting and Suo, Michael and Tillet, Phil and Zhao, Xu and Wang, Eikan and Zhou, Keren and Zou, Richard and Wang, Xiaodong and Mathews, Ajit and Wen, William and Chanan, Gregory and Wu, Peng and Chintala, Soumith},
	month = apr,
	year = {2024},
	pages = {929--947},
}

@inproceedings{ye_sparsetir_2023,
	address = {New York, NY, USA},
	series = {{ASPLOS} 2023},
	title = {{SparseTIR}: {Composable} {Abstractions} for {Sparse} {Compilation} in {Deep} {Learning}},
	isbn = {978-1-4503-9918-0},
	shorttitle = {{SparseTIR}},
	url = {https://dl.acm.org/doi/10.1145/3582016.3582047},
	doi = {10.1145/3582016.3582047},
	urldate = {2024-04-24},
	booktitle = {Proceedings of the 28th {ACM} {International} {Conference} on {Architectural} {Support} for {Programming} {Languages} and {Operating} {Systems}, {Volume} 3},
	publisher = {Association for Computing Machinery},
	author = {Ye, Zihao and Lai, Ruihang and Shao, Junru and Chen, Tianqi and Ceze, Luis},
	month = mar,
	year = {2023},
	pages = {660--678},
}

@article{harris_array_2020,
	title = {Array programming with {NumPy}},
	volume = {585},
	copyright = {2020 The Author(s)},
	issn = {1476-4687},
	url = {https://www.nature.com/articles/s41586-020-2649-2},
	doi = {10.1038/s41586-020-2649-2},
	language = {en},
	number = {7825},
	urldate = {2020-10-05},
	journal = {Nature},
	author = {Harris, Charles R. and Millman, K. Jarrod and van der Walt, Stéfan J. and Gommers, Ralf and Virtanen, Pauli and Cournapeau, David and Wieser, Eric and Taylor, Julian and Berg, Sebastian and Smith, Nathaniel J. and Kern, Robert and Picus, Matti and Hoyer, Stephan and van Kerkwijk, Marten H. and Brett, Matthew and Haldane, Allan and del Río, Jaime Fernández and Wiebe, Mark and Peterson, Pearu and Gérard-Marchant, Pierre and Sheppard, Kevin and Reddy, Tyler and Weckesser, Warren and Abbasi, Hameer and Gohlke, Christoph and Oliphant, Travis E.},
	month = sep,
	year = {2020},
	note = {Number: 7825
Publisher: Nature Publishing Group},
	pages = {357--362},
}

@article{henry_compilation_2021,
	title = {Compilation of sparse array programming models},
	volume = {5},
	url = {https://doi.org/10.1145/3485505},
	doi = {10.1145/3485505},
	number = {OOPSLA},
	urldate = {2021-11-12},
	journal = {Proceedings of the ACM on Programming Languages},
	author = {Henry, Rawn and Hsu, Olivia and Yadav, Rohan and Chou, Stephen and Olukotun, Kunle and Amarasinghe, Saman and Kjolstad, Fredrik},
	month = oct,
	year = {2021},
	pages = {128:1--128:29},
}

@misc{noauthor_arrayapi_nodate,
    author = {{Consortium for Python Data API Standards}},
    title = {Python Array {API} Standard — {Python} array {API} standard 2025.12 Documentation},
    url = {https://data-apis.org/array-api/2025.12/},
    urldate = {2026-11-11},
    year = {2025},
}

@inproceedings{ahrens_looplets_2023,
	address = {New York, NY, USA},
	series = {{CGO}},
	title = {Looplets: {A} {Language} for {Structured} {Coiteration}},
	isbn = {979-8-4007-0101-6},
	shorttitle = {Looplets},
	doi = {10.1145/3579990.3580020},
	urldate = {2023-04-03},
	booktitle = {Proceedings of the 21st {ACM}/{IEEE} {International} {Symposium} on {Code} {Generation} and {Optimization}},
	publisher = {Association for Computing Machinery},
	author = {Ahrens, Willow and Donenfeld, Daniel and Kjolstad, Fredrik and Amarasinghe, Saman},
	month = feb,
	year = {2023},
	pages = {41--54},
}

@article{ahrens_finch_2025,
	series = {{OOPSLA}},
	title = {Finch: {Sparse} and {Structured} {Tensor} {Programming} with {Control} {Flow}},
	volume = {9},
	url = {https://doi.org/10.1145/3720473},
	doi = {10.1145/3720473},
	number = {OOPSLA1},
	journal = {Proc. ACM Program. Lang.},
	author = {Ahrens, Willow and Collin, Teodoro Fields and Patel, Radha and Deeds, Kyle and Hong, Changwan and Amarasinghe, Saman},
	month = apr,
	year = {2025},
	note = {Place: New York, NY, USA
Publisher: Association for Computing Machinery},
}

@article{deeds_galley_2025,
	title = {Galley: {Modern} {Query} {Optimization} for {Sparse} {Tensor} {Programs}},
	volume = {3},
	shorttitle = {Galley},
	url = {https://doi.org/10.1145/3725301},
	doi = {10.1145/3725301},
	number = {3},
	urldate = {2026-01-12},
	journal = {Proc. ACM Manag. Data},
	author = {Deeds, Kyle and Ahrens, Willow and Balazinska, Magdalena and Suciu, Dan},
	month = jun,
	year = {2025},
	pages = {164:1--164:24},
}

@inproceedings{kjolstad_tensor_2019,
	series = {{CGO}},
	title = {Tensor {Algebra} {Compilation} with {Workspaces}},
	copyright = {All rights reserved},
	url = {https://doi.org/10.1109/CGO.2019.8661185},
	doi = {10.1109/CGO.2019.8661185},
	booktitle = {2019 {IEEE}/{ACM} {International} {Symposium} on {Code} {Generation} and {Optimization} ({CGO})},
	publisher = {CGO},
	author = {Kjolstad, Fredrik and Ahrens, Willow and Kamil, Shoaib and Amarasinghe, Saman},
	month = feb,
	year = {2019},
	pages = {180--192},
}

@inproceedings{kjolstad_taco_2017,
	address = {Urbana-Champaign, IL, USA},
	series = {{ASE} 2017},
	title = {taco: a tool to generate tensor algebra kernels},
	isbn = {978-1-5386-2684-9},
	shorttitle = {taco},
	urldate = {2021-09-10},
	booktitle = {Proceedings of the 32nd {IEEE}/{ACM} {International} {Conference} on {Automated} {Software} {Engineering}},
	publisher = {IEEE Press},
	author = {Kjolstad, Fredrik and Chou, Stephen and Lugato, David and Kamil, Shoaib and Amarasinghe, Saman},
	month = oct,
	year = {2017},
	pages = {943--948},
}

@article{chou_format_2018,
	title = {Format abstraction for sparse tensor algebra compilers},
	volume = {2},
	url = {https://doi.org/10.1145/3276493},
	doi = {10.1145/3276493},
	number = {OOPSLA},
	urldate = {2021-11-12},
	journal = {Proceedings of the ACM on Programming Languages},
	author = {Chou, Stephen and Kjolstad, Fredrik and Amarasinghe, Saman},
	month = oct,
	year = {2018},
	pages = {123:1--123:30},
}

@article{tian_high-performance_2021,
	title = {A {High}-{Performance} {Sparse} {Tensor} {Algebra} {Compiler} in {Multi}-{Level} {IR}},
	url = {http://arxiv.org/abs/2102.05187},
	urldate = {2021-11-12},
	journal = {arXiv:2102.05187 [cs]},
	author = {Tian, Ruiqin and Guo, Luanzheng and Li, Jiajia and Ren, Bin and Kestor, Gokcen},
	month = feb,
	year = {2021},
	note = {arXiv: 2102.05187},
}

@inproceedings{ahrens_autoscheduling_2022,
	address = {New York, NY, USA},
	series = {{PLDI}},
	title = {Autoscheduling for sparse tensor algebra with an asymptotic cost model},
	copyright = {All rights reserved},
	isbn = {978-1-4503-9265-5},
	url = {https://doi.org/10.1145/3519939.3523442},
	doi = {10.1145/3519939.3523442},
	urldate = {2022-07-21},
	booktitle = {Proceedings of the 43rd {ACM} {SIGPLAN} {International} {Conference} on {Programming} {Language} {Design} and {Implementation}},
	publisher = {Association for Computing Machinery},
	author = {Ahrens, Willow and Kjolstad, Fredrik and Amarasinghe, Saman},
	month = jun,
	year = {2022},
	pages = {269--285},
}

@article{kjolstad_tensor_2017,
	title = {The {Tensor} {Algebra} {Compiler}},
	volume = {1},
	issn = {2475-1421},
	url = {http://doi.acm.org/10.1145/3133901},
	doi = {10.1145/3133901},
	number = {OOPSLA},
	urldate = {2019-11-20},
	journal = {Proc. ACM Program. Lang.},
	author = {Kjolstad, Fredrik and Kamil, Shoaib and Chou, Stephen and Lugato, David and Amarasinghe, Saman},
	month = oct,
	year = {2017},
	pages = {77:1--77:29},
}

@inproceedings{nayak_teaal_2023,
	address = {New York, NY, USA},
	series = {{MICRO} '23},
	title = {{TeAAL}: {A} {Declarative} {Framework} for {Modeling} {Sparse} {Tensor} {Accelerators}},
	isbn = {979-8-4007-0329-4},
	shorttitle = {{TeAAL}},
	url = {https://doi.org/10.1145/3613424.3623791},
	doi = {10.1145/3613424.3623791},
	urldate = {2024-04-24},
	booktitle = {Proceedings of the 56th {Annual} {IEEE}/{ACM} {International} {Symposium} on {Microarchitecture}},
	publisher = {Association for Computing Machinery},
	author = {Nayak, Nandeeka and Odemuyiwa, Toluwanimi O. and Ugare, Shubham and Fletcher, Christopher and Pellauer, Michael and Emer, Joel},
	month = dec,
	year = {2023},
	pages = {1255--1270},
}

@article{vuduc_oski:_2005,
	title = {{OSKI}: {A} library of automatically tuned sparse matrix kernels},
	volume = {16},
	issn = {1742-6596},
	shorttitle = {{OSKI}},
	url = {https://doi.org/10.1088/1742-6596/16/1/071},
	doi = {10.1088/1742-6596/16/1/071},
	language = {en},
	urldate = {2021-09-10},
	journal = {Journal of Physics: Conference Series},
	author = {Vuduc, Richard and Demmel, James W. and Yelick, Katherine A.},
	month = jan,
	year = {2005},
	note = {Publisher: IOP Publishing},
	pages = {521--530},
}

@inproceedings{hutchison_laradb_2017,
	address = {New York, NY, USA},
	series = {{BeyondMR}'17},
	title = {{LaraDB}: {A} {Minimalist} {Kernel} for {Linear} and {Relational} {Algebra} {Computation}},
	isbn = {978-1-4503-5019-8},
	shorttitle = {{LaraDB}},
	url = {http://doi.org/10.1145/3070607.3070608},
	doi = {10.1145/3070607.3070608},
	urldate = {2022-03-15},
	booktitle = {Proceedings of the 4th {ACM} {SIGMOD} {Workshop} on {Algorithms} and {Systems} for {MapReduce} and {Beyond}},
	publisher = {Association for Computing Machinery},
	author = {Hutchison, Dylan and Howe, Bill and Suciu, Dan},
	month = may,
	year = {2017},
	pages = {1--10},
}

@article{ngo_worst-case_2018,
	title = {Worst-case {Optimal} {Join} {Algorithms}},
	volume = {65},
	issn = {0004-5411},
	url = {http://doi.acm.org/10.1145/3180143},
	doi = {10.1145/3180143},
	number = {3},
	urldate = {2019-09-26},
	journal = {J. ACM},
	author = {Ngo, Hung Q. and Porat, Ely and Ré, Christopher and Rudra, Atri},
	month = mar,
	year = {2018},
	pages = {16:1--16:40},
}

@incollection{chakrabarti_r-mat_2004,
	series = {Proceedings},
	title = {R-{MAT}: {A} {Recursive} {Model} for {Graph} {Mining}},
	isbn = {978-0-89871-568-2},
	shorttitle = {R-{MAT}},
	url = {https://epubs.siam.org/doi/10.1137/1.9781611972740.43},
	urldate = {2022-07-22},
	booktitle = {Proceedings of the 2004 {SIAM} {International} {Conference} on {Data} {Mining} ({SDM})},
	publisher = {Society for Industrial and Applied Mathematics},
	author = {Chakrabarti, Deepayan and Zhan, Yiping and Faloutsos, Christos},
	month = apr,
	year = {2004},
	doi = {10.1137/1.9781611972740.43},
	pages = {442--446},
}

@inproceedings{zhang_gamma_2021,
	address = {Virtual USA},
	title = {Gamma: leveraging {Gustavson}’s algorithm to accelerate sparse matrix multiplication},
	isbn = {978-1-4503-8317-2},
	shorttitle = {Gamma},
	url = {https://dl.acm.org/doi/10.1145/3445814.3446702},
	doi = {10.1145/3445814.3446702},
	language = {en},
	urldate = {2024-04-19},
	booktitle = {Proceedings of the 26th {ACM} {International} {Conference} on {Architectural} {Support} for {Programming} {Languages} and {Operating} {Systems}},
	publisher = {ACM},
	author = {Zhang, Guowei and Attaluri, Nithya and Emer, Joel S. and Sanchez, Daniel},
	month = apr,
	year = {2021},
	pages = {687--701},
}

@article{shaikhha_functional_2022,
	title = {Functional collection programming with semi-ring dictionaries},
	volume = {6},
	url = {https://dl.acm.org/doi/10.1145/3527333},
	doi = {10.1145/3527333},
	number = {OOPSLA1},
	urldate = {2023-07-10},
	journal = {Proceedings of the ACM on Programming Languages},
	author = {Shaikhha, Amir and Huot, Mathieu and Smith, Jaclyn and Olteanu, Dan},
	month = apr,
	year = {2022},
	pages = {89:1--89:33},
}

@inproceedings{solomonik_cyclops_2013,
	title = {Cyclops {Tensor} {Framework}: {Reducing} {Communication} and {Eliminating} {Load} {Imbalance} in {Massively} {Parallel} {Contractions}},
	shorttitle = {Cyclops {Tensor} {Framework}},
	doi = {10.1109/IPDPS.2013.112},
	booktitle = {2013 {IEEE} 27th {International} {Symposium} on {Parallel} and {Distributed} {Processing}},
	author = {Solomonik, Edgar and Matthews, Devin and Hammond, Jeff and Demmel, James},
	month = may,
	year = {2013},
	note = {ISSN: 1530-2075},
	pages = {813--824},
}

@inproceedings{bik_compilation_1993,
	address = {New York, NY, USA},
	series = {{ICS} '93},
	title = {Compilation techniques for sparse matrix computations},
	isbn = {978-0-89791-600-4},
	url = {http://doi.org/10.1145/165939.166023},
	doi = {10.1145/165939.166023},
	urldate = {2021-09-10},
	booktitle = {Proceedings of the 7th international conference on {Supercomputing}},
	publisher = {Association for Computing Machinery},
	author = {Bik, Aart J. C. and Wijshoff, Harry A. G.},
	month = aug,
	year = {1993},
	pages = {416--424},
}

@inproceedings{sommer_mnc:_2019,
	address = {New York, NY, USA},
	series = {{SIGMOD} '19},
	title = {{MNC}: {Structure}-{Exploiting} {Sparsity} {Estimation} for {Matrix} {Expressions}},
	isbn = {978-1-4503-5643-5},
	shorttitle = {{MNC}},
	url = {http://doi.acm.org/10.1145/3299869.3319854},
	doi = {10.1145/3299869.3319854},
	urldate = {2019-07-28},
	booktitle = {Proceedings of the 2019 {International} {Conference} on {Management} of {Data}},
	publisher = {ACM},
	author = {Sommer, Johanna and Boehm, Matthias and Evfimievski, Alexandre V. and Reinwald, Berthold and Haas, Peter J.},
	year = {2019},
	pages = {1607--1623},
}

@article{cohen_structure_1998,
	title = {Structure {Prediction} and {Computation} of {Sparse} {Matrix} {Products}},
	volume = {2},
	issn = {1573-2886},
	url = {https://doi.org/10.1023/A:1009716300509},
	doi = {10.1023/A:1009716300509},
	language = {en},
	number = {4},
	urldate = {2019-09-17},
	journal = {Journal of Combinatorial Optimization},
	author = {Cohen, Edith},
	month = dec,
	year = {1998},
	pages = {307--332},
}

@inproceedings{cohen_optimizing_1996,
	series = {Lecture {Notes} in {Computer} {Science}},
	title = {On optimizing multiplications of sparse matrices},
	isbn = {978-3-540-68453-4},
	language = {en},
	booktitle = {Integer {Programming} and {Combinatorial} {Optimization}},
	publisher = {Springer Berlin Heidelberg},
	author = {Cohen, Edith},
	editor = {Cunningham, William H. and McCormick, S. Thomas and Queyranne, Maurice},
	year = {1996},
	pages = {219--233},
}

@article{DBLP:journals/pacmmod/KhamisNOS24,
  author       = {Mahmoud Abo Khamis and
                  Vasileios Nakos and
                  Dan Olteanu and
                  Dan Suciu},
  title        = {Join Size Bounds using l\({}_{\mbox{p}}\)-Norms on Degree Sequences},
  journal      = {Proc. {ACM} Manag. Data},
  volume       = {2},
  number       = {2},
  pages        = {96},
  year         = {2024},
  url          = {https://doi.org/10.1145/3651597},
  doi          = {10.1145/3651597},
  bibsource    = {dblp computer science bibliography, https://dblp.org}
}

@article{dias_sparseauto_2024,
	title = {{SparseAuto}: {An} {Auto}-scheduler for {Sparse} {Tensor} {Computations} using {Recursive} {Loop} {Nest} {Restructuring}},
	volume = {8},
	shorttitle = {{SparseAuto}},
	url = {https://dl.acm.org/doi/10.1145/3689730},
	doi = {10.1145/3689730},
	number = {OOPSLA2},
	urldate = {2026-10-28},
	journal = {Proceedings of the ACM on Programming Languages},
	author = {Dias, Adhitha and Anderson, Logan and Sundararajah, Kirshanthan and Pelenitsyn, Artem and Kulkarni, Milind},
	month = oct,
	year = {2024},
	pages = {290:527--290:556},
}

@inproceedings{yan_fast_2026,
	address = {Sydney, Australia},
	title = {Fast {Autoscheduling} for {Sparse} {ML} {Frameworks}},
	isbn = {979-8-3315-9288-2},
	url = {https://ieeexplore.ieee.org/document/11394842/},
	doi = {10.1109/CGO68049.2026.11394842},
	language = {en},
	urldate = {2026-10-28},
	booktitle = {2026 {IEEE}/{ACM} {International} {Symposium} on {Code} {Generation} and {Optimization} ({CGO})},
	publisher = {IEEE},
	author = {Yan, Bobby and Root, Alexander J and Gale, Trevor and Broman, David and Kjolstad, Fredrik},
	month = jan,
	year = {2026},
	pages = {28--43},
}

@article{wang_spores_2020,
	title = {{SPORES}: sum-product optimization via relational equality saturation for large scale linear algebra},
	volume = {13},
	issn = {2150-8097},
	shorttitle = {{SPORES}},
	url = {https://dl.acm.org/doi/10.14778/3407790.3407799},
	doi = {10.14778/3407790.3407799},
	language = {en},
	number = {12},
	urldate = {2022-03-15},
	journal = {Proceedings of the VLDB Endowment},
	author = {Wang, Yisu Remy and Hutchison, Shana and Leang, Jonathan and Howe, Bill and Suciu, Dan},
	month = aug,
	year = {2020},
	pages = {1919--1932},
}

@article{yuan_tensor_2021,
	title = {Tensor relational algebra for distributed machine learning system design},
	volume = {14},
	issn = {2150-8097},
	url = {https://dl.acm.org/doi/10.14778/3457390.3457399},
	doi = {10.14778/3457390.3457399},
	language = {en},
	number = {8},
	urldate = {2022-03-15},
	journal = {Proceedings of the VLDB Endowment},
	author = {Yuan, Binhang and Jankov, Dimitrije and Zou, Jia and Tang, Yuxin and Bourgeois, Daniel and Jermaine, Chris},
	month = apr,
	year = {2021},
	pages = {1338--1350},
}

@article{yu_scalable_2021,
	title = {Scalable {Relational} {Query} {Processing} on {Big} {Matrix} {Data}},
	url = {http://arxiv.org/abs/2110.01767},
	language = {en},
	urldate = {2021-10-11},
	journal = {arXiv:2110.01767 [cs]},
	author = {Yu, Yongyang and Tang, Mingjie and Aref, Walid G.},
	month = oct,
	year = {2021},
	note = {arXiv: 2110.01767},
}

@inproceedings{li_wander_2016,
	address = {San Francisco California USA},
	title = {Wander {Join}: {Online} {Aggregation} via {Random} {Walks}},
	isbn = {978-1-4503-3531-7},
	shorttitle = {Wander {Join}},
	url = {https://dl.acm.org/doi/10.1145/2882903.2915235},
	doi = {10.1145/2882903.2915235},
	language = {en},
	urldate = {2023-04-04},
	booktitle = {Proceedings of the 2016 {International} {Conference} on {Management} of {Data}},
	publisher = {ACM},
	author = {Li, Feifei and Wu, Bin and Yi, Ke and Zhao, Zhuoyue},
	month = jun,
	year = {2016},
	pages = {615--629},
}

@inproceedings{cai_pessimistic_2019,
	address = {New York, NY, USA},
	series = {{SIGMOD} '19},
	title = {Pessimistic {Cardinality} {Estimation}: {Tighter} {Upper} {Bounds} for {Intermediate} {Join} {Cardinalities}},
	isbn = {978-1-4503-5643-5},
	shorttitle = {Pessimistic {Cardinality} {Estimation}},
	url = {https://dl.acm.org/doi/10.1145/3299869.3319894},
	doi = {10.1145/3299869.3319894},
	urldate = {2026-06-07},
	booktitle = {Proceedings of the 2019 {International} {Conference} on {Management} of {Data}},
	publisher = {Association for Computing Machinery},
	author = {Cai, Walter and Balazinska, Magdalena and Suciu, Dan},
	month = jun,
	year = {2019},
	pages = {18--35},
}

@article{wu_factorjoin_2023,
	title = {{FactorJoin}: {A} {New} {Cardinality} {Estimation} {Framework} for {Join} {Queries}},
	volume = {1},
	shorttitle = {{FactorJoin}},
	url = {https://dl.acm.org/doi/10.1145/3588721},
	doi = {10.1145/3588721},
	number = {1},
	urldate = {2026-06-08},
	journal = {Proceedings of the ACM on Management of Data},
	author = {Wu, Ziniu and Negi, Parimarjan and Alizadeh, Mohammad and Kraska, Tim and Madden, Samuel},
	month = may,
	year = {2023},
	pages = {41:1--41:27},
}

@article{zhang_lpbound_2025,
	title = {{LpBound}: {Pessimistic} {Cardinality} {Estimation} {Using} $\ell_p$-{Norms} of {Degree} {Sequences}},
	volume = {3},
	shorttitle = {{LpBound}},
	url = {https://dl.acm.org/doi/10.1145/3725321},
	doi = {10.1145/3725321},
	number = {3},
	urldate = {2026-06-08},
	journal = {Proceedings of the ACM on Management of Data},
	author = {Zhang, Haozhe and Mayer, Christoph and Abo Khamis, Mahmoud and Olteanu, Dan and Suciu, Dan},
	month = jun,
	year = {2025},
	pages = {184:1--184:27},
}

@article{heddes_convolution_2024,
	title = {Convolution and {Cross}-{Correlation} of {Count} {Sketches} {Enables} {Fast} {Cardinality} {Estimation} of {Multi}-{Join} {Queries}},
	volume = {2},
	url = {https://dl.acm.org/doi/10.1145/3654932},
	doi = {10.1145/3654932},
	number = {3},
	urldate = {2026-06-08},
	journal = {Proceedings of the ACM on Management of Data},
	author = {Heddes, Mike and Nunes, Igor and Givargis, Tony and Nicolau, Alex},
	month = may,
	year = {2024},
	pages = {129:1--129:26},
}

@article{kipf_estimating_nodate,
	title = {Estimating {Filtered} {Group}-{By} {Queries} is {Hard}: {Deep} {Learning} to the {Rescue}},
	language = {en},
	author = {Kipf, Andreas and Freitag, Michael and Vorona, Dimitri and Boncz, Peter and Neumann, Thomas and Kemper, Alfons},
}

@inproceedings{nguyen_random_2020,
	title = {Random {Sampling} for {Group}-{By} {Queries}},
	issn = {2375-026X},
	url = {https://ieeexplore.ieee.org/document/9101827},
	doi = {10.1109/ICDE48307.2020.00053},
	urldate = {2026-06-08},
	booktitle = {2020 {IEEE} 36th {International} {Conference} on {Data} {Engineering} ({ICDE})},
	author = {Nguyen, Trong Duc and Shih, Ming-Hung and Parvathaneni, Sai Sree and Xu, Bojian and Srivastava, Divesh and Tirthapura, Srikanta},
	month = apr,
	year = {2020},
	note = {ISSN: 2375-026X},
	pages = {541--552},
}

@inproceedings{izenov_compass_2021,
	address = {New York, NY, USA},
	series = {{SIGMOD} '21},
	title = {{COMPASS}: {Online} {Sketch}-based {Query} {Optimization} for {In}-{Memory} {Databases}},
	isbn = {978-1-4503-8343-1},
	shorttitle = {{COMPASS}},
	url = {https://dl.acm.org/doi/10.1145/3448016.3452840},
	doi = {10.1145/3448016.3452840},
	urldate = {2026-06-07},
	booktitle = {Proceedings of the 2021 {International} {Conference} on {Management} of {Data}},
	publisher = {Association for Computing Machinery},
	author = {Izenov, Yesdaulet and Datta, Asoke and Rusu, Florin and Shin, Jun Hyung},
	month = jun,
	year = {2021},
	pages = {804--816},
}

@article{cormode_synopses_2011,
	title = {Synopses for {Massive} {Data}: {Samples}, {Histograms}, {Wavelets}, {Sketches}},
	volume = {4},
	issn = {1931-7883},
	shorttitle = {Synopses for {Massive} {Data}},
	url = {https://doi.org/10.1561/1900000004},
	doi = {10.1561/1900000004},
	number = {1-3},
	urldate = {2026-06-08},
	journal = {Foundations and Trends in Databases},
	author = {Cormode, Graham and Garofalakis, Minos and Haas, Peter J. and Jermaine, Chris},
	month = dec,
	year = {2011},
	pages = {1--294},
}

@article{haas_estimating_1998,
	title = {Estimating the {Number} of {Classes} in a {Finite} {Population}},
	volume = {93},
	issn = {0162-1459},
	url = {https://www.jstor.org/stable/2670061},
	doi = {10.2307/2670061},
	number = {444},
	urldate = {2026-06-08},
	journal = {Journal of the American Statistical Association},
	publisher = {[American Statistical Association, Taylor \& Francis, Ltd.]},
	author = {Haas, Peter J. and Stokes, Lynne},
	year = {1998},
	pages = {1475--1487},
}

@article{gustavson_two_1978,
    title = {Two {Fast} {Algorithms} for {Sparse} {Matrices}: {Multiplication} and {Permuted} {Transposition}},
    volume = {4},
    issn = {0098-3500},
    url = {https://doi.org/10.1145/355791.355796},
    doi = {10.1145/355791.355796},
    number = {3},
    journal = {ACM Transactions on Mathematical Software},
    publisher = {Association for Computing Machinery},
    author = {Gustavson, Fred G.},
    year = {1978},
    pages = {250--269},
}

@inproceedings{lacouture_fuseflow_2026,
author = {Lacouture, Rubens and Zhang, Nathan and Sharma, Ritvik and Siracusa, Marco and Kjolstad, Fredrik and Olukotun, Kunle and Hsu, Olivia},
title = {FuseFlow: A Fusion-Centric Compilation Framework for Sparse Deep Learning on Streaming Dataflow},
year = {2026},
isbn = {9798400723599},
publisher = {Association for Computing Machinery},
address = {New York, NY, USA},
url = {https://doi.org/10.1145/3779212.3790165},
doi = {10.1145/3779212.3790165},
booktitle = {Proceedings of the 31st ACM International Conference on Architectural Support for Programming Languages and Operating Systems, Volume 2},
pages = {798–820},
numpages = {23},
location = {Pittsburgh, PA, USA},
series = {ASPLOS '26}
}

@article{eisenstat_yale_1982,
	title = {Yale sparse matrix package {I}: {The} symmetric codes},
	volume = {18},
	copyright = {Copyright © 1982 John Wiley \& Sons, Ltd},
	issn = {1097-0207},
	shorttitle = {Yale sparse matrix package {I}},
	url = {https://onlinelibrary.wiley.com/doi/abs/10.1002/nme.1620180804},
	doi = {10.1002/nme.1620180804},
	language = {en},
	number = {8},
	urldate = {2020-02-13},
	journal = {International Journal for Numerical Methods in Engineering},
	author = {Eisenstat, S. C. and Gursky, M. C. and Schultz, M. H. and Sherman, A. H.},
	year = {1982},
	pages = {1145--1151},
}

@article{kolda_tensor_2009,
	title = {Tensor {Decompositions} and {Applications}},
	volume = {51},
	issn = {0036-1445},
	url = {https://epubs-siam-org.libproxy.mit.edu/doi/10.1137/07070111X},
	doi = {10.1137/07070111X},
	number = {3},
	urldate = {2021-09-10},
	journal = {SIAM Review},
	publisher = {Society for Industrial and Applied Mathematics},
	author = {Kolda, Tamara G. and Bader, Brett W.},
	month = aug,
	year = {2009},
	pages = {455--500},
}

@inproceedings{DBLP:conf/sigmod/Sun020,
  author       = {Shixuan Sun and
                  Qiong Luo},
  editor       = {David Maier and
                  Rachel Pottinger and
                  AnHai Doan and
                  Wang{-}Chiew Tan and
                  Abdussalam Alawini and
                  Hung Q. Ngo},
  title        = {In-Memory Subgraph Matching: An In-depth Study},
  booktitle    = {Proceedings of the 2020 International Conference on Management of
                  Data, {SIGMOD} Conference 2020, online conference [Portland, OR, USA],
                  June 14-19, 2020},
  pages        = {1083--1098},
  publisher    = {{ACM}},
  year         = {2020},
  url          = {https://doi.org/10.1145/3318464.3380581},
  doi          = {10.1145/3318464.3380581},
  bibsource    = {dblp computer science bibliography, https://dblp.org}
}

@inproceedings{cheshmi_parsy_2018,
	title = {{ParSy}: {Inspection} and {Transformation} of {Sparse} {Matrix} {Computations} for {Parallelism}},
	shorttitle = {{ParSy}},
	url = {https://ieeexplore.ieee.org/abstract/document/8665791},
	doi = {10.1109/SC.2018.00065},
	urldate = {2024-01-02},
	booktitle = {{SC18}: {International} {Conference} for {High} {Performance} {Computing}, {Networking}, {Storage} and {Analysis}},
	author = {Cheshmi, Kazem and Kamil, Shoaib and Strout, Michelle Mills and Dehnavi, Maryam Mehri},
	month = nov,
	year = {2018},
	pages = {779--793},
}

@inproceedings{cheshmi_sympiler_2017,
	address = {New York, NY, USA},
	series = {{SC} '17},
	title = {Sympiler: transforming sparse matrix codes by decoupling symbolic analysis},
	isbn = {978-1-4503-5114-0},
	shorttitle = {Sympiler},
	url = {https://doi.org/10.1145/3126908.3126936},
	doi = {10.1145/3126908.3126936},
	urldate = {2024-01-02},
	booktitle = {Proceedings of the {International} {Conference} for {High} {Performance} {Computing}, {Networking}, {Storage} and {Analysis}},
	publisher = {Association for Computing Machinery},
	author = {Cheshmi, Kazem and Kamil, Shoaib and Strout, Michelle Mills and Dehnavi, Maryam Mehri},
	month = nov,
	year = {2017},
	pages = {1--13},
}

@inproceedings{popoola_code_2023,
	address = {New York, NY, USA},
	series = {{CGO} 2023},
	title = {Code {Synthesis} for {Sparse} {Tensor} {Format} {Conversion} and {Optimization}},
	isbn = {979-8-4007-0101-6},
	url = {https://dl.acm.org/doi/10.1145/3579990.3580021},
	doi = {10.1145/3579990.3580021},
	urldate = {2023-03-20},
	booktitle = {Proceedings of the 21st {ACM}/{IEEE} {International} {Symposium} on {Code} {Generation} and {Optimization}},
	publisher = {Association for Computing Machinery},
	author = {Popoola, Tobi and Zhao, Tuowen and St. George, Aaron and Bhetwal, Kalyan and Strout, Michelle Mills and Hall, Mary and Olschanowsky, Catherine},
	month = feb,
	year = {2023},
	pages = {28--40},
}

@inproceedings{benatia_sparse_2016,
	title = {Sparse {Matrix} {Format} {Selection} with {Multiclass} {SVM} for {SpMV} on {GPU}},
	issn = {2332-5690},
	doi = {10.1109/ICPP.2016.64},
	booktitle = {2016 45th {International} {Conference} on {Parallel} {Processing} ({ICPP})},
	author = {Benatia, Akrem and Ji, Weixing and Wang, Yizhuo and Shi, Feng},
	month = aug,
	year = {2016},
	pages = {496--505},
}

@inproceedings{guo_model-driven_2011,
	address = {New York, NY, USA},
	series = {{TG} '11},
	title = {A model-driven partitioning and auto-tuning integrated framework for sparse matrix-vector multiplication on {GPUs}},
	isbn = {978-1-4503-0888-5},
	url = {https://doi.org/10.1145/2016741.2016744},
	doi = {10.1145/2016741.2016744},
	urldate = {2021-07-13},
	booktitle = {Proceedings of the 2011 {TeraGrid} {Conference}: {Extreme} {Digital} {Discovery}},
	publisher = {Association for Computing Machinery},
	author = {Guo, Ping and Huang, He and Chen, Qichang and Wang, Liqiang and Lee, En-Jui and Chen, Po},
	month = jul,
	year = {2011},
	pages = {1--8},
}

@phdthesis{vuduc_automatic_2004,
	address = {Berkeley, CA, USA},
	title = {Automatic performance tuning of sparse matrix kernels},
	url = {http://bebop.cs.berkeley.edu/pubs/vuduc2003-dissertation.pdf},
	school = {University of California},
	author = {Vuduc, Richard W.},
	month = jan,
	year = {2004},
}

@article{balaprakash_autotuning_2018,
	title = {Autotuning in {High}-{Performance} {Computing} {Applications}},
	volume = {106},
	issn = {0018-9219, 1558-2256},
	doi = {10.1109/JPROC.2018.2841200},
	number = {11},
	journal = {Proceedings of the IEEE},
	author = {Balaprakash, Prasanna and Dongarra, Jack and Gamblin, Todd and Hall, Mary and Hollingsworth, Jeffrey K. and Norris, Boyana and Vuduc, Richard},
	month = nov,
	year = {2018},
	pages = {2068--2083},
}

@inproceedings{venkat_automating_2016,
	title = {Automating {Wavefront} {Parallelization} for {Sparse} {Matrix} {Computations}},
	issn = {2167-4337},
	doi = {10.1109/SC.2016.40},
	booktitle = {{SC} '16: {Proceedings} of the {International} {Conference} for {High} {Performance} {Computing}, {Networking}, {Storage} and {Analysis}},
	author = {Venkat, Anand and Mohammadi, Mahdi Soltan and Park, Jongsoo and Rong, Hongbo and Barik, Rajkishore and Strout, Michelle Mills and Hall, Mary},
	month = nov,
	year = {2016},
	pages = {480--491},
}

@misc{tang_automated_2026,
	title = {Automated {Tensor}-{Relational} {Decomposition} for {Large}-{Scale} {Sparse} {Tensor} {Computation}},
	url = {http://arxiv.org/abs/2603.08957},
	doi = {10.48550/arXiv.2603.08957},
	urldate = {2026-11-13},
	publisher = {arXiv},
	author = {Tang, Yuxin and Xin, Zhiyuan and Ding, Zhimin and Yao, Xinyu and Bourgeois, Daniel and Patel, Tirthak and Jermaine, Chris},
	month = mar,
	year = {2026},
	note = {arXiv:2603.08957 [cs.MS]},
}

@article{anderson_efficient_2021,
	title = {Efficient automatic scheduling of imaging and vision pipelines for the {GPU}},
	volume = {5},
	url = {https://doi.org/10.1145/3485486},
	doi = {10.1145/3485486},
	number = {OOPSLA},
	urldate = {2021-11-18},
	journal = {Proceedings of the ACM on Programming Languages},
	author = {Anderson, Luke and Adams, Andrew and Ma, Karima and Li, Tzu-Mao and Jin, Tian and Ragan-Kelley, Jonathan},
	month = oct,
	year = {2021},
	pages = {109:1--109:28},
}

@article{strout_approach_2016,
	title = {An approach for code generation in the {Sparse} {Polyhedral} {Framework}},
	volume = {53},
	issn = {0167-8191},
	url = {https://www.sciencedirect.com/science/article/pii/S0167819116000557},
	doi = {10.1016/j.parco.2016.02.004},
	language = {en},
	urldate = {2021-11-12},
	journal = {Parallel Computing},
	author = {Strout, Michelle Mills and LaMielle, Alan and Carter, Larry and Ferrante, Jeanne and Kreaseck, Barbara and Olschanowsky, Catherine},
	month = apr,
	year = {2016},
	pages = {32--57},
}

@inproceedings{rong_sparso_2016,
	title = {Sparso: {Context}-driven {Optimizations} of {Sparse} {Linear} {Algebra}},
	isbn = {978-1-4503-4121-9},
	booktitle = {Proceedings of the 2016 {International} {Conference} on {Parallel} {Architectures} and {Compilation}},
	publisher = {ACM},
	author = {Rong, Hongbo and Park, Jongsoo and Xiang, Lingxiang and Anderson, Todd A. and Smelyanskiy, Mikhail},
	year = {2016},
	pages = {247--259},
}

@article{choi_model-driven_2010,
	title = {Model-driven autotuning of sparse matrix-vector multiply on {GPUs}},
	volume = {45},
	issn = {0362-1340},
	url = {http://doi.org/10.1145/1837853.1693471},
	doi = {10.1145/1837853.1693471},
	number = {5},
	urldate = {2021-07-13},
	journal = {ACM SIGPLAN Notices},
	author = {Choi, Jee W. and Singh, Amik and Vuduc, Richard W.},
	month = jan,
	year = {2010},
	pages = {115--126},
}

@inproceedings{strout_set_2012,
	series = {Lecture {Notes} in {Computer} {Science}},
	title = {Set and {Relation} {Manipulation} for the {Sparse} {Polyhedral} {Framework}},
	isbn = {978-3-642-37657-3 978-3-642-37658-0},
	url = {https://link.springer.com/chapter/10.1007/978-3-642-37658-0_5},
	doi = {10.1007/978-3-642-37658-0_5},
	language = {en},
	urldate = {2018-04-15},
	booktitle = {Languages and {Compilers} for {Parallel} {Computing}},
	publisher = {Springer, Berlin, Heidelberg},
	author = {Strout, Michelle Mills and Georg, Geri and Olschanowsky, Catherine},
	month = sep,
	year = {2012},
	pages = {61--75},
}

@inproceedings{luo_automatic_2021,
	address = {New York, NY, USA},
	title = {Automatic {Optimization} of {Matrix} {Implementations} for {Distributed} {Machine} {Learning} and {Linear} {Algebra}},
	isbn = {978-1-4503-8343-1},
	url = {http://doi.org/10.1145/3448016.3457317},
	doi = {10.1145/3448016.3457317},
	urldate = {2022-03-15},
	booktitle = {Proceedings of the 2021 {International} {Conference} on {Management} of {Data}},
	publisher = {Association for Computing Machinery},
	author = {Luo, Shangyu and Jankov, Dimitrije and Yuan, Binhang and Jermaine, Chris},
	month = jun,
	year = {2021},
	pages = {1222--1234},
}

@inproceedings{nisa_effective_2018,
	title = {Effective {Machine} {Learning} {Based} {Format} {Selection} and {Performance} {Modeling} for {SpMV} on {GPUs}},
	doi = {10.1109/IPDPSW.2018.00164},
	booktitle = {2018 {IEEE} {International} {Parallel} and {Distributed} {Processing} {Symposium} {Workshops} ({IPDPSW})},
	author = {Nisa, Israt and Siegel, Charles and Rajam, Aravind Sukumaran and Vishnu, Abhinav and Sadayappan, P.},
	month = may,
	year = {2018},
	pages = {1056--1065},
}

@inproceedings{dhandhania_explaining_2021,
	address = {New York, NY, USA},
	series = {{ICPP} {Workshops} '21},
	title = {Explaining the {Performance} of {Supervised} and {Semi}-{Supervised} {Methods} for {Automated} {Sparse} {Matrix} {Format} {Selection}},
	isbn = {978-1-4503-8441-4},
	url = {https://doi.org/10.1145/3458744.3474049},
	doi = {10.1145/3458744.3474049},
	urldate = {2021-10-07},
	booktitle = {50th {International} {Conference} on {Parallel} {Processing} {Workshop}},
	publisher = {Association for Computing Machinery},
	author = {Dhandhania, Sunidhi and Deodhar, Akshay and Pogorelov, Konstantin and Biswas, Swarnendu and Langguth, Johannes},
	month = aug,
	year = {2021},
	pages = {1--10},
}

@inproceedings{venkat_loop_2015,
	address = {New York, NY, USA},
	series = {{PLDI} '15},
	title = {Loop and data transformations for sparse matrix code},
	isbn = {978-1-4503-3468-6},
	url = {http://doi.org/10.1145/2737924.2738003},
	doi = {10.1145/2737924.2738003},
	urldate = {2021-09-10},
	booktitle = {Proceedings of the 36th {ACM} {SIGPLAN} {Conference} on {Programming} {Language} {Design} and {Implementation}},
	publisher = {Association for Computing Machinery},
	author = {Venkat, Anand and Hall, Mary and Strout, Michelle},
	month = jun,
	year = {2015},
	pages = {521--532},
}

@article{adams_learning_2019,
	title = {Learning to optimize halide with tree search and random programs},
	volume = {38},
	issn = {0730-0301},
	url = {https://doi.org/10.1145/3306346.3322967},
	doi = {10.1145/3306346.3322967},
	number = {4},
	urldate = {2021-11-19},
	journal = {ACM Transactions on Graphics},
	author = {Adams, Andrew and Ma, Karima and Anderson, Luke and Baghdadi, Riyadh and Li, Tzu-Mao and Gharbi, Michaël and Steiner, Benoit and Johnson, Steven and Fatahalian, Kayvon and Durand, Frédo and Ragan-Kelley, Jonathan},
	month = jul,
	year = {2019},
	pages = {121:1--121:12},
}

@inproceedings{zhao_bridging_2018,
	address = {New York, NY, USA},
	series = {{PPoPP} '18},
	title = {Bridging the gap between deep learning and sparse matrix format selection},
	isbn = {978-1-4503-4982-6},
	url = {https://doi.org/10.1145/3178487.3178495},
	doi = {10.1145/3178487.3178495},
	urldate = {2022-02-08},
	booktitle = {Proceedings of the 23rd {ACM} {SIGPLAN} {Symposium} on {Principles} and {Practice} of {Parallel} {Programming}},
	publisher = {Association for Computing Machinery},
	author = {Zhao, Yue and Li, Jiajia and Liao, Chunhua and Shen, Xipeng},
	month = feb,
	year = {2018},
	pages = {94--108},
}

@article{clint_whaley_automated_2001,
	series = {New {Trends} in {High} {Performance} {Computing}},
	title = {Automated empirical optimizations of software and the {ATLAS} project},
	volume = {27},
	issn = {0167-8191},
	url = {https://www.sciencedirect.com/science/article/pii/S0167819100000879},
	doi = {10.1016/S0167-8191(00)00087-9},
	language = {en},
	number = {1},
	urldate = {2022-03-15},
	journal = {Parallel Computing},
	author = {Clint Whaley, R. and Petitet, Antoine and Dongarra, Jack J.},
	month = jan,
	year = {2001},
	pages = {3--35},
}

@article{castro_stuning-dl_2024,
	title = {{STuning}-{DL}: {Model}-{Driven} {Autotuning} of {Sparse} {GPU} {Kernels} for {Deep} {Learning}},
	volume = {12},
	issn = {2169-3536},
	shorttitle = {{STuning}-{DL}},
	url = {https://ieeexplore.ieee.org/document/10534045/?arnumber=10534045},
	doi = {10.1109/ACCESS.2024.3402326},
	urldate = {2025-01-14},
	journal = {IEEE Access},
	author = {Castro, Roberto L. and Andrade, Diego and Fraguela, Basilio B.},
	year = {2024},
	note = {Conference Name: IEEE Access},
	pages = {70581--70599},
}

@inproceedings{shahrokhi_pytond_2024,
	title = {{PyTond}: {Efficient} {Python} {Data} {Science} on the {Shoulders} of {Databases}},
	isbn = {979-8-3503-1715-2},
	shorttitle = {{PyTond}},
	url = {https://www.computer.org/csdl/proceedings-article/icde/2024/171500a423/1YOtZb8zWuc},
	doi = {10.1109/ICDE60146.2024.00039},
	language = {English},
	urldate = {2026-11-13},
	publisher = {IEEE Computer Society},
	author = {Shahrokhi, Hesam and Kaboli, Amirali and Ghorbani, Mahdi and Shaikhha, Amir},
	month = may,
	year = {2024},
	pages = {423--435},
}

@misc{li_ocean_2026,
	title = {Ocean: {Fast} {Estimation}-{Based} {Sparse} {General} {Matrix}-{Matrix} {Multiplication} on {GPU}},
	shorttitle = {Ocean},
	url = {http://arxiv.org/abs/2604.19004},
	doi = {10.1145/3797905.3807868},
	language = {en},
	urldate = {2026-06-14},
	author = {Li, Yifan and Guidi, Giulia},
	month = apr,
	year = {2026},
	note = {arXiv:2604.19004 [cs.DC]},
}

@misc{amossen_better_2011,
	title = {Better size estimation for sparse matrix products},
	url = {http://arxiv.org/abs/1006.4173},
	doi = {10.48550/arXiv.1006.4173},
	urldate = {2026-06-14},
	publisher = {arXiv},
	author = {Amossen, Rasmus Resen and Campagna, Andrea and Pagh, Rasmus},
	month = feb,
	year = {2011},
	note = {arXiv:1006.4173 [cs.DS]},
}

@misc{finchlitebenchmarks,
	title = {{Crow's Nest Benchmarking}},
	year = {2026},
	url = {https://github.com/finch-tensor/FinchLiteBenchmarks},
	urldate = {2026-12-17},
}

@article{ananias_multidirectional_nodate,
	title = {Multidirectional {Propagation} of {Sparsity} {Information} across {Tensor} {Slices}},
	language = {en},
	author = {Ananias, Kaio Henrique Andrade and Seliayeu, Danila and Amaral, J Nelson and Pereira, Fernando Magno Quintão},
}

@inproceedings{chandra_optimal_1977,
	address = {New York, NY, USA},
	series = {{STOC} '77},
	title = {Optimal implementation of conjunctive queries in relational data bases},
	isbn = {978-1-4503-7409-5},
	url = {http://doi.org/10.1145/800105.803397},
	doi = {10.1145/800105.803397},
	urldate = {2021-08-25},
	booktitle = {Proceedings of the ninth annual {ACM} symposium on {Theory} of computing},
	publisher = {Association for Computing Machinery},
	author = {Chandra, Ashok K. and Merlin, Philip M.},
	month = may,
	year = {1977},
	pages = {77--90},
}

@inproceedings{DBLP:conf/sigmod/ParkKBKHH20,
  author       = {Yeonsu Park and
                  Seongyun Ko and
                  Sourav S. Bhowmick and
                  Kyoungmin Kim and
                  Kijae Hong and
                  Wook{-}Shin Han},
  editor       = {David Maier and
                  Rachel Pottinger and
                  AnHai Doan and
                  Wang{-}Chiew Tan and
                  Abdussalam Alawini and
                  Hung Q. Ngo},
  title        = {{G-CARE:} {A} Framework for Performance Benchmarking of Cardinality
                  Estimation Techniques for Subgraph Matching},
  booktitle    = {Proceedings of the 2020 International Conference on Management of
                  Data, {SIGMOD} Conference 2020, online conference [Portland, OR, USA],
                  June 14-19, 2020},
  pages        = {1099--1114},
  publisher    = {{ACM}},
  year         = {2020},
  url          = {https://doi.org/10.1145/3318464.3389702},
  doi          = {10.1145/3318464.3389702},
  bibsource    = {dblp computer science bibliography, https://dblp.org}
}
